# Counted as Human: How Agent Pull Requests from Personal Accounts Inflate Estimated Effects of Coding-Agent Adoption

## AUTHORS

Elena Udrescu, Research Center for Automation, Computer Science, and Electrical Engineering, Valahia University of Târgoviște, 13 Aleea Sinaia Street, 130004 Târgoviște, Romania (elena.gadina.is@valahia.ro)

Alexandru Udrescu, Research Center for Automation, Computer Science, and Electrical Engineering, Valahia University of Târgoviște, 13 Aleea Sinaia Street, 130004 Târgoviște, Romania (alexandru.udrescu@valahia.ro)

Ana-Maria Suduc (corresponding author), Research Center for Automation, Computer Science, and Electrical Engineering, Valahia University of Târgoviște, 13 Aleea Sinaia Street, 130004 Târgoviște, Romania (ana.suduc@valahia.ro)

Mihai Bîzoi, Research Center for Automation, Computer Science, and Electrical Engineering, Valahia University of Târgoviște, 13 Aleea Sinaia Street, 130004 Târgoviște, Romania (mihai.bizoi@valahia.ro)

## ABSTRACT

Studies of what coding agents change need to know which work is human. Excluding bot accounts is not enough, because Claude Code, Codex and Cursor open pull requests from the user’s own account. We measure how much this matters.

In our registered study of 1,614 projects, a wrong identifier left the agent pull requests recorded in the AIDev dataset in the human class. Adoption was then estimated to raise the share of human pull requests merged without a second person by 3.1 percentage points; without them, by 1.8, a difference of 1.3 (95% CI [1.1, 1.6]; unplanned comparison). A registered study of 1,106 other projects finds 1.5 ([0.9, 2.0]). This difference is a measurement error, not a causal effect, and is zero in about half of the projects. In a published study’s data, the same removal shrinks an estimated fall in contributors per pull request from 0.048 to 0.036, or from 0.019 to 0.007, depending on the reference month, mostly because fewer pull requests are counted. Five published agent–human comparisons keep their direction. The misplaced pull requests appear only from the adoption month, so tests of earlier trends cannot detect them.

The remaining effect is not established: the second sample gives 1.5 points ([−0.7, 3.7]), or 0.2 under the first study’s rule. At least 12 recent studies start from a human sample of which at least 5% is recorded or marked agent work. Studies should remove recorded agent work, check the match, and report results at each attribution level.

# 1 INTRODUCTION

This article measures how much the findings of studies on coding agents change when agent work is counted as human. Such studies compare agent pull requests with human ones [18, 84], or follow the human work of projects before and after they adopt an agent [87], so they need to know which work is human. This has become hard to tell. Copilot, Devin and Jules open pull requests from bot accounts, but Claude Code, OpenAI Codex and Cursor open them from the account of the person who runs them. A human class that leaves out only bots therefore contains agent work, in exactly the projects that use agents and only after they adopt them. The problem is known: audits found that about 5% of the pull requests labeled as human in the AIDev dataset disclose AI assistance [22, 61] and warned that this could mislead [24], and Robbes et al. argue that studies of people will have to detect and exclude agent activity [67]. How much it changes results has seldom been tested: of 56 recent studies that rest on a human class, by our coding, one reports its main effects with and without such work [60] (Section 2.5). This article is about measurement. It shows how large the resulting error is, for effects of adoption and for comparisons of agents and people, and why the usual checks do not show it.

We measure the error on an outcome that matters to teams: how often human pull requests are merged without a second person. Agents multiply pull requests, reviewers cannot keep up, and each change may receive less attention. Delivery metrics such as DORA’s do not distinguish the people who generate a change from those who verify it [16, 19], so they can look healthy while verification thins, a familiar risk when indicators become targets [11, 28, 48, 77]. Whether adoption has this effect is a practical question, and its answer depends on which pull requests count as human.

The closest studies measure different quantities. After agent adoption, fewer distinct people stand behind each pull request [87], review takes longer inside firms [13], output rises across generations of AI tools [14], and the inflow of newcomers shows no detectable decline [83]. Conclusions about agent review also depend on who is counted as a reviewer [1]. The study of contributors asks our question for its own outcome. It notes that its estimate may be partly mechanical, because agent pull requests opened from developers’ accounts are counted, and compares projects with a high and a low share of them, without a conclusive result [87]. None of these studies re-estimates its effects without such work.

We first noticed the error in our own work. Our registered scripts were meant to exclude the agent pull requests recorded in AIDev, but compared two different identifiers and matched almost nothing (Section 5.4). We corrected the match, report the results before and after, and registered a test of the difference on projects that we had not examined. The article reports five studies of human-attributed work, all registered on OSF before their outcomes were computed (Table 2). Ten earlier stages on agent-attributed pull requests are in Supplement 2.

We ask:

**RQ1a**
How much does agent work counted as human change the estimated effects of adopting a coding agent?

**RQ1b**
How much does it change measured differences between agents and people?

**RQ2**
Once recorded agent work is removed, what effect of adoption on the share of human-attributed pull requests merged without a second person remains, and what lies behind it?

In more than 1,600 projects, the share merged without a second person rises by 3.1 percentage points after adoption if only bot accounts are excluded, and by 1.8 points once the agent pull requests recorded in AIDev are excluded as well. In 1,106 other projects, the difference is of similar size (1.5 points). This difference is a descriptive quantity. The two human classes are identical before adoption and in the projects that serve as controls, so it needs no assumption about trends, and that it exists follows from arithmetic once agent work is merged differently from other work. What does not follow is its size, where it is concentrated, and that it passes the usual checks. In the public data of a published study, the same step changes the estimate by 0.013 or 0.012, which is 26% or 62% of it, depending on the reference month; in published comparisons of agents and people, the changes were much smaller (Section 6.4). In the average project-month after adoption with at least three human pull requests, recorded agent work was 7.8% of the pull requests counted as human in the first sample and 13.2% in the second. The article makes three contributions:

1. **How agent work counted as human changes estimated effects** (Sections 6.1–6.3). We estimate the same effects with and without the agent pull requests that a human class based on bot accounts lets through, and confirm the difference on other projects in a registered study. In our data, the error overstates the effect of adoption and understates the difference between agents and people. We give its size in terms of two quantities that a study can measure in its own data, and show why a test of earlier trends cannot detect it.
2. **What it does to published results** (Sections 2.5 and 6.4). We describe how 56 recent studies define human work, and recompute results of six published studies. One estimates an effect of adoption, which changes much, mostly because the removal lowers the number of pull requests; in the five direct comparisons, the changes are small. The open-source tool four-eyes-verify lets others run the same check on their own human class.
3. **What remains of the effect of adoption on merges without a second person** (Sections 6.5 and 6.6). The registered estimate is 1.8 points. In the second sample, the estimate is 1.5 points with that study’s registered estimator and 0.2 with the rule of the first, and both intervals include zero. We therefore do not claim an established effect.

Section 2 presents related work, Section 3 the outcome, Section 4 the attribution of work, and Sections 5 to 8 the design, results, implications and threats. The two supplements contain Sections S0 to S40: Supplement 1 gives further details of these studies, and Supplement 2 reports the first ten stages.

# 2 BACKGROUND AND RELATED WORK

## 2.1 Measuring software delivery

DORA defines software delivery performance through two throughput measures (deployment frequency and lead time for changes) and two stability measures (change failure rate and time to restore service) [19]. Its central empirical claim is that throughput and stability are positively correlated rather than traded off [16, 19]. The 2024 report added a rework rate [16]. SPACE argues that no single dimension captures developer productivity [20]. Neither framework separates who generated a change from who verified it. Indicators degrade once they become targets [11, 28, 48, 77], and people who move from producing work to evaluating it verify reliable automation less carefully over time [4, 56, 57, 73]; our outcome turns this concern into a measure computable from repository data.

## 2.2 Empirical evidence on AI assistants and coding agents

Early controlled studies of code completion reported large speed-ups on self-contained tasks [58]; later evidence is more mixed [8, 53], and DORA’s surveys associate AI adoption with reduced stability [16, 17]. The AIDev dataset collects agent-authored pull requests on GitHub [44]. Studies of agentic pull requests compare acceptance by agent and task type [59] and between agent-generated and human pull requests [81], find that agent-written code is not modified sooner than human-written code in the same repositories [62], and show that agentic pull requests increasingly include tests [32]. Studies using staggered difference-in-differences found velocity gains that fade and quality costs that persist after adoption of an AI-enabled editor [33] and of autonomous agents [2], and higher code complexity without a detectable loss of newcomers [83]. A study of 103 AIDev repositories with sustained agent use finds more testing and longer descriptions, while the changes in review within developers also appear in control repositories [31]. Our adoption study uses the same design for a different outcome, verification of the human work that continues after adoption. Benchmarks [37, 43] track capability but not what happens after a merge.

### 2.3 Code review, defect introduction and verification

Code review is the main point at which a human verifies a change before integration, and its outcomes depend more on understanding than on defect finding [3]. Lower review coverage and participation are associated with more post-release defects [51] and lower review quality [41]. Participation depends on patch size, reviewer load and organization [7, 80]. Unreviewed commits induce bug fixes more than twice as often as reviewed ones [6], and comment-free approvals are a recognized form of superficial review [27]. Review practices converge across projects and firms [65, 70]. These studies concern human-authored changes; our measures ask the same questions of changes generated by agents and of the human-attributed changes that continue alongside them. Just-in-time defect prediction [38] and SZZ [75] link later fixes to the changes that induced them, which the rework measure of our earlier stages reuses (S35).

### 2.4 Review of agent pull requests

On AIDev, most agent pull requests receive no review, and those reviewed are more often reviewed by bots than by people [18]. About 80% of AI-co-authored pull requests from contributors without prior code ownership are merged without explicit review [21]. Review comments concentrate on functional correctness [30], and agent pull requests receive more follow-up fixes than human ones, mostly from the same agent [79]. Inside one company under a mandate to double output, pull-request volume tripled while human review coverage fell from 89% to 68% [34]. On AIDev, 77.5% of merged agent pull requests were merged by the account that opened them, against 57.6% of human ones [84], and agent work is concentrated in a few projects and contributors under a single-human oversight model [63]. Repeat reviewers of agent pull requests approved more and commented less over seven months [85], the lower merge rate of agent pull requests with a human co-author reverses once agents are separated [86], and in one regression analysis agent identity lowered the odds of human review among external contributors [76].

Two further staggered difference-in-differences studies concern the people and the review around the agent. On AIDev repositories with matched controls, adoption was associated with 4–10% fewer distinct human contributors per pull request, which its authors call suggestive [87]. Across several hundred firms with commercial telemetry, adoption raised pull requests, while the time from submission to merge rose by about half [13]. A study proposal accepted at CHASE 2027 plans to examine whether gatekeeping in agent-assisted projects is substantive or nominal [88].

### 2.5 Who counts as human in recent studies

Attribution itself is uncertain. Bots that act through accounts of the same type as people were known to distort studies of repositories before coding agents, and tools exist to find them [15, 26]. For agents, a fingerprinting study warns that AIDev’s human class is contaminated by agent work [24]; about 5% of its pull requests show AI assistance that AIDev does not flag [22, 61], signature-based labels are a lower bound on agent activity [36], and adoption of coding agents on GitHub is already widespread [66]. A census of commits found that pull-request records miss 79% of the repositories whose commits show Claude Code [39]. In a large sample of infrastructure code, 12.3% of the pull requests left after bots were removed carry agent traces, and the share grows over time [5].

We asked how recent studies define their human class, in a systematic search with a protocol fixed in advance (S39). Four queries on arXiv returned 496 papers from July 2025 to December 2026, besides an earlier version of this article; 77 passed the screening of titles and abstracts, and 56 of them compare agent work with work that they treat as human, or follow such work after an adoption. A language model coded them in two separate readings, and in a third where these differed. In 30 of the 56, the human class leaves out at most bot and agent accounts; in 23, it also leaves out work that is recorded, visibly marked or detected; three do not state their rule (Table 1). By our reading, only six follow work before and after an adoption, two of them the adoption of AI reviewers; the others compare groups or describe them.

Three limits apply. No person has checked the codes, although the protocol foresaw that the authors would check a sample. A model of another company, gpt-oss-20b, agreed with our codes on 83% of the inclusions ($\kappa = 0.51$), but on only 48% of the codes for whether agent work can remain ($\kappa = 0.14$), and no better than chance if partial removal counts as remaining ($\kappa = 0.03$). It would also have kept 37 papers that our screening left out; of a random 25 that we read, 7 meet our criteria. And that agent work can remain says little by itself, because a filter on records or traces cannot remove work that leaves neither; what matters is how much remains. We therefore use Table 1 to describe definitions, not to measure how common the problem is.

One exposure can be measured without these codes. A text search finds that at least 12 of the 56 studies start from the 6,618 pull requests that AIDev labels as human, and at least 5.0% of these are recorded or marked as agent work (S36), in line with an earlier audit [22]. Three of the 12 later remove marked work (S39).

*Table 1. How 56 recent studies of coding agents define human work (S39). Third column: number of studies; in brackets, those that do not mention that agent work can be counted as human. Coded by a language model; see the limits in the text. The examples are studies that this article cites; Table S39 lists all 56.*

| Human class | Agent work from a person’s account | Studies | Examples |
| --- | --- | --- | --- |
| Sample that a dataset labels as human | Stays in | 20 (13) | [54], [52], [84], [42], [55], [61], [79] |
| Accounts that are not known bots or agents | Stays in | 10 (2) | [87], [83] |
| The same, without work recorded as agent work | Unrecorded work can stay in | 5 (2) | [21], [69], [62] |
| The same, without work that shows agent traces | Untraced work can stay in | 15 (0) | [18], [50], [5], [60] |
| Other rules, such as a text detector or work from before a project’s first marked agent commit | Undetected work can stay in | 3 (0) | – |
| Not stated | Unclear | 3 (3) | [85] |

Some of these studies name, count or filter the misattributed work. One bounds its consequence for a comparison of code survival by simulation [61], and one gives it a group of its own [5]. The one that reports its main effects with and without it counts developers’ agent work on purpose: without signed agent commits, the rise in the number of languages that a developer uses is 34% smaller in the month of adoption and 59% smaller two months later; its authors conclude that the rise persists without such commits [60]. This article re-estimates effects across outcomes and studies, in designs that date adoption by the first recorded agent pull request, and shows what determines the size of the change.

# 3 THE OUTCOME: MERGES WITHOUT A SECOND PERSON

Our main outcome records whether anyone besides the author took part in a pull request. A human-attributed pull request is *merged without a second person* when it was merged by its author or a bot, no other user reviewed it, and no other non-bot account commented on it. For an agent pull request, the person who started the agent takes the place of the author. The outcome of a project-month is the share of its merged pull requests for which this holds.

We chose this outcome because the benefits of code review come from a reader other than the author of the change [6]. For agent work there is a further reason: the person and the agent share the same, possibly mistaken, reading of the task. The outcome shows whether a second person took part on GitHub, not whether the change was understood, and review done locally or in pair programming leaves no trace. We therefore read it as a measure of the four-eyes control, not of code quality.

The share can rise for two reasons. The same authors’ work may receive less review when output grows [40, 47] (*behavior*), or more of the merged work may come from authors whose work is reviewed less (*composition*). Associations at project level cannot separate the two [68, 74]. Section 6.6 separates them with an exact decomposition taken from productivity analysis [29], applied to authors (S40).

# 4 ATTRIBUTION OF WORK

## 4.1 Attributing pull requests

The five studies of this article analyze human-attributed pull requests: merged ones, and in the submission study also those never merged. (Stages 1 to 10 analyzed agent pull requests and the changes they landed; S35 defines that unit.) Work is attributed through a provenance ladder; each pull request or change takes the first rung that applies. The human classes of Section 4.2 use rungs 1 and 3; rung 2 serves only for traces and sensitivity analyses.

1. *AIDev pull request.* The pull request is recorded in AIDev for that repository, matched by repository and pull-request number; for a landed change, the commit references such a number (squash subject “(#N)” or “Merge pull request #N”), or one of that pull request’s commits lies on the first-parent chain.
2. *Signature.* Co-authorship trailers, footers or author identities of agents, or merges of agent-prefixed branches. This rung also catches tools that are not autonomous agents (for example code-scanning autofixes), so it is used only for traces and in sensitivity analyses.
3. *Bot.* Dependency and release bots, and agents with their own bot account, identified by account names or merged branch names (dependabot, renovate, Copilot and similar); excluded from all three classes.
4. *Human.* All remaining work. This class can contain unlabeled AI-assisted work, which can bias agent–human differences, often toward zero.

## 4.2 Three human classes

We call pull requests not attributed to an agent or a bot *human-attributed*, and use *human pull requests* only as a short form. We compare three definitions of human work, each nested in the previous one:

- The *bot-filtered class* excludes only bot and agent accounts (rung 3). It is what a study obtains that filters accounts, and it still contains the agent pull requests that Claude Code, OpenAI Codex and Cursor open from a person’s account.
- The *AIDev-filtered class* also excludes the pull requests that AIDev records (rung 1).
- The *trace-filtered class* also excludes pull requests with a visible AI trace (Section 5.6).

**Two questions, two quantities.** An estimate with the bot-filtered class describes all the work that people’s accounts submit, including what their agents open. That is a legitimate quantity. The question of most studies of human work, and ours, is another one: what happens to the work that people write themselves. A study errs when it answers the second question with the first quantity. We call the difference between the two estimates the *attribution error*; it is an error only with respect to human-only work.

**What the correction assumes.** The AIDev-filtered class is a second level of attribution, not the truth: agent work that neither AIDev nor a trace records remains in all three classes. The correction can also go too far. Recorded agent pull requests exist only after adoption. If people hand to an agent small changes that they used to write and merge themselves, these changes are in the human class before adoption and leave it afterwards, and the corrected effect is too low. If such changes would have been merged in the same way, the effect on the work that people would have written without an agent lies between the two estimates. Section 6.5 tests how much this matters.

# 5 STUDY DESIGN

## 5.1 Data

We use AIDev v5 (Hugging Face tag v5, March 2026) [45], the extended release of the dataset first described in [44], which records pull requests by six agents (OpenAI Codex, GitHub Copilot, Claude Code, Cursor, Google Jules and Devin) up to 31 March 2026. Its AIDev-pop subset of repositories with more than 100 stars holds 361,296 agent pull requests in 25,402 repositories, with review, commit and timeline tables. AIDev identifies a pull request by GitHub’s issue identifier, which is not the pull-request identifier that the GraphQL API returns; repository and number name the same pull request in both, and we match on them (Section 5.4). The extended release contains agent pull requests only (version 3 also has a sample labeled as human, which Section 6.4 uses); we retrieve each repository’s other pull requests through GitHub’s GraphQL API.

## 5.2 Overview of the studies

We use *registered* for plans deposited on OSF before outcomes were computed and *frozen* for plans whose SHA-256 hashes were recorded before analysis. A pilot on 2,572 repositories fixed the measurement rules (S1, S11). Fifteen stages followed. The first ten concern agent pull requests (Section 5.3). The last five, stages 11 to 15, concern human-attributed work, and we call them by name. Table 2 is a map of these five studies. Table 3 lists the hypotheses of the two that carry the main claim; those of the other three are in S33.

**What registration establishes.** The stages were run in sequence between 11 and 24 December 2026, each designed after the results of the previous ones were known; exploratory analyses continued until 30 December (S22). Within a stage, the population, outcome definitions and model were fixed before outcomes were computed. This does not guard against the choice of which stage to run next. The replication study was registered before any human pull request of its repositories was collected, and used repositories that no earlier stage had used.

Holm correction [35] is applied within each stage, and every other analysis is labeled exploratory. Under Holm correction across all 42 tested hypotheses, every result reported as supported remains so except H14, H15, H32, H34 and H36. The main claim of this article, that counting recorded agent work as human raises the estimated effect of adoption, rests on H43 to H45, which hold under that correction too (all $p < 0.001$). The remaining effect of adoption (H32) is supported within its registered family, but later analyses do not establish it (Section 6.5), and we rest no claim on it.

*Table 2. The five studies of this article, in the order in which they were run. All were registered on OSF in December 2026 before their outcomes were computed; the comparison of human classes was exploratory in the adoption study and registered in the replication study. pp = percentage points.*

| Study (stage; section) | Question | Sample | Registered | Result |
| --- | --- | --- | --- | --- |
| Adoption study (11; 6.1, 6.5) | Does adoption raise the share merged without a second person? | 1,614 repositories, more than 100 stars (calendar-window sample: 1,727) | 13 Dec, before data | Yes as registered (+1.8 pp), but later analyses do not establish it; +3.1 pp with agent work counted as human |
| Trace study (12; 6.6) | How much human-attributed work carries AI traces? | 83,436 sampled pull requests, 1,727 repositories | 20 Dec, before trace data | Traces rise by 4.0 pp; a small, uncertain residual without them |
| Author study (13; 6.6) | Who produces traced work? | 64,870 sampled pull requests, April–September 2026, 1,675 repositories | 21 Dec, before data | People whose other work is also merged without a second person |
| Submission study (14; 6.6) | Do contributors submit less, or get merged less? | 1,843,844 pull requests, merged or not, 1,727 repositories | 22 Dec, before unmerged pull requests | No detectable change |
| Replication study (15; 6.2) | Does the attribution error appear in other projects? | 1,106 repositories, 5 to 100 stars | 24 Dec, before human pull requests | Yes: 1.5 pp; no effect established without agent work |

*Table 3. Hypotheses of the adoption and replication studies. “Supported”: the one-sided test rejects after Holm correction within its study; ‡ not significant under Holm correction across all 42 tested hypotheses of the fifteen stages. Registrations: osf.io/wzv67 and osf.io/xy5us. Numbering follows the registered plans; Table S35a lists the hypotheses of all fifteen stages.*

| Study | Hyp. | Prediction | Outcome (one-sided p) |
| --- | --- | --- | --- |
| Adoption | H32 | Adoption raises the share of human pull requests merged without a second person | Supported (+1.77 pp; 0.005; Holm 0.014)‡; the registered conditions for a causal reading are met, later analyses do not establish the effect |
| Adoption | H33, H34 | Larger with high early agent use (post-treatment split, descriptive); holds in the Copilot-first cohort | H33 not supported (+1.43 pp, [−0.53, 3.39]; 0.077); H34 supported (+2.16 pp, [0.52, 3.81]; 0.005; Holm 0.014)‡ |
| Replication | H43 | With the bot-filtered class, the effect of adoption on merges without a second person is overstated | Supported (<0.001) |
| Replication | H44 | More than 20% of the apparent rise in human pull requests is recorded agent work | Supported (<0.001) |
| Replication | H45 | The difference of H43 is larger where the first agent works from a person’s account | Supported (<0.001) |

### 5.3 Earlier stages

Stages 1 to 10 asked whether verification of agent pull requests thins as their volume grows, and whether changes merged without visible verification carry more rework or reverts [72], in AIDev and CodAGE [23], with platform events and with a shift-share instrument [25]. They identified no causal effect of volume, are reported in Supplement 2, and led to the studies of human-attributed work below.

### 5.4 Adoption study (stage 11, registered)

The adoption study asks what adopting a coding agent does to the human-attributed pull requests that continue alongside it. It was registered on 13 December 2026 (osf.io/wzv67) before any of its data were collected.

**Sample.** Non-fork AIDev-pop repositories whose first agent pull request was created between May 2025 and March 2026, with at least ten merged agent pull requests in AIDev: 3,418 repositories in 11 monthly adoption cohorts. For each, all pull requests merged between January 2025 and March 2026 were retrieved with their author, merger and the first 30 review and comment authors; adoption does not detectably change the share that reaches this limit (S23).

**Outcome and estimator.** The outcome is the share of a repository’s human pull requests merged in a month that were merged without a second person, defined with at least three pull requests, because a share of one or two is mostly noise. Repositories are analyzed if they have at least five human pull requests in the four months before adoption and the outcome is defined in the month before. Effects are Callaway–Sant’Anna group-time average treatment effects [10] with not-yet-treated repositories as controls (every repository adopts at some point, so there is no never-treated group) and the month before adoption as base, aggregated over event times $e = 0, \ldots, 5$ and weighted by the number of treated repositories, with 999 repository-cluster bootstrap resamples; 95% intervals are the estimate ± 1.96 bootstrap standard errors unless stated. The thresholds were fixed in the registration; Section 6.3 shows that the attribution error does not depend on the minimum of three.

**Hypotheses** (one-sided, Holm correction across the three). Adoption increases the share merged without a second person (H32, primary); the effect is larger in repositories with above-median merged agent pull requests in their first three months (H33), a post-treatment split that describes heterogeneity only; and it holds among repositories whose first agent was Copilot (H34). Estimates are interpreted causally only if a joint Wald test of the event-time estimates at $e = -4$, $-3$ and $-2$ gives $p \geq .05$ and the H32 estimate keeps a one-sided p below .05 after subtracting a linear pre-trend.

**Two samples.** After the registered analysis we also use a *calendar-window sample*, which applies the same rule to every repository, at least five human pull requests merged in January–April 2025, and pools the base over the four months before adoption: 1,727 repositories (S23). It avoids choosing repositories on activity just before their adoption date. The later studies use it; the *registered sample* has 1,614 repositories.

**Correction.** The registered plan excludes pull requests that AIDev records as agent work by comparing AIDev’s identifier with the one retrieved from GitHub. AIDev stores the issue identifier, and the GraphQL API returned the pull-request identifier, so the comparison matched only 90 pull requests, all by coincidence (S30). The registered plan lists among its limitations that the two identifiers “are assumed to match”; we did not test this for ten days. Pull requests that Claude Code, OpenAI Codex or Cursor opened from a person’s account stayed in the human class. We found this on 23 December 2026, after the first fourteen stages had been run. We now match by repository and pull-request number, which finds 99.8% of the 182,022 merged pull requests that AIDev records in these repositories; the 49,924 of them that the correction does not remove were not in the human class. The correction lowers the number of human pull requests from 1,981,500 to 1,849,852, net of 76 that the wrong match had removed; every pull request it removes was merged in or after the adoption month. Nothing else in the registered scripts was changed, and all results of stages 11, 12 and 14 are reported with the correction. The uncorrected version is the bot-filtered class, which any study obtains that excludes only bot and agent accounts. The comparison of the two was not planned; the replication study tests it on other projects. A second, minor deviation concerns the collector (S33).

### 5.5 Replication study (stage 15, registered)

The replication study tests whether the attribution error found by accident in the adoption study appears in other projects. It was registered on 24 December 2026 (osf.io/xy5us) after all other results of this article’s registered studies were known, and before any human pull request of its repositories was collected.

**Sample.** All 2,528 repositories in AIDev v5 with 5 to 100 stars, not marked as forks, whose first agent pull request was created between May 2025 and March 2026, with at least ten merged agent pull requests, and whose first agent pull request has number 30 or higher, which keeps repositories that used issues or pull requests before adoption. All earlier studies of human-attributed work used repositories with more than 100 stars, so the samples do not overlap. Collector, window, outcome and estimator are those of the calendar-window sample.

**Hypotheses.** Every effect is estimated twice on the same repositories and resamples, with the bot-filtered and with the AIDev-filtered class. With the bot-filtered class, the effect on the share merged without a second person is larger (H43, primary, tested alone). If H43 is supported, two more are tested with Holm correction: recorded agent work makes up more than 20% of the apparent rise in human pull requests (H44), and the difference of H43 is larger where the first agent works from a person’s account (H45). Little of this was uncertain in direction. H43 would fail if such agent work were checked by a second person as often as other work, but after the adoption study it was expected. H44 can fail only in size, because removing pull requests always lowers a count, and H45 is close to the design, because agents with their own bot account are removed from both classes. The study is therefore best read as a registered estimate of the size of the error in new projects. The plan required at least 300 analyzed repositories and fixed how each outcome would be read (S34). There were no deviations.

### 5.6 Trace, author and submission studies (stages 12–14, registered)

Three further registered studies use the calendar-window sample to ask what lies behind the remaining effect (RQ2). S33 gives their designs, hypotheses (H35 to H42), deviations and results. The *trace study* asks how much human-attributed work carries visible AI traces, in up to four pull requests per repository-month drawn in an order fixed by a hash; without those that AIDev records, 83,436 remain (the *trace sample*). A pull request is *traced* if its branch starts with an agent prefix (such as claude/ or cursor/), if a Co-authored-by trailer names an AI tool, if its description or a commit message carries a generated-with notice, or if a commit author belongs to an AI tool. The rule detects only visible traces and is a lower bound on AI assistance. The *author study* asks who produces traced work, in 64,870 pull requests merged between April and September 2026. The *submission study* adds the pull requests that were never merged, 1,843,844 in all, and asks whether *incumbent contributors*, authors with merged pull requests who had never merged one themselves, submitted less or were merged less often after adoption.

### 5.7 Exploratory analyses

None of the following was registered. We compare the human classes on other outcomes with shared resamples, so that every difference has its own interval (S30, S31); recompute published results (S36, S39); recognize agents from traces alone (S30); and probe the remaining effect with other weights, subgroups and placebo periods (S23, S28), a smoothness analysis [64], an imputation estimator [9] and eight months before adoption (S38). Some further checks in S38, on volume before adoption, replacement of human work, intensity of use, early traces and the spread of the error, were suggested by a language model that read the draft critically. Authors are classified by their merged human pull requests before adoption: incumbent maintainers had also merged at least one pull request, incumbent contributors had not, and new authors had none.

## 6 RESULTS

### 6.1 RQ1a: the attribution error in the adoption study

Of the 3,418 registered repositories, 1,614 were analyzed, above the registered minimum of 300 (S33 lists the exclusions). Table 4 collects the estimates of this article, and Figure 1 shows them by month and on average. No earlier trend is detected (joint Wald test of $e = -4$ to $-2$, $W = 1.99$, 3 df, $p = 0.57$), although such a test has limited power. With the AIDev-filtered class, the share merged without a second person rises by 1.77 points on average over the six months from adoption (H32), about 6% of the base-month level of 30.8%.

**Counting recorded agent work as human adds 1.34 points.** The same registered estimator gives +3.11 points with the bot-filtered class. The attribution error is 1.34 points ([1.05, 1.63]; Figure 1c, S30), or 43% of that estimate (bootstrap interval [29%, 73%]). It is not a causal estimate. Both classes are identical before adoption and among the controls, so trends and controls cancel. The plain average of the monthly differences among adopting projects, without any control group, is 1.25 points in the calendar-window sample and 1.31 in the replication study (S31, S34). The difference-in-differences design adds only weights and the project-months of Section 6.3. Agreement between estimators therefore says little about the error; it matters for the remaining effect.

*Table 4. Effect of adoption on the share merged without a second person, by sample and estimator, in percentage points with 95% intervals. Callaway–Sant’Anna estimates over $e = 0, …, 5$ with not-yet-treated controls, except row 3. Rows 1, 2 and 6 use registered designs with the AIDev-filtered class; the attribution error was tested as registered in row 6 (H43); all other values are exploratory. Row 5 is based on up to four sampled pull requests per repository-month. Rows 7 to 9 use the rule and base month of row 1 and weight the six months equally (on the sample of row 1, this gives +3.08 and +1.80); 1,066 repositories of the replication study meet that rule. Rows 8 and 9 have eight months before adoption.*

| | Sample and estimator | Repos | Bot-filtered class | AIDev-filtered class | Attribution error |
|---|---|---|---|---|---|
| 1 | Registered sample, base month $e = −1$ (H32) | 1,614 | +3.11<br>[1.73, 4.48] | +1.77<br>[0.43, 3.10] | +1.34<br>[1.05, 1.63] |
| 2 | As row 1, linear pre-trend subtracted (registered) | 1,614 | +3.52<br>[1.54, 5.50] | +2.18<br>[0.24, 4.12] | – |
| 3 | Registered sample, imputation estimator [9] | 1,614 | +2.77<br>[1.46, 4.11] | +1.40<br>[0.11, 2.79] | +1.36<br>[1.08, 1.67] |
| 4 | Calendar-window sample, base pooled over four months | 1,727 | +3.82<br>[2.37, 5.28] | +2.16<br>[0.75, 3.58] | +1.66<br>[1.35, 1.97] |
| 5 | Trace sample, same estimator as row 4 | 1,727 | +3.62<br>[1.97, 5.26] | +1.71<br>[0.11, 3.31] | +1.91<br>[1.49, 2.32] |
| 6 | Replication study, same estimator as row 4 (H43) | 1,106 | +2.95<br>[0.70, 5.21] | +1.48<br>[−0.74, 3.71] | +1.47<br>[0.93, 2.01] |
| 7 | Replication study, rule and base of row 1 | 1,066 | +1.26<br>[−0.97, 3.49] | +0.18<br>[−2.03, 2.40] | +1.07<br>[0.66, 1.49] |
| 8 | Both samples, rule and base of row 1 | 2,680 | +2.46<br>[1.26, 3.66] | +1.27<br>[0.09, 2.45] | +1.19<br>[0.95, 1.43] |
| 9 | As row 8, linear earlier trend allowed [64] | 2,680 | +2.38<br>[0.95, 3.82] | +1.21<br>[−0.20, 2.62] | – |

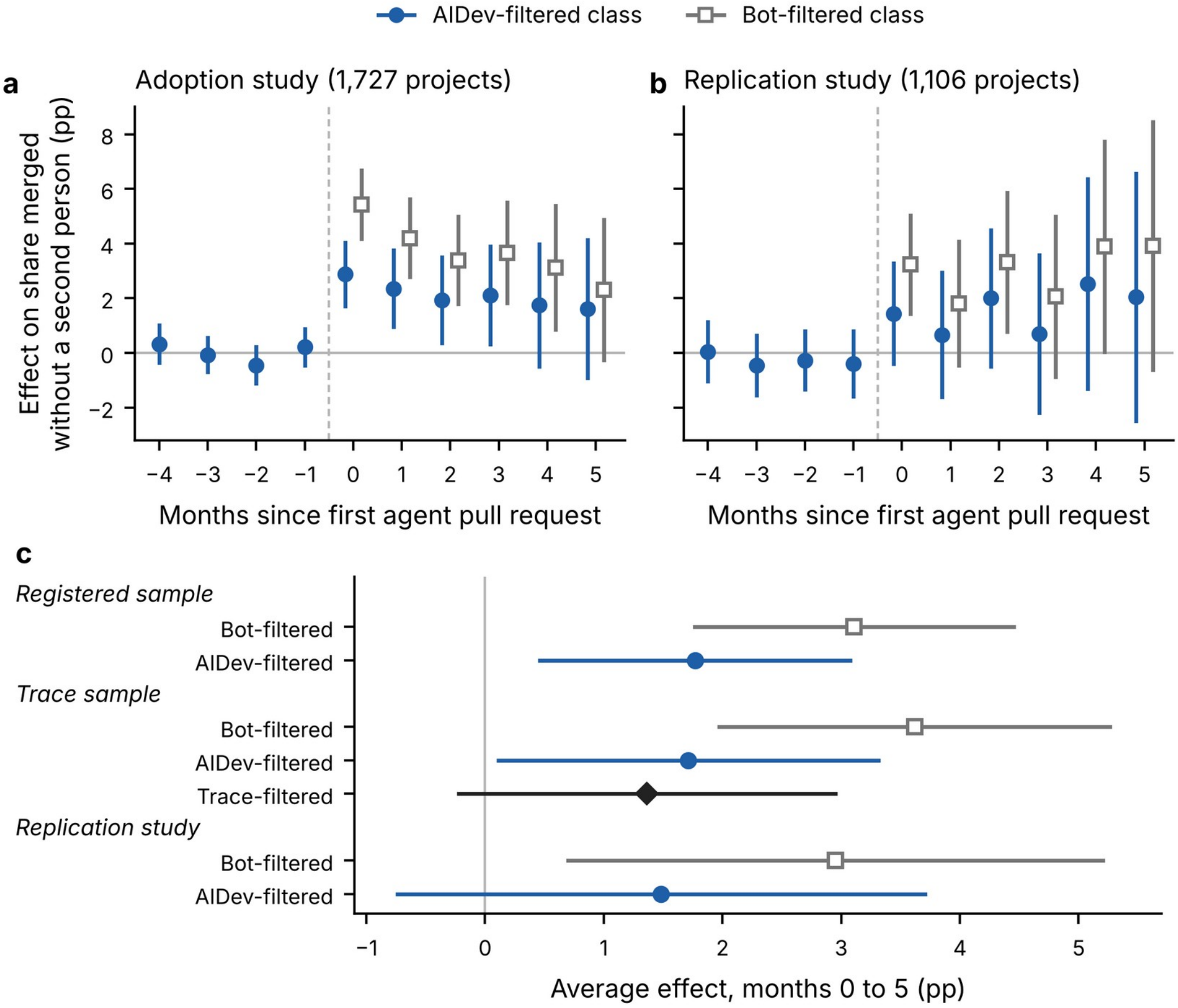

Figure 1. Effect of adoption on the share of human-attributed pull requests merged without a second person, by human class. (a) Adoption study, calendar-window sample, and (b) replication study, by month since the first agent pull request; in both, the base is the average of the four months before adoption, and these months are the same in the two classes. Table S38i gives the months of the registered sample. (c) Average over months 0 to 5 in the registered sample (1,614 repositories; H32), in the trace sample (1,727), which also shows the trace-filtered class, and in the replication study (1,106). Intervals are 95% repository-cluster bootstrap intervals.

**The error also appears when agents are recognized without AIDev.** For the 88,208 pull requests of the trace sample before AIDev is applied, a script reads the branch, description and commits. Leaving out every pull request with a visible trace lowers the estimate by 2.25 points ([1.71, 2.79]), against 1.91 ([1.49, 2.32]) when AIDev decides. Two narrower trace rules give a smaller error, 1.23 and 1.18 points, whose intervals also exclude zero (Table S30c). The check is not independent of AIDev: after adoption, 99.8% of the pull requests that AIDev records carry a trace, so an error with the first rule was to be expected. The projects and their adoption dates still come from AIDev, and neither source sees agent work that leaves no trace (exploratory).

**Two checks did not reveal it.** The pre-trend gate is the same with both classes by construction. A split by type of agent account did not help either: with the bot-filtered class, the effect was as large where the first agent uses its own bot account (+2.99), which the author filter always removes, as where it uses the invoker’s (+3.20), which seemed to speak against misattribution. With the AIDev-filtered class, the two are +2.57 and +1.13 (Table S37b).

## 6.2 RQ1a: the error in projects not analyzed before (replication study)

Of the 2,528 registered repositories, 112 could no longer be found on GitHub and 1,106 of the others met the sample rule, above the registered minimum of 300. All three hypotheses are supported (Table 5). With the bot-filtered class, adoption appears to raise the share merged without a second person by 2.95 points; with the AIDev-filtered class, by 1.48. The attribution error of 1.47 points ([0.93, 2.01], $p < 0.001$; H43) is close to the 1.66 points that the same estimator gives in the adoption study. If owners rather than repositories are resampled, the intervals of the error are [0.87, 2.07] here and [1.28, 2.04] in the adoption study (S38). Recorded agent work makes up more than the registered 20% of the apparent rise in human pull requests (H44; 0.22 of 0.39 log points, Section 6.4). The error is 1.88 points larger ([0.96, 2.79]; H45) where the first agent works from a person’s account.

**Without the correction, this study would have reported an effect and an explanation.** With its registered estimator and the bot-filtered class, the intervals of the adoption effect and of its composition component exclude zero; with the AIDev-filtered class, neither does (S34). This contrast depends on the estimator. Under the rule and base month of the adoption study, neither class shows an effect in these projects, while the error is again clear (Table 4, row 7). The study thus confirms the error; it neither confirms nor excludes an effect.

*Table 5. Replication study (registered, osf.io/xy5us): estimated effects of adoption with two human classes in 1,106 repositories with 5 to 100 stars. Estimator of the calendar-window sample, average over $e = 0, …, 5$; 95% intervals from 999 repository resamples shared by both classes. Drop: share of the first estimate that disappears, shown where that estimate differs from zero; a value above 100% means that the sign of the estimate changes. Pull requests are counted by month of merge. Last column: error and drop that the same estimator gives in the 1,727 repositories of the calendar-window sample (exploratory). Of the 1,106 repositories, 921 with the first class and 882 with the second contribute as adopters (Table S38h). H43 and H45 test the errors, and H44 tests whether the drop in human pull requests exceeds 20%; the other drops were pre-specified and not tested.*

| Outcome | Bot-filtered class | AIDev-filtered class | Attribution error | Drop | Error (drop), adoption study |
| --- | --- | --- | --- | --- | --- |
| Without a second person (H43, pp) | +2.95 [0.70, 5.21] | +1.48 [−0.74, 3.71] | +1.47 [0.93, 2.01] | 50% | +1.66 (43%) |
| – first agent on a person’s account (H45) | +3.11 [0.54, 5.68] | +0.87 [−1.61, 3.35] | +2.24 [1.37, 3.12] | 72% | +2.71 (59%) |
| – first agent on a bot account | +2.70 [−0.01, 5.42] | +2.34 [−0.39, 5.06] | +0.37 [0.14, 0.59] | – | +0.39 (14%) |
| Merged human pull requests (H44, log) | +0.39 [0.31, 0.47] | +0.17 [0.09, 0.24] | +0.22 [0.20, 0.24] | 57% | +0.12 (38%) |
| – without a second person (log) | +0.40 [0.33, 0.47] | +0.19 [0.12, 0.26] | +0.21 [0.18, 0.23] | 52% | +0.13 (41%) |
| – with a second person (log) | +0.10 [0.04, 0.17] | +0.03 [−0.03, 0.09] | +0.07 [0.06, 0.08] | 71% | +0.05 (28%) |

## 6.3 RQ1a: what determines the size of the error

In a given project and month, let $k$ be the share of the pull requests in the bot-filtered class that are recorded agent work (the *contaminated share*). Let $y$ be the outcome’s share in the AIDev-filtered class, $y_A$ its share among the recorded agent pull requests, and $\hat{y}$ its share in the bot-filtered class. Then

$$\hat{y} - y = k\left(y_A - y\right) \tag{1}$$

We call $y_A$ – y the *gap*. The identity is exact in each project-month. Weighted as in the difference-in-differences estimate, the product accounts for 1.09 of the 1.66 points in the calendar-window sample and for 1.24 of the 1.47 points in the replication study. The rest comes from project-months that reach the minimum of three pull requests only when agent work is counted, so the design adds to the error as well. The total does not depend on that minimum: with a minimum of one, two, three or five pull requests, the error stays between 1.64 and 1.72 points (1.47 to 1.58 in the replication study; exploratory, S31). Four things follow.

- *Effects of adoption are misstated from the first month.* Before adoption k is zero, because adoption is dated by the first recorded agent pull request. It is 9.9% and 9.7% in the first two months and 6.0% to 7.4% after that. The error therefore begins when the effect is supposed to begin, and in designs that date adoption in this way no test of earlier trends can detect it. Its sign is that of the gap, and for counts it is always upward. It grows with use, as k does: from the third of projects with the fewest merged agent pull requests to the third with the most, it is 1.16, 1.56 and 2.13 points in the adoption study and 0.17 ([−0.33, 0.66]), 0.89 and 2.92 in the replication study (S38).
- *The average hides a wide spread.* Over the six months from adoption, the error is zero in 45% of the projects of the adoption study and 56% of those of the replication study, and negative in 22% and 16%. The 5% of projects with the largest errors hold more than half of its absolute size. It is also smaller where most pull requests are: weighted by human pull requests, it is 0.29 points ([0.20, 0.38]) and 0.58 ([0.36, 0.81]); if each class is weighted by its own pull requests, it is 0.88 in the adoption study (S30, S38).
- *In our data, the difference between agents and people is understated.* In months with such pull requests, those recorded in AIDev were merged without a second person 8.7 points more often than the others in the same project. Against the bot-filtered class the gap is 5.4 points, because the comparison group then contains the agent’s own work. This direction is not general: it needs misplaced work that resembles the agent group more than the human one (Section 6.4).
- *Both quantities have to be measured within projects and in a study’s own data.* Pooled over the pull requests of these months, k is 4.5%; in the average project-month, which is what an average over projects sees, it is 7.8%. The pooled gap is 39 points, against 16 within projects when months are weighted by k. Neither carried over to the replication study, where k is larger (13.2%; pooled 15.4%) and the weighted gap smaller (9.9 points). With the gap of the adoption study, the identity would have predicted 2.09 points there; the like-for-like value, with project-months weighted equally, is 1.31 (Table S34c).

### 6.4 RQ1a and RQ1b: other outcomes and published results

Table 6 repeats the comparison for other outcomes of the same projects. The estimate for pull requests with no response falls by 1.61 points, that for human pull requests by 0.13 log points and that for maintainers’ own pull requests by 0.15. The share merged within 30 days does not change detectably, and the submissions of incumbent contributors and new authors change little, because agents are run mostly by maintainers. The same error can thus change one result much and leave the next one intact.

**The rise in volume is not an effect of adoption that we can claim.** The number of human pull requests was already growing before adoption ($p = 0.02$ in the adoption study and 0.09 in the replication study; Table S38d). In the registered sample, which selects projects that were active in the month before adoption, the volume estimate even has the opposite sign (−0.44;

S38). We therefore read Tables 5 and 6 for volume only as differences between the two classes. These do not rest on parallel trends, since both classes are identical before adoption.

*Table 6. Estimated effects of adoption with two human classes (exploratory; S31). 95% intervals from 999 repository resamples; the intervals of the differences use resamples shared by both classes. Row 1: registered sample, where the intervals of the two estimates are those of the registered run and that of the difference is from S30; other rows: calendar-window sample. Drop: share of the first estimate that disappears, shown where that estimate differs from zero. Last row: agent pull requests recorded in AIDev and opened from people’s accounts, minus the human class, in the same repository and month after adoption; here the error understates the difference, by 37%. pp = percentage points; log = log points of log(1 + count per month) or log(1 + median hours).*

| Outcome | Bot-filtered class | AIDev-filtered class | Attribution error | Drop |
|---|---|---|---|---|
| Merged without a second person (H32, pp) | +3.11 [1.73, 4.48] | +1.77 [0.43, 3.10] | +1.34 [1.05, 1.63] | 43% |
| Merged without a second person (pp) | +3.82 [2.37, 5.28] | +2.16 [0.75, 3.58] | +1.66 [1.35, 1.97] | 43% |
| No response within 30 days (pp) | +3.63 [2.19, 5.08] | +2.02 [0.61, 3.43] | +1.61 [1.31, 1.92] | 44% |
| Merged within 30 days (pp) | +0.47 [−0.62, 1.56] | +0.61 [−0.47, 1.69] | −0.14 [−0.32, 0.04] | – |
| Merged with a bot review (pp) | +3.96 [1.72, 6.20] | +3.63 [1.39, 5.86] | +0.33 [0.14, 0.52] | 8% |
| Human pull requests created, merged or not (log) | +0.31 [0.25, 0.36] | +0.18 [0.12, 0.23] | +0.13 [0.12, 0.14] | 41% |
| – by incumbent maintainers | +0.32 [0.26, 0.38] | +0.17 [0.11, 0.22] | +0.15 [0.14, 0.16] | 47% |
| – by incumbent contributors | −0.01 [−0.06, 0.03] | −0.02 [−0.07, 0.02] | +0.01 [0.01, 0.01] | – |
| – by new authors | +0.47 [0.37, 0.57] | +0.43 [0.33, 0.53] | +0.04 [0.03, 0.05] | 9% |
| Median lead time (log) | −0.21 [−0.30, −0.12] | −0.17 [−0.25, −0.08] | −0.04 [−0.06, −0.03] | 20% |
| Agent minus human, merged without a second person (pp) | +5.44 [4.06, 6.81] | +8.65 [6.93, 10.38] | −3.22 [−3.79, −2.65] | – |

**Counting agent work as human also matters for a published estimate.** Zhang et al. associate adoption with fewer distinct human contributors per pull request. The fall is 0.048 with its primary reference month and 0.019 with the other, 10% and 4% of the earlier level. They ask whether it may be partly mechanical, because agent pull requests opened from developers’ accounts are counted. To test this, they compare projects with a high and a low share of such pull requests, and the result is inconclusive (−0.013, [−0.083, 0.057]) [87]: these projects also differ in size, as the authors note, and the interval is wide. We instead take the pull requests out of each project, so that every project is compared with itself. We ran their design on their public data (2,246 adopting and 3,798 matched control repositories, Sun–Abraham estimates [78], average over months 1 to 12 after adoption) and changed only which pull requests count as human (S36). On their own panel, their script returns their estimates. We then removed the pull requests that AIDev records, 5.1% of those counted as human in the average project-month after adoption. The fall becomes 0.036 ([0.021, 0.050]) or 0.007 ([−0.007, 0.022]), which is 26% or 62% smaller; the differences are 0.013 ([0.010, 0.015]) and 0.012 ([0.010, 0.014]). If the pull requests

that carry one of the study’s own agent signatures are removed too, the first estimate is 0.028 ([0.013, 0.043]) and the second disappears (−0.001, [−0.015, 0.014]). The absolute change is about the same with both reference months; recorded agent work thus accounts for most of the smaller published estimate and about a quarter of the larger one. The study’s other primary outcome, the share of newcomers among contributors, shows no detectable change in either corrected version (S36).

**Here the error comes mostly from volume.** The outcome divides by the number of pull requests, and removing as many pull requests at random as the recorded and signed ones lowers the estimate by 0.017, against 0.020. The outcome thus reacts to the volume that agents add, as the authors suspected, and not to who wrote it. With month −2 as reference, the estimate left is as large as the difference already present in month −1 (S36). In our registered sample, with our estimator, a similar outcome falls by 8.3% with the bot-filtered class and by 2.1% with the AIDev-filtered class. All these analyses are exploratory; we fixed the rule for removing pull requests before we saw their results.

**In direct comparisons, the error was small.** From the studies of the systematic search, we could recompute the results of five more (exploratory; S39), all on AIDev’s human sample. Of its 6,618 pull requests, AIDev also records 86 as agent work, and 277 (4.2%) carry a marker that an AI tool writes itself. We obtained the published values and then removed the recorded and marked pull requests. In the first study, human pull requests are larger than agent ones, with a Cliff’s delta between 0.28 and 0.54 on five measures of size [54]; these values fall by 2.5% to 6.2%. The odds ratio of a follow-up fix goes from 1.41 ([1.03, 1.95], with intervals that resample repositories) to 1.43 ([1.04, 1.97]), and from 1.62 ([0.94, 2.78]) to 1.71 ([0.98, 2.98]) for verified fixes [79]; the hazard ratio of a change to a line written by human-supervised agents from 0.89 ([0.61, 1.29]) to 0.90 ([0.62, 1.31]) [61]; and the weight of submitter attributes in explaining merges [84] from 69.0% to 69.6%. People still change logging more often than agents in 45 of 77 projects [55]. Every direction and every ranking stays. Some of these contrasts cannot be told from no difference once repositories are resampled, but this holds with and without the removal (Table S39b). We left out a sixth study [46] because we did not obtain the published size of its human group.

The contrast has a reason. In a comparison, misplaced work changes one group in proportion to its share. In a study of adoption, it enters the human class only after adoption, so everything it contributes is read as an effect. The direction differs too. In the first study, removing agent work makes the difference between agents and people smaller, not larger, because the misplaced pull requests are larger than those of either group (S36). The small errors also belong to early data: AIDev’s human sample ends in June 2025, and its marked share rose from 2.0% in January to 8.0% in June. In our own data, which run until March 2026, a direct comparison was off by 37% (Table 6). The infrastructure study shows why the level of comparison matters: agent pull requests without disclosure are merged more often than human ones in its pooled data (87.4% against 78.9%), but 4.0 points less often within the same repositories [5].

### 6.5 RQ2: what remains of the effect of adoption

With the AIDev-filtered class, the estimates in Table 4 lie between +0.2 and +2.2 points.

**The two samples do not establish what remains.** The registered estimate is +1.77 points ([0.43, 3.10]). In the replication study, it is +1.48 ([−0.74, 3.71]) with that study’s registered estimator, and +0.18 ([−2.03, 2.40]) under the rule and base month of the adoption study. Under that rule, both samples together give +1.27 ([0.09, 2.45]), an average of +1.80 and +0.18. No trend is detected in the eight months before adoption ($p = 0.81$); if an earlier trend may nevertheless continue in a straight line [64], the estimate is +1.21 ([−0.20, 2.62]; S38). With the estimator of the replication study, the inverse-variance average of the two samples is +1.97 ([0.78, 3.15]; Table S34d). The evidence thus leans toward a small rise but depends on rule and base.

**Without the correction, the effect would have looked firmer.** With the bot-filtered class and a linear trend allowed, both samples together give +2.38 ([0.95, 3.82]), and the interval still excludes zero when the slope may also change by 0.05 points a month. With the AIDev-filtered class, the interval just includes zero; in the adoption study alone, it just excludes it (+1.71, [0.01, 3.42]; Table S38b).

**The remaining estimate also depends on the sample and on the trend before adoption.** Other selection rules and bases give +1.22 to +2.16 points (S23), rules that keep only projects with many merged agent pull requests give up to +4.33 (Table S28b), and two placebo comparisons show no change (Table S33b). In the registered sample alone, the interval includes zero once the slope of the trend may change by more than 0.02 points from one month to the next, and extending the slope of the last two months gives an uninformative estimate (−0.04, [−4.15, 4.07]; S38). By size, the effect is +5.3 points ([1.7, 8.9]) in the smallest third of projects and −0.5 ([−2.1, 1.2]) in the largest; weighted by pull requests, it cannot be told from zero. It is not detected where branch rules require an approving review (S33). What remains therefore describes the average small or mid-sized project, not the bulk of merged code.

**Replacement of human work.** The corrected effect is too low if agents took over changes that people used to merge themselves (Section 4.2). If a quarter of the recorded agent pull requests were such replacements, the effect would be +2.83 points ([1.40, 4.25]) instead of +2.16 in the calendar-window sample, and +2.18 ([−0.06, 4.42]) instead of +1.48 in the replication study. The data do not show that people’s own work fell. In the 782 projects that allow the comparison, incumbent authors with recorded agent pull requests submitted more of their own after adoption (+0.15 log points a month, [0.10, 0.20]; other active incumbents −0.01, [−0.04, 0.02]), and the share of these merged without a second person rose rather than fell (+2.9 points, [1.6, 4.2], against +0.3, [−0.6, 1.2]). The replication study shows the same pattern (S38). This does not settle the question. The two groups are defined by what they did after adoption, and agent work that AIDev does not record would raise both numbers for the people who use agents.

**Wrong labels.** Two published audits by people show how far AIDev’s labels can be off. In one, 6.2% of 325 merged pull requests recorded as agent work were human, and 4.9% could not be judged [62]. If as many of the pull requests that we removed were human work, 11.1% if those that could not be judged count as human, the error would be 1.36 points instead of 1.66 (1.09 instead of 1.47 in the replication study). In the other, 5.5% of the pull requests that AIDev labels as human showed undetected agent work [61]. If the same held for our human class after adoption, with the gap that we observe, the remaining effect would be between +1.2 and +1.7 points instead of +2.16 (S38). Both calculations assume that mislabeled pull requests are merged like the recorded agent ones, and the second that there was none before adoption.

### 6.6 RQ2: what lies behind the remaining effect

Whatever remains could reflect less review of the same authors’ work or a shift in whose work is merged. Our evidence points weakly to the shift (S33, Figure S7). In an exploratory decomposition, a total of +2.24 points ([0.18, 4.31]) splits into +0.14 of behavior ([−0.96, 1.25]) and +2.10 of composition ([0.25, 3.95]); about half of the composition part is a decline in the control group, and the replication study does not confirm the split. In the registered studies, adoption raises the share of human-attributed pull requests with a visible AI trace by 4.0 points ([3.3, 4.7]; H35), 3.0 of which are traces of the tool that dates adoption. Among untraced pull requests, the share merged without a second person rises by 1.4 points ([−0.2, 2.9]; one-sided $p = 0.044$; H36), which is weak evidence. Within the same repository and author, traced and untraced pull requests are merged this way equally often, within ±5 points (H37, two one-sided tests [71]), and authors with traced work have a share 30.1 points higher than other authors on their untraced work ([27.9, 32.4]; H38), in part because of merge rights and activity. We detect no change in what incumbent contributors submit or in how often it is merged (H40 to H42, not supported).

# 7 DISCUSSION

## 7.1 Answers to the research questions

**RQ1a**
Counting recorded agent work as human raises our main estimate from 1.8 to 3.1 points. A registered study in 1,106 other projects finds a difference of 1.5 points. The error is concentrated in a minority of projects and is smaller when large projects weigh more. It makes an effect that our data do not establish look firmer.

**RQ1b**
In our data, the error hides part of the difference between agents and people (5.4 points instead of 8.7). In five published comparisons on early data it is small, and its direction depends on what the misplaced work looks like.

**RQ2**
What remains is not established. The registered estimate is 1.8 points. The second sample gives 1.5 points, with an interval that includes zero, and 0.2 under the rule of the first; averages of both samples lie between 1.2 and 2.0, and whether their intervals exclude zero depends on the rule and on the trend allowed. We do not claim that adoption raises the share merged without a second person, nor that it does not.

**A published estimate.** In the data and design of [87], recorded agent work accounts for most of the smaller of the two reported estimates and about a quarter of the larger one (exploratory), mostly through volume. Their finding that fewer people stand behind each pull request holds when agent pull requests are part of the count; for human work alone, the evidence is weaker. The authors raised this question themselves, and their openly shared data made the test possible.

**The size depends on the design.** Where we could recompute published results, the error was large in an effect of adoption and small in direct comparisons on early data. A study that reports its effects of adoption with and without signed agent commits also shows a large difference [60]. Studies of adoption, and samples from 2026, therefore need the check most.

**Is the result mechanical?** Largely, yes. That a human class with agent work in it measures agents too follows from Equation (1), and in a study that dates adoption by the first agent pull request the error must begin at adoption. The size does not follow, nor that the error is easy to miss. Recorded agent work that made up 7.8% of the human class in the average project-month added between 0.29 and 1.66 points in the same sample, depending on the weights, and passed a registered test of earlier trends; one outcome of the same projects, the share merged within 30 days, did not change detectably.

**What it changes in practice.** A difference of 1.3 to 1.7 points on a level of about 31% is small for a single team. It matters for the conclusion: with only bots excluded, one would report a thinning of the four-eyes control after adoption with some confidence and might add review rules for that reason; with recorded agent work excluded as well, the same data give much weaker support.

**What the remedy can and cannot do.** Removing recorded agent pull requests is most of the remedy that public data allow: leaving out visible AI traces as well lowers the estimate by a further 0.35 points. AI assistance that leaves no trace remains in every human class, including ours.

### 7.2 Implications

**Researchers.** Excluding bot accounts is not enough to define human work, as others have argued [24, 67]. We suggest four steps:

1. Remove the agent pull requests that a dataset records, matching on repository and pull-request number. AIDev’s identifier is not the one that GitHub’s GraphQL API returns for a pull request.
2. Report how many the match finds. Ours found almost none, without any warning.
3. Check the rest for AI traces.
4. Report the main estimate at each level of attribution, with an interval for the difference.

The function human_baseline in four-eyes-verify does the first two and warns when the identifiers are of different kinds, and trace_rule does the third. Like other analytic choices in empirical software engineering, which can change or reverse a published result [12], the definition of the human class should be visible in what is reported. Effects estimated per repository should also be reported next to pull-request-weighted ones.

**Practitioners.** Count AI-assisted pull requests by their traces, not only by agent accounts: in our sample of up to four pull requests per project and month, one in six pull requests opened from people’s accounts after adoption carried a trace, including those that AIDev records. Because agent work is concentrated in few people, we suggest reporting the share merged without a second person by author as well. We did not test whether this improves code.

**Tool builders.** Most of the measurement cost disappears if AI tools record provenance when they act: a stable identity on every commit, who invoked each run, and where the diff was reviewed. Today, most such work leaves only an optional trailer or notice.

## 8 THREATS TO VALIDITY

We follow the usual classification [82]. Threats specific to stages 1 to 10 are discussed in S19 and S35.

**Construct validity.**

- *Verification.* The outcome counts GitHub events only, and the resulting error can go either way. Review done elsewhere makes the share merged without a second person too high. A review or approval that an agent posts from a person’s account counts as that person’s and makes it too low; at one startup, 27% of the merges under a review gate rested only on approvals of this kind [49]. We did not measure them. If they became more common after adoption, the effect of adoption is understated. A merge without a second person is not necessarily unread, and in single-maintainer projects no second person may exist; the adoption effect is similar where at least two or three humans merged before adoption (S27).
- *Agent attribution.* Attribution comes from AIDev. No person has checked the labels of our samples, although 99.8% of the recorded pull requests carry a trace; Section 6.5 applies the error rates of two published audits. Agent pull requests that AIDev misses still count as human. The error also appears when agents are recognized from traces (Section 6.1), but this check is exploratory and not independent of AIDev, and the replication study uses AIDev only.
- *Literature search.* Table 1 rests on codes by a language model that no person has checked, and a second model disagrees with about half of the codes on whether agent work can remain (Section 2.5). The first reading alone included 52 studies, 48 of them with a rule under which agent work can remain, against 53 of 56 after the third reading. The search covers arXiv and missed studies that meet the criteria; papers that appeared only in proceedings, such as [31], are missing. No main claim rests on it.

- *Trace rule.* No human raters checked its precision, and its recall cannot be measured, because AI work without a trace is invisible. H35 to H39 depend on it; the main claim (H43 to H45) does not. A strict rule that counts only markers the tools themselves write keeps 87% of the traces and leads to the same conclusions for H35 and H37–H39 (S28).
- *Assistance by a language model.* Claude helped to write the analysis code (see Use of Generative AI). To limit errors, every registered script was hashed before its run, the main analyses were rerun from the replication package with identical results, which shows that the code can be repeated and not that it is right, and the smoothness intervals and the reanalysis of the human sample were checked with a second implementation (S36, S38). The identifier mismatch shows that such errors can still occur in code that runs without a warning.

**Internal validity.**

- *Adoption study.* The remaining effect rests on parallel trends and would not survive modest deviations from them (Section 6.5). The attribution error does not rest on this assumption, because the two classes are the same before adoption and among the controls (Section 6.1).
- *Adoption dates and controls.* AIDev covers six agents, and pull-request records miss much agent use that commits show [39]. Some adoption dates are therefore late, and some repositories that serve as controls may already use agents; no repository in our design never adopts. In the calendar-window sample, 272 of 1,727 repositories carry a trace before their recorded adoption. If they leave the control group from their first trace on, the error stays at 1.66 points and the remaining effect is +2.34 ([0.86, 3.82]); if their adoption is dated by the first trace, the two are 1.59 and +2.46 ([0.98, 3.95]; S38). The traces come from up to four pull requests a month, so earlier use can be missed.
- *Trace study.* An earlier trend cannot be excluded for H36 (Section 6.6).
- *Lost repositories.* In the adoption study, 246 repositories without human pull requests were most likely renamed or transferred, and in the replication study 112 no longer exist under their recorded name. If these are projects that changed owners as they grew, our samples lean toward stable projects; both human classes lose the same repositories, so the comparison between them is affected less than the remaining effect.

**External validity.** The samples are public GitHub repositories with human-invoked agents used until March 2026; the replication study covers projects with 5 to 100 stars and the others projects with more than 100. The identity of Section 6.3 holds in general, but the size of the error holds only for the projects and outcomes we measured. The adoption study needs repositories with at least five human pull requests before adoption and ten merged agent pull requests, and enterprise pipelines with automated invocation are absent. The minimum of ten agent pull requests selects projects that went on to use agents, and the error grows with use (Section 6.3); projects with fewer were not collected, and their error is probably smaller.

**Conclusion validity.**

- *Sequence of stages.* Each stage was designed after the previous results were known (S22), and the replication study after the error was known. Stages 1 to 8 were frozen and hashed but not registered publicly; the claims of this article rest on stages 11 to 15, which were. All stages were run within two weeks, and the searches and reanalyses of S36 and S39 within days after them.
- *Multiple testing.* H43 to H45, on which the main claim rests, remain significant under Holm correction across all 42 tested hypotheses. H32, H34 and H36 do not, so the remaining effect is supported within its registered family only.

- *Deviations.* The correction of Section 5.4 was made after the outcomes of stages 9–14 were known. The other deviations concern data collection (S21, S33); those of the submission study were recorded after its analysis had run.
- *Exploratory analyses.* The decomposition, the robustness checks and the class comparisons outside the replication study were exploratory, many added after the registered analyses, with uncorrected intervals.

## 9 CONCLUSION

Studies of coding agents need to know whose work they count as human. We followed more than 1,600 projects through adoption and estimated the same effects with two human classes. When only bot accounts are excluded, adopting an agent appears to raise the share of pull requests merged without a second person by 3.1 points; without the agent pull requests that AIDev records, the estimate is 1.8 points. A registered study in 1,106 projects that we had not examined found a difference of 1.5 points. Removing recorded agent work also shrinks a published effect of adoption, recomputed on its authors’ own data, mostly because fewer pull requests are counted, while published direct comparisons change little. In each project and month, the error equals the contaminated share times the gap. It begins at adoption, so tests of earlier trends cannot detect it.

Our data do not establish what remains. The second sample gives 1.5 points with an interval that includes zero, and 0.2 under the rule of the first. Researchers should verify whose work their human class contains and report effects at each level of attribution, and AI tools should record their provenance on every commit.

## DATA AVAILABILITY

An open-source tool, `four-eyes-verify` (MIT license), computes the measures, the decomposition, the diagnostic and the check of the human class from AIDev, CodAGE or any repository’s pull-request records. The plans, scripts, sampling frames and hashes of stages 9–15 are registered at https://osf.io/krwtn, https://osf.io/3vdsb, https://osf.io/wzv67, https://osf.io/xd623, https://osf.io/yfr5g, https://osf.io/vt2k3 and https://osf.io/xy5us. The supplementary material (S0–S40) accompanies this article. The replication package, provided to reviewers and to be deposited on Zenodo with a DOI on acceptance, contains all scripts, the frozen plans of stages 1–8 with their hashes, the collector versions used after deviations, with notes, the material of stage 15 with a script that repeats its analysis from the pseudonymized panel, the scripts of stages 11, 12 and 14 as registered and as corrected (Section 5.4), the scripts of the comparison without AIDev in S30, of the literature search and the reanalyses in S36 and S39, with tables derived from the public data of [87] and [54], and of the robustness checks in S31 and S38, a map from each table and figure to its script and output, single analysis outputs, repository samples and derived tables. Raw GitHub data are redistributed only as identifiers, commit hashes and check-run conclusions, in line with platform terms; AIDev is available from its maintainers [45].

## ETHICS

The study analyzes public repository metadata and version-control history; no developers were contacted. Public account names were processed. In the exploratory analyses of who produces traced work, the e-mail addresses of commit authors were used transiently to link pull requests to the same person, and account names were matched across two collections for the person-level comparison of Table S33c. No account name or e-mail address is reported, and the replication package stores authors and mergers only as sequential identifiers within each repository. The files that describe human-attributed pull requests contain no pull-request identifiers; these are kept only for agent pull requests. The data are nevertheless pseudonymized, not anonymous, because some rows could still be matched to the public records on GitHub. Because the study involves no interaction with people and uses only data that the account holders published, we did not seek review by an institutional ethics committee.

## USE OF GENERATIVE AI

In line with the ACM Policy on Authorship, we disclose that generative AI tools (Claude, Anthropic; gpt-oss-20b, OpenAI) were used to assist with the analysis code, the literature search and its coding, and the preparation of the manuscript. Where a model produced labels or codes, the corresponding sections say so (Section 2.5, S13 and S39). The authors take full responsibility for the content of this article.

## REFERENCES

[1] Shyam Agarwal, Courtney Miller, Christian Kästner, and Bogdan Vasilescu. 2026. 3100 opinions on code review in an AI world: Building causal theory from practitioner discourse. arXiv:2607.07980. https://arxiv.org/abs/2607.07980

[2] Shyam Agarwal, Hao He, and Bogdan Vasilescu. 2026. AI IDEs or autonomous agents? Measuring the impact of coding agents on software development. In *Proceedings of the 23rd International Conference on Mining Software Repositories (MSR ’26)*. ACM, 857–862. https://doi.org/10.1145/3793302.3793589

[3] Alberto Bacchelli and Christian Bird. 2013. Expectations, outcomes, and challenges of modern code review. In *Proceedings of the 35th International Conference on Software Engineering (ICSE)*, 2013. 712–721. https://doi.org/10.1109/ICSE.2013.6606617

[4] Lisanne Bainbridge. 1983. Ironies of automation. *Automatica* 19, 6 (1983), 775–779. https://doi.org/10.1016/0005-1098(83)90046-8

[5] Amine Barrak, Emna Ksontini, and Charles Wehbe. 2026. Do AI coding agents write infrastructure as code like humans? An empirical study of GitHub pull requests. arXiv:2610.34613. https://arxiv.org/abs/2610.34613

[6] Gabriele Bavota and Barbara Russo. 2015. Four eyes are better than two: On the impact of code reviews on software quality. In *Proceedings of the IEEE International Conference on Software Maintenance and Evolution (ICSME)*, 2015. 81–90. https://doi.org/10.1109/ICSM.2015.7332454

[7] Olga Baysal, Oleksii Kononenko, Reid Holmes, and Michael W. Godfrey. 2016. Investigating technical and non-technical factors influencing modern code review. *Empirical Software Engineering* 21, 3 (2016), 932–959. https://doi.org/10.1007/s10664-015-9366-8

[8] Joel Becker, Nate Rush, Beth Barnes, and David Rein. 2025. Measuring the impact of early-2025 AI on experienced open-source developer productivity. arXiv:2507.09089. https://arxiv.org/abs/2507.09089

[9] Kirill Borusyak, Xavier Jaravel, and Jann Spiess. 2024. Revisiting event-study designs: Robust and efficient estimation. *Review of Economic Studies* 91, 6 (2024), 3253–3285. https://doi.org/10.1093/restud/rdae007

[10] Brantly Callaway and Pedro H. C. Sant’Anna. 2021. Difference-in-differences with multiple time periods. *Journal of Econometrics* 225, 2 (2021), 200–230. https://doi.org/10.1016/j.jeconom.2020.12.001

[11] Donald T. Campbell. 1979. Assessing the impact of planned social change. *Evaluation and Program Planning* 2, 1 (1979), 67–90. https://doi.org/10.1016/0149-7189(79)90048-X

[12] Nathan Cassee and Robert Feldt. 2026. Exploring the garden of forking paths in empirical software engineering research: A multiverse analysis. *ACM Transactions on Software Engineering and Methodology* 35, 10 (2026), 1–26. https://doi.org/10.1145/3799711

[13] Fiona Chen and James Stratton. 2026. Artificial intelligence in the firm: Bottlenecks in software production. Working paper, Harvard University. SSRN 7765398 (revised 11 December 2026). https://doi.org/10.2139/ssrn.7765398

[14] Mert Demirer, Leon Musolff, and Liyuan Yang. 2026. Writing code vs. shipping code: Productivity effects across generations of AI coding tools. NBER Working Paper 35275 (revised September 2026). https://doi.org/10.3386/w35275

[15] Tapajit Dey, Sara Mousavi, Eduardo Ponce, Tanner Fry, Bogdan Vasilescu, Anna Filippova, and Audris Mockus. 2020. Detecting and characterizing bots that commit code. In Proceedings of the 17th International Conference on Mining Software Repositories (MSR ’20). 209–219. https://doi.org/10.1145/3379597.3387478

[16] DORA. 2024. *Accelerate State of DevOps Report 2024*. Google Cloud. Retrieved from https://dora.dev/research/2024/dora-report/

[17] DORA. 2025. *State of AI-Assisted Software Development 2025*. Google Cloud. Retrieved from https://services.google.com/fh/files/misc/2025_state_of_ai_assisted_software_development.pdf

[18] Kacper Duma, Patryk Wróblewski, Jagoda Bobińska, Julia Winiarska, and Piotr Przymus. 2026. These aren’t the reviews you’re looking for: How humans review AI-generated pull requests. In *Proceedings of the International Conference on Evaluation and Assessment in Software Engineering (EASE)*, 2026. https://arxiv.org/abs/2605.02273

[19] Nicole Forsgren, Jez Humble, and Gene Kim. 2018. *Accelerate: The Science of Lean Software and DevOps: Building and Scaling High Performing Technology Organizations. IT Revolution, Portland, OR.*

[20] Nicole Forsgren, Margaret-Anne Storey, Chandra Maddila, Thomas Zimmermann, Brian Houck, and Jenna Butler. 2021. The SPACE of developer productivity. *ACM Queue* 19, 1 (2021), 20–48. https://doi.org/10.1145/3454122.3454124

[21] Haoyu Gao, Peerachai Banyongrakkul, Hao Guan, Mansooreh Zahedi, and Christoph Treude. 2026. On autopilot? An empirical study of human–AI teaming and review practices in open source. In *Proceedings of the 23rd International Conference on Mining Software Repositories (MSR)*, 2026. 777–781. https://doi.org/10.1145/3793302.3793573

[22] Taher A. Ghaleb. 2026. AgenTag: Attribution of AI coding agents from behavioral fingerprints. arXiv:2608.00966. https://arxiv.org/abs/2608.00966

[23] Taher A. Ghaleb. 2026. CodAGE: A dataset of coding agent-generated GitHub events. Hugging Face dataset (CC BY 4.0). https://huggingface.co/datasets/taher-ghaleb/CodAGE

[24] Taher A. Ghaleb. 2026. Fingerprinting AI coding agents on GitHub. In Proceedings of the 23rd International Conference on Mining Software Repositories (MSR ’26). arXiv:2601.17406. https://arxiv.org/abs/2601.17406

[25] Paul Goldsmith-Pinkham, Isaac Sorkin, and Henry Swift. 2020. Bartik instruments: What, when, why, and how. *American Economic Review* 110, 8 (2020), 2586–2624. https://doi.org/10.1257/aer.20181047

[26] Mehdi Golzadeh, Alexandre Decan, Damien Legay, and Tom Mens. 2021. A ground-truth dataset and classification model for detecting bots in GitHub issue and PR comments. Journal of Systems and Software 175 (2021), 110911. https://doi.org/10.1016/j.jss.2021.110911

[27] Mahmut Furkan Gön, Burak Yetiştiren, and Eray Tüzün. 2024. Towards unmasking LGTM smells in code reviews: A comparative study of comment-free and commented reviews. In *Proceedings of the IEEE International Conference on Software Maintenance and Evolution (ICSME)*, 2024. 163–174. https://doi.org/10.1109/ICSME58944.2024.00025

[28] Charles A. E. Goodhart. 1975. Problems of monetary management: The U.K. experience. In Papers in Monetary Economics, Vol. 1. Reserve Bank of Australia, Sydney, 1–20.

[29] Zvi Griliches and Haim Regev. 1995. Firm productivity in Israeli industry 1979–1988. *Journal of Econometrics* 65, 1 (1995), 175–203. https://doi.org/10.1016/0304-4076(94)01601-U

[30] Md Asif Haider and Thomas Zimmermann. 2026. Understanding dominant themes in reviewing agentic AI-authored code. In *Proceedings of the 23rd International Conference on Mining Software Repositories (MSR), Mining Challenge*, 2026. 742–746. https://doi.org/10.1145/3793302.3793566

[31] Muhammad Hamza, Dominik Siemon, and Wardah Naeem Awan. 2026. Does working with AI agents change how developers code, test, and review? In Proceedings of the 20th International Symposium on Empirical Software Engineering and Measurement (ESEM 2026). LIPIcs, Vol. 394, 67:1–67:13. https://doi.org/10.4230/LIPIcs.ESEM.2026.67

[32] Sabrina Haque, Sarvesh Ingale, and Christoph Csallner. 2026. An empirical study of tests in agentic pull requests. In Proceedings of the 23rd International Conference on Mining Software Repositories (MSR ’26). ACM, 929–933. https://doi.org/10.1145/3793302.3793604

[33] Hao He, Courtney Miller, Shyam Agarwal, Christian Kästner, and Bogdan Vasilescu. 2026. Speed at the cost of quality: How Cursor AI increases short-term velocity and long-term complexity in open-source projects. In *Proceedings of the 23rd International Conference on Mining Software Repositories (MSR ’26)*, 2026. ACM, 181–193. https://doi.org/10.1145/3793302.3793349

[34] Hao He, Shyam Agarwal, Yegor Denisov-Blanch, Pavel Azaletskiy, Sanmi Koyejo, and Bogdan Vasilescu. 2026. AI writes faster than humans can review: A longitudinal study of an enterprise “2×” mandate. arXiv:2607.01904v4. https://arxiv.org/abs/2607.01904

[35] Sture Holm. 1979. A simple sequentially rejective multiple test procedure. *Scandinavian Journal of Statistics 6, 2 (1979), 65–70. https://www.jstor.org/stable/4615733*

[36] Kosei Horikawa, Hao Li, Yutaro Kashiwa, Youssef Esseddiq Ouatiti, Mohammed Sayagh, Bram Adams, Hajimu Iida, and Ahmed E. Hassan. 2026. Agent or human? Detecting commits by AI coding agents in the absence of authorship signatures. arXiv:2610.36229. https://arxiv.org/abs/2610.36229

[37] Carlos E. Jimenez, John Yang, Alexander Wettig, Shunyu Yao, Kexin Pei, Ofir Press, and Karthik Narasimhan. 2024. SWE-bench: Can language models resolve real-world GitHub issues? In Proceedings of the International Conference on Learning Representations (ICLR), 2024. arXiv:2310.06770. https://arxiv.org/abs/2310.06770

[38] Yasutaka Kamei, Emad Shihab, Bram Adams, Ahmed E. Hassan, Audris Mockus, Anand Sinha, and Naoyasu Ubayashi. 2013. A large-scale empirical study of just-in-time quality assurance. *IEEE Transactions on Software Engineering* 39, 6 (2013), 757–773. https://doi.org/10.1109/TSE.2012.70

[39] Arsham Khosravani and Audris Mockus. 2026. Detecting AI coding agents in open source: A validated multi-method census of 180 million repositories. arXiv:2606.24429. https://arxiv.org/abs/2606.24429

[40] Leonard Kleinrock. 1975. *Queueing Systems, Volume 1: Theory*. Wiley.

[41] Oleksii Kononenko, Olga Baysal, Latifa Guerrouj, Yaxin Cao, and Michael W. Godfrey. 2015. Investigating code review quality: Do people and participation matter? In *Proceedings of the IEEE International Conference on Software Maintenance and Evolution (ICSME)*, 2015. 111–120. https://doi.org/10.1109/ICSM.2015.7332457

[42] Obada Kraishan. 2026. Not all agents are equal: Code quality and post-merge maintenance across five autonomous coding agents in the wild. arXiv:2609.17598. https://arxiv.org/abs/2609.17598

[43] Thomas Kwa, Ben West, Joel Becker, Amy Deng, Katharyn Garcia, Max Hasin, Sami Jawhar, Megan Kinniment, Nate Rush, Sydney Von Arx, Ryan Bloom, Thomas Broadley,

Haoxing Du, Brian Goodrich, Nikola Jurkovic, Luke Harold Miles, Seraphina Nix, Tao Lin, Chris Painter, Neev Parikh, David Rein, Lucas Jun Koba Sato, Hjalmar Wijk, Daniel M. Ziegler, Elizabeth Barnes, and Lawrence Chan. 2025. Measuring AI ability to complete long software tasks. In Advances in Neural Information Processing Systems (NeurIPS 2025). https://doi.org/10.52202/085713-3086

[44] Hao Li, Haoxiang Zhang, and Ahmed E. Hassan. 2025. The rise of AI teammates in software engineering (SE) 3.0: How autonomous coding agents are reshaping software engineering. arXiv:2507.15003. https://arxiv.org/abs/2507.15003

[45] Hao Li, Haoxiang Zhang, and Ahmed E. Hassan. 2026. AIDev: Studying AI coding agents on GitHub. In *Proceedings of the 23rd International Conference on Mining Software Repositories (MSR ’26)*. ACM, 1029–1033. https://doi.org/10.1145/3793302.3797249. Dataset version v5: https://huggingface.co/datasets/hao-li/AIDev

[46] Ziyou Li, Razvan Mihai Popescu, and Maliheh Izadi. 2026. Characterizing human-agent dynamics in agent-authored pull requests. arXiv:2612.33959. https://arxiv.org/abs/2612.33959

[47] John D. C. Little. 1961. A proof for the queuing formula: $L = \lambda W$. *Operations Research* 9, 3 (1961), 383–387. https://doi.org/10.1287/opre.9.3.383

[48] David Manheim and Scott Garrabrant. 2018. Categorizing variants of Goodhart’s law. arXiv:1803.04585. https://arxiv.org/abs/1803.04585

[49] Adam Manji. 2026. Who approved this? Coding agents, human accounts, and merge-gate evidence at a fintech startup. arXiv:2610.28683. https://arxiv.org/abs/2610.28683

[50] Iren Mazloomzadeh, Mohammad Mehdi Morovati, and Foutse Khomh. 2026. How do AI coding agents contribute to software development? An empirical study of agentic pull requests. arXiv:2607.21832. https://arxiv.org/abs/2607.21832

[51] Shane McIntosh, Yasutaka Kamei, Bram Adams, and Ahmed E. Hassan. 2014. The impact of code review coverage and code review participation on software quality: A case study of the Qt, VTK, and ITK projects. In *Proceedings of the 11th Working Conference on Mining Software Repositories (MSR)*, 2014. 192–201. https://doi.org/10.1145/2597073.2597076

[52] Roberto Milanese, Francesco Salzano, Angelica Spina, Antonio Vitale, Remo Pareschi, Fausto Fasano, and Mattia Fazzini. 2026. Human-agent versus human pull requests: A testing-focused characterization and comparison. In Proceedings of the 23rd International Conference on Mining Software Repositories (MSR ’26). arXiv:2601.21194. https://arxiv.org/abs/2601.21194

[53] Hussein Mozannar, Gagan Bansal, Adam Fourney, and Eric Horvitz. 2024. Reading between the lines: Modeling user behavior and costs in AI-assisted programming. In *Proceedings of the CHI Conference on Human Factors in Computing Systems (CHI ’24)*, 2024. ACM. https://doi.org/10.1145/3613904.3641936

[54] Daniel Ogenrwot and John Businge. 2026. How AI coding agents modify code: A large-scale study of GitHub pull requests. In Proceedings of the 23rd International Conference on Mining Software Repositories (MSR ’26). arXiv:2601.17581. https://arxiv.org/abs/2601.17581. Replication package: https://doi.org/10.5281/zenodo.18363153

[55] Youssef Esseddiq Ouatiti, Mohammed Sayagh, Hao Li, and Ahmed E. Hassan. 2026. Do AI coding agents log like humans? An empirical study. arXiv:2604.09409. https://arxiv.org/abs/2604.09409

[56] Raja Parasuraman and Victor Riley. 1997. Humans and automation: Use, misuse, disuse, abuse. *Human Factors* 39, 2 (1997), 230–253. https://doi.org/10.1518/001872097778543886

[57] Raja Parasuraman and Dietrich H. Manzey. 2010. Complacency and bias in human use of automation: An attentional integration. *Human Factors* 52, 3 (2010), 381–410. https://doi.org/10.1177/0018720810376055

[58] Sida Peng, Eirini Kalliamvakou, Peter Cihon, and Mert Demirer. 2023. The impact of AI on developer productivity: Evidence from GitHub Copilot. arXiv:2302.06590. https://arxiv.org/abs/2302.06590

[59] Giovanni Pinna, Jingzhi Gong, David Williams, and Federica Sarro. 2026. Comparing AI coding agents: A task-stratified analysis of pull request acceptance. In *Proceedings of the 23rd International Conference on Mining Software Repositories (MSR ’26)*, 2026. ACM, 792–796. https://doi.org/10.1145/3793302.3793576

[60] Alexander Quispe and Kevin Xu. 2026. Agentic delegation and the language frontier of software developers: A model and evidence from Claude Code on GitHub. arXiv:2605.25438. https://arxiv.org/abs/2605.25438

[61] Musfiqur Rahman, Mahi Begoug, and Emad Shihab. 2026. Revisiting the survival of agent-attributed code: How measurement choices decide the verdict. arXiv:2611.21784. https://arxiv.org/abs/2611.21784

[62] Musfiqur Rahman, Mahi Begoug, and Emad Shihab. 2026. Will it survive? Deciphering the fate of AI agent-authored code in open source. arXiv:2601.16809v3. https://arxiv.org/abs/2601.16809

[63] Maliha Noushin Raida and Daqing Hou. 2026. Early adoption of agentic coding tools by GitHub projects. In *KDD 2026 Workshop on Agentic Software Engineering (SE 3.0)*. https://arxiv.org/abs/2607.14037

[64] Ashesh Rambachan and Jonathan Roth. 2023. A more credible approach to parallel trends. *Review of Economic Studies* 90, 5 (2023), 2555–2591. https://doi.org/10.1093/restud/rdad018

[65] Peter C. Rigby and Christian Bird. 2013. Convergent contemporary software peer review practices. In *Proceedings of ESEC/FSE*, 2013. ACM, 202–212. https://doi.org/10.1145/2491411.2491444

[66] Romain Robbes, Théo Matricon, Thomas Degueule, Andre Hora, and Stefano Zacchiroli. 2026. Agentic much? Adoption of coding agents on GitHub. *ACM Transactions on Software Engineering and Methodology 35, 11 (2026), 1–44.* https://doi.org/10.1145/3822180

[67] Romain Robbes, Théo Matricon, Thomas Degueule, Andre Hora, and Stefano Zacchiroli. 2026. Promises, perils, and (timely) heuristics for mining coding agent activity. In Proceedings of the 23rd International Conference on Mining Software Repositories (MSR ’26). arXiv:2601.18345. https://arxiv.org/abs/2601.18345

[68] W. S. Robinson. 1950. Ecological correlations and the behavior of individuals. *American Sociological Review* 15, 3 (1950), 351–357. https://doi.org/10.2307/2087176

[69] Daniel Russo. 2026. For coding agents, the repository matters. arXiv:2606.28235. https://arxiv.org/abs/2606.28235

[70] Caitlin Sadowski, Emma Söderberg, Luke Church, Michal Sipko, and Alberto Bacchelli. 2018. Modern code review: A case study at Google. In *Proceedings of the 40th International Conference on Software Engineering: Software Engineering in Practice (ICSE-SEIP)*, 2018. 181–190. https://doi.org/10.1145/3183519.3183525

[71] Donald J. Schuirmann. 1987. A comparison of the two one-sided tests procedure and the power approach for assessing the equivalence of average bioavailability. *Journal of Pharmacokinetics and Biopharmaceutics* 15, 6 (1987), 657–680. https://doi.org/10.1007/BF01068419

[72] Junji Shimagaki, Yasutaka Kamei, Shane McIntosh, David Pursehouse, and Naoyasu Ubayashi. 2016. Why are commits being reverted? A comparative study of industrial and open source projects. In *Proceedings of the IEEE International Conference on Software Maintenance and Evolution (ICSME)*, 2016. 301–311. https://doi.org/10.1109/ICSME.2016.83

[73] Auste Simkute, Lev Tankelevitch, Viktor Kewenig, Ava Elizabeth Scott, Abigail Sellen, and Sean Rintel. 2025. Ironies of generative AI: Understanding and mitigating productivity loss in human-AI interaction. *International Journal of Human–Computer Interaction* 41, 5 (2025), 2898–2919. https://doi.org/10.1080/10447318.2024.2405782

[74] E. H. Simpson. 1951. The interpretation of interaction in contingency tables. *Journal of the Royal Statistical Society: Series B* 13, 2 (1951), 238–241. https://doi.org/10.1111/j.2517-6161.1951.tb00088.x

[75] Jacek Śliwerski, Thomas Zimmermann, and Andreas Zeller. 2005. When do changes induce fixes? In *Proceedings of the 2005 International Workshop on Mining Software Repositories (MSR)*, 2005. https://doi.org/10.1145/1083142.1083147

[76] Mohammad Wathiq Soualhi and Basem Suleiman. 2026. Co-modifying application code and deployment infrastructure: A causal study of AI agent pull requests. arXiv:2610.12849. https://arxiv.org/abs/2610.12849

[77] Marilyn Strathern. 1997. “Improving ratings”: Audit in the British university system. *European Review* 5, 3 (1997), 305–321.

[78] Liyang Sun and Sarah Abraham. 2021. Estimating dynamic treatment effects in event studies with heterogeneous treatment effects. Journal of Econometrics 225, 2 (2021), 175–199. https://doi.org/10.1016/j.jeconom.2020.09.006

[79] Wannita Takerngsaksiri, Nhat Duong, and Scott Barnett. 2026. Who finishes the job? A study of follow-up fixes and commit authorship on AI coding agent pull requests. arXiv:2609.26847. https://arxiv.org/abs/2609.26847

[80] Patanamon Thongtanunam, Shane McIntosh, Ahmed E. Hassan, and Hajimu Iida. 2017. Review participation in modern code review: An empirical study of the Android, Qt, and OpenStack projects. *Empirical Software Engineering* 22, 2 (2017), 768–817. https://doi.org/10.1007/s10664-016-9452-6

[81] Miku Watanabe, Hao Li, Yutaro Kashiwa, Brittany Reid, Hajimu Iida, and Ahmed E. Hassan. 2026. On the use of agentic coding: An empirical study of pull requests on GitHub. ACM Transactions on Software Engineering and Methodology 35, 10 (2026), 1–24. https://doi.org/10.1145/3798166

[82] Claes Wohlin, Per Runeson, Martin Höst, Magnus C. Ohlsson, Björn Regnell, and Anders Wesslén. 2012. *Experimentation in Software Engineering*. Springer. https://doi.org/10.1007/978-3-642-29044-2

[83] Weiwei Xu, Xuanning Cui, Hengzhi Ye, and Minghui Zhou. 2026. Decoupling code complexity from newcomer participation: A causal study of AI coding agent adoption in OSS. arXiv:2607.01810. https://arxiv.org/abs/2607.01810

[84] Haruhiko Yoshioka, Takahiro Monno, Haruka Tokumasu, Taiki Wakamatsu, Yuki Ota, Nimmi Weeraddana, and Kenichi Matsumoto. 2026. Let’s make every pull request meaningful: An empirical analysis of developer and agentic pull requests. In *Proceedings of the 23rd International Conference on Mining Software Repositories (MSR ’26)*. ACM, 747–751. https://doi.org/10.1145/3793302.3793567

[85] Haoran Yu, Lifei Liu, Xiaochong Jiang, Yuwen Jia, Su Wang, Pin Qian, and Yihang Chen. 2026. Habituation at the gate: Rising approval and declining scrutiny in human review of AI agent code. In *KDD 2026 Workshop on Agentic Software Engineering (SE 3.0)*. https://arxiv.org/abs/2606.22721

[86] Haoran Yu, Xiaochong Jiang, Lifei Liu, Su Wang, Pin Qian, and Yihang Chen. 2026. Beyond Simpson’s paradox: A cascade of confounders in AI agent pull-request co-authorship. In *KDD 2026 Workshop on Agentic Software Engineering (SE 3.0)*. https://arxiv.org/abs/2606.22711

[87] Weixing Zhang, Bowen Jiang, Tianhai Liu, Jialong Li, and Anne Koziolek. 2026. Augmentation with dilution? A large-scale empirical study of human contributor ecosystems after AI coding agent adoption. arXiv:2606.26289v2. https://arxiv.org/abs/2606.26289. Replication package: https://doi.org/10.5281/zenodo.23887338

[88] Weixing Zhang, Bowen Jiang, Xiaoliang Zhang, Sirui Liu, Tianhai Liu, Jialong Li, and Anne Koziolek. 2026. Who guards the gatekeepers? Human oversight in open-source development with AI coding agents. To appear at the 20th International Conference on Cooperative and Human Aspects of Software Engineering (CHASE 2027). arXiv:2612.34508. https://doi.org/10.5445/IR/1000201041

# SUPPLEMENTARY MATERIAL 1. STUDIES OF HUMAN-ATTRIBUTED WORK

This supplement accompanies the article and comes in two files. Its sections, tables and figures carry the prefix S. Section, table and figure references without the prefix, and reference numbers in brackets, point to the article and its bibliography. SQ1 to SQ4 are the questions of stages 1 to 10 (S14, S35); RQ1 and RQ2 are those of the article. The registrations and the scripts number the stages. The article calls five of them by name: the eleventh stage is the adoption study, the twelfth the trace study, the thirteenth the author study, the fourteenth the submission study and the fifteenth the replication study. The bot-filtered class excludes only bot and agent accounts from human work; the AIDev-filtered class also excludes the pull requests that AIDev records. The scripts use different bootstrap seeds, so the interval of the same estimate can differ slightly between tables.

## S0. Guide to this supplement

Sections keep the numbers that the registered plans and hashed scripts use, and are grouped in two files (Table S0). This file holds the studies of human-attributed work, on which the article rests; Supplement 2 holds the ten earlier stages.

*Table S0. Parts of the supplement.*

| File and part | Sections | Contents |
| --- | --- | --- |
| 1, A. Studies of human-attributed work | S33, S34, S25, S26 | Full designs, deviations and results of stages 11 to 15 |
| 1, B. The attribution error | S30, S31, S36, S39 | The correction, the comparison of human classes, other outcomes, a systematic search and published results recomputed |
| 1, C. Robustness | S23, S24, S27, S28, S38 | Checks of the remaining effect and of the decomposition |
| 1, D. Measures and model | S40, S12, S20, S37 | Verification measures and decomposition, survival-based measures, formal model, diagnostic |
| 1, E. Chronology and evidence | S22, S32 | Order and dates of decisions; claims with their evidence |
| 2. Stages 1–10 | S35, S14–S17, S21, S29, S1–S11, S13, S18, S19 | Designs, results and tables of the stages on agent pull requests, with the pilot |

# PART A. STUDIES OF HUMAN-ATTRIBUTED WORK (STAGES 11–15)

## S33. Full designs and results of stages 11 to 14

This section gives the full designs, deviations and results of stages 11 to 14, which the article summarizes. Stage 15 is described in S34.

**What the freezing does and does not establish.** The stages reuse one collection and analysis pipeline, which is why fifteen of them could be run between 11 and 24 December 2026. They were run in sequence, and each was designed after the results of the previous ones were known; the supplementary material lists each design decision with its date (S22). Freezing guarantees that, within a stage, the population, outcome definitions and model were fixed before outcomes were computed and that the stage was run once; the replication package lets readers check that the frozen files produced the reported numbers. It does not guard against the choice of which stage to run next, and for stages 1–8, whose plans were not deposited with a third party, the hashes establish integrity but not timing. We therefore report every frozen hypothesis with its outcome (Table S35a), apply Holm correction [35] within stages and across stages 1–8, and label every other analysis as exploratory. Under Holm correction across all 42 tested hypotheses of the fifteen stages, every result reported as supported remains so except H14, H15, H32, H34 and H36. Stages 9–15 remove the timing limitation for their own hypotheses: each was registered publicly on OSF with its scripts and hashes before any of its outcomes were computed. The tenth and eleventh stages were registered before any of their data were collected, the twelfth before its trace data were collected, the thirteenth before any of its data were collected, the fourteenth before its unmerged pull requests were collected, and the fifteenth before any human pull request of its repositories was collected. OpenAI Codex pull requests were excluded from verification outcomes from stage 2 on, a decision taken after stage 1 (S21).

Table S33a. The frozen-plan stages, run in this order. Times are UTC freezing times; stages 1–7 use AIDev v5 (AIDev-pop, data to March 2026); stage 8 uses CodAGE. Stages 9–15 were registered publicly on OSF (osf.io/krwtn, osf.io/3vdsb, osf.io/wzv67, osf.io/xd623, osf.io/yfr5g, osf.io/vt2k3, osf.io/xy5us); their times are the registration times.

| St. | Frozen | Repositories | Unit | Analyzed | Hyp. |
|---|---|---|---|---|---|
| 1 | 2026-12-11 22:36 | 100 held-out, stratified by intensity | landed change | 64 repos | H1, H1b, H3 |
| 2 | 2026-12-12 19:35 | 2,238 held-out | repository–agent cell | 1,946 repos | H4, H5 |
| 3 | 2026-12-12 19:45 | stage-2 repositories; 80 sampled for H6 | repository-month; change | 1,258 repos; 63 for H6 | H6, H7, H8 |
| 4 | 2026-12-12 21:41 | 731 not used before | repository–agent cell | 300 repos | H9, H10 |
| 5 | 2026-12-12 22:02 | 60 sampled Python repositories | pull request | 39 repos | H11 |
| 6 | 2026-12-12 22:21 | all non-fork AIDev-pop repositories | repository-month | 808 repos | H12, H13 |
| 7 | 2026-12-13 07:21 | stage-2 repositories | repository–agent cell | 1,829 repos | H14, H15 |
| 8 | 2026-12-13 08:18 | CodAGE, repositories not in AIDev-pop | repository–agent cell | 17,456 repos | H16, H17 |
| 9 | 2026-12-13 12:05 | invoker–repository pairs in AIDev-pop and CodAGE; 100 sampled for CI | pull request | 2,386 + 500 repos | H18–H24 |

| St. | Frozen | Repositories | Unit | Analyzed | Hyp. |
| --- | --- | --- | --- | --- | --- |
| 10 | 2026-12-13 18:57 | Copilot pull requests merged April–June 2026 (GitHub API) | pull request; repository | 3,360 repos | H25–H31 |
| 11 | 2026-12-13 20:04 | 3,418 AIDev-pop adopters; human pull requests (GitHub API) | repository-month | 1,614 repos | H32–H34 |
| 12 | 2026-12-20 22:06 | 1,727 stage-11 repositories; 83,436 sampled human pull requests (GitHub API) | repository-month | 1,727 repos | H35, H36 |
| 13 | 2026-12-21 22:12 | the same 1,727 repositories; 64,870 human pull requests merged April–September 2026 (GitHub API) | pull request; author | 1,675 repos | H37–H39 |
| 14 | 2026-12-22 17:50 | the same 1,727 repositories; 1,843,844 human pull requests created January 2025–February 2026, merged or not (GitHub API) | repository-month | 1,727 repos | H40–H42 |
| 15 | 2026-12-24 15:31 | 2,528 AIDev repositories with 5 to 100 stars; human pull requests merged January 2025–March 2026 (GitHub API) | repository-month | 1,106 repos | H43–H45 |

### Eleventh stage (adoption study): deviation

Deviation. The registered collector stopped whenever GitHub answered a paginated query with a body that was not JSON, and a restart loop then re-collected the 2,115th repository from its start. From that repository on, collection used a version that retries such responses and writes a repository only once it is complete; query, sample, order, window and stopping rule are unchanged, and duplicate records are removed by pull-request id in the registered analysis, which was run once, unchanged.

### Eleventh stage: exploratory analyses

After the eleventh stage had been run, we asked two questions its registration did not. First, agents that open pull requests from the invoking user’s account (Claude Code, OpenAI Codex, Cursor) could leave agent pull requests missing from AIDev in the human class. Agents that use their own bot account (Copilot, Devin, Jules) cannot, because the author filter removes them. We therefore estimate the effect separately by the first agent’s account type. Second, to separate less review of the same people’s work from a shift in who contributes (S40.2), we classify authors by their merged human pull requests before adoption, for each adoption cohort and in treated and control repositories alike. Incumbent maintainers had also merged at least one pull request, incumbent contributors had not, and new authors had no merged pull request before adoption. We estimate effects on the outcome and on log monthly volume within each class. Both analyses reuse the registered sample, estimator and bootstrap and report two-sided, uncorrected p-values.

## Twelfth stage (trace study): design

The twelfth stage was registered on OSF (osf.io/xd623) on 20 December 2026, after the exploratory count analyses of the eleventh stage and before any trace data were collected; the plan, the collector and the analysis script are attached to the registration with their SHA-256 hashes. It uses the 1,727 repositories of the calendar-window sample (article Section 5.4). For each repository-month from January 2025 to March 2026, up to four human pull requests, defined as in the eleventh stage, were drawn in an order fixed by a hash of the repository and pull-request number, 88,208 in all; every one was still available. Under the correction of article Section 5.4, the 4,772 that AIDev records as agent pull requests are left out, which leaves a random sample of 83,436 human-attributed pull requests. For each, the collector read the head branch name, the description and the first ten commits with their messages and authors. A pull request is *traced* if its branch starts with an agent prefix (such as `claude/`, `cursor/` or `copilot/`), if a Co-authored-by trailer names an AI tool, if its description or a commit message carries a generated-with notice (such as “Generated with Claude Code”), or if a commit author belongs to an AI tool. The rule detects only visible traces and is a lower bound on AI assistance.

H35 states that adoption raises the share of traced pull requests; H36 that, among pull requests without a trace, adoption raises the share merged without a second person. Both are one-sided with Holm correction and use the estimator of the eleventh stage with a base pooled over the four months before adoption; H35 supported with H36 not supported would favor unrecorded AI assistance, H36 supported would favor thinner review of comparable work net of visible AI assistance, and both supported would mean that both contribute.

## Thirteenth stage (author study): design

Exploratory analyses of the twelfth stage suggest that traced work is merged alone because of who writes it, not because it is AI-assisted. Their author identity was approximated from commit e-mails, and their outcomes had been seen. The thirteenth stage tests this reading on data that nobody had collected. It was registered on OSF (osf.io/yfr5g, 21 December 2026, 22:12 UTC) before any of its data were collected, with its plan, collector, analysis script and sample hashed.

Sample. The 1,727 repositories of the calendar-window sample, each resolved by its GitHub identifier to its current name. All pull requests merged between 1 April and 30 September 2026, after the end of all other data, were retrieved with their author, merger and the first 30 reviews and comments; pull requests by bots and agent accounts were excluded. AIDev v5 ends in March 2026, so agent pull requests opened from people’s accounts cannot be excluded in this stage; traced pull requests include them. Up to eight per repository-month were sampled in an order fixed by a hash, and their branch, description and first ten commits were read. The trace rule is the corrected rule of S23d, fixed before collection, and the author is the pull request’s own author, hashed per repository.

## Fourteenth stage (submission study): design

The decomposition attributes most of the rise to composition, and contributors’ merged pull requests fall after adoption (Table S37b). Merged data alone cannot tell whether contributors submitted less, which would support the composition reading, or were merged and answered less because maintainers’ attention went to their own AI-assisted work, which would be review displaced from contributors. The fourteenth stage collects the pull requests that were never merged. It was registered on OSF (osf.io/vt2k3, 22 December 2026, 17:50 UTC) before these pull requests were collected; the registration discloses that the merged pull requests of the same window had been analyzed before.

Sample and measures. The 1,727 calendar-window repositories and all human-attributed pull requests created from January 2025 to February 2026: merged ones from the eleventh-stage collection, plus pull requests that were never merged or were merged after 31 March 2026, collected with their reviews and comments and their times. These newly collected pull requests are 301,535 of the 1,843,844 analyzed (16.4%); the others had been analyzed, as merged pull requests, in the eleventh stage. A pull request is merged within 30 days if it was merged no later than 30 days after creation, and has no response within 30 days if it was not merged by another person and no other non-bot account reviewed or commented on it within 30 days. Incumbent contributors are defined, for each cohort, as in Table S37b.

Hypotheses (one-sided, Holm correction across the three, the estimator of the eleventh stage by creation month with a base pooled over the four months before adoption). After adoption, incumbent contributors’ 30-day merge rate falls (H40), the share of their pull requests with no response from another person rises (H41), and their monthly submissions fall (H42). The registration fixed the reading in advance: H42 supported alone supports the composition reading; H40 or H41 supported means that review was displaced from contributors’ work; otherwise there is no detectable change in contributors’ submissions, merge rate or responses.

Deviations. The registered collector was run as four parallel processes over disjoint parts of the repository list, and the 19 repositories for which a search had returned an error were collected again with the same collector; the records of their first attempt were replaced. Both steps used the registered collector unchanged and were completed before the analysis script’s single run; the plan asked for deviations to be recorded on OSF before that run, but these were recorded only after it. For pull requests merged up to March 2026, review and comment times had not been collected, so any response by another account counts for H41, whatever its time, as registered.

## Further checks

After the first fourteen stages we ran further checks, none registered (S28). They repeat the decomposition under other weights, in subgroups by size and by number of mergers, without the adoption month, and on pre-adoption months as a placebo. They replace the rule of ten merged agent pull requests by March 2026, which is stricter for late adopters, with a rule over a fixed window, and date adoption by the first agent pull request or the first visible AI trace. They hold merge role, activity or the person constant in comparisons between authors and between agent and human pull requests. A strict trace rule counts only markers that AI tools themselves write. The scripts were hashed before their first run, except for one short follow-up; some results were already known, as S28 records. All were rerun with the correction of article Section 5.4. Two scripts added after the correction compare the human classes before and after it on the same repository resamples, so that every difference has its own interval: one estimates the main effect at successive levels of exclusion (S30), the other repeats the other estimates with both classes (S31).

## Holm correction across stages

Holm correction was pre-specified within each of stages 1–8. As a stricter check, we applied it once across the sixteen hypotheses of those stages that were tested, the equivalence test H1b included. Under this correction, H4, H5, H7, H8, H9 and H10 remain significant; H14 and H15 ($p = 0.009$ and 0.011) do not, so we treat them as convergent evidence rather than as independent confirmations. Stages 9–15 were preregistered with Holm correction across their own tested hypotheses.

## Eleventh stage: sample

Of the 3,418 registered repositories, 3,417 were collected (a package registry whose collection failed was excluded as registered). The registered rules then dropped three groups of repositories, leaving 1,614 analyzed, above the registered minimum of 300:

298 without human pull requests. Of these, 246 were most likely renamed or transferred, and they could be the projects that matured fastest. We did not resolve them by repository identifier, so they are missing from every analysis of stages 11 to 14.

1,227 with fewer than five human pull requests before adoption.

278 without a defined base month.

## Eleventh stage: less review, or different contributors

**Less review, or different contributors?** Within the same incumbent people, the effect splits unevenly (Table S37b). Incumbent maintainers’ own pull requests were merged without a second person 1.13 points more often after adoption ([−0.06, 2.32], $p = 0.063$). Incumbent contributors, who cannot merge their own work, showed no change in the outcome (+0.43, [−0.70, 1.57]) but had 0.23 log points fewer pull requests merged per month; their share of human pull requests fell from 26.4% to 14.8%, and new authors made up 16.1%. Because contributor pull requests almost always have a second person, this shift can raise the no-second-person share even if the same people’s work is reviewed as before. A formal decomposition by author class on the calendar-window sample (S23) gives both parts a role: of the effect there (+2.16 points), +0.90 ([−0.00, 1.81]) comes from changes in each author class’s no-second-person share and +1.26 ([0.25, 2.28]) from the shift in class composition. Author classes are coarse, however. Part of the within-class change is a shift between authors of the same class: some maintainers write more and others less.

**Three samples.** The registered analysis requires at least five human pull requests in the four months before adoption and at least three in the base month (1,614 repositories). The calendar-window sample requires at least five in January–April 2025, the same rule for every unit (1,727). The decomposition requires only the first condition of the registered rule, because it pools the four pre-adoption months and needs no base month. In all, 1,892 repositories meet it; 65 of them belong to the March 2026 cohort, which has no not-yet-treated controls, and 4 have no human-attributed pull requests after adoption, leaving 1,823. All 1,614 registered repositories are among them. The adoption effect on the unverified share in this specification is +2.24 points ([0.18, 4.31]). Of these, behavior accounts for +0.14 ([−0.96, 1.25]) and composition for +2.10 ([0.25, 3.95]; Table S23e).

We detect no average change in how much second-person review the same authors’ work receives. The interval of the behavior component excludes a contribution above +1.25 points and below −0.96. This is not a demonstration of no change: we set no equivalence margin for it, and the estimate is a difference between two rises. Before the comparison with controls, behavior rose by 1.37 points in adopting repositories and by 1.23 in those not yet treated, while composition changed by +0.99 and −1.11, respectively. Relative to controls, the point estimates place almost all of the rise in a shift of merged work toward the people who merge alone, and away from those who leave or merge less. The evidence is weaker than the point estimates suggest: the composition interval starts just above zero, and the behavior share of the rise is not pinned down (bootstrap 95% interval [−1.42, 0.70]). With period 1 shortened to four months, so that both periods have the same length, the split is similar: behavior +0.34 ([−0.55, 1.19]) of a +2.66-point change (S24).

## Eleventh stage: which projects carry the rise

**Which projects carry the rise? (exploratory).** The estimates above give every repository the same weight. Table S33b repeats the decomposition under other weights and in subgroups (S28). Weighted by pre-adoption pull requests, neither the rise (+0.24, [−1.23, 1.71]) nor its composition component (−0.18, [−1.57, 1.22]) can be distinguished from zero; nor can the calendar-window estimate weighted by each month’s pull requests (+0.78, [−0.42, 1.97]; S23). Weighted estimates are dominated by a few very large projects: the top 1% of repositories hold 24% of the pull requests. With weights capped at the 95th percentile, composition is +0.63 ([−0.40, 1.66]). The rise is concentrated in the smallest and middle thirds and is not detected in the largest, although the change in the smallest third is itself imprecise here. It is larger where at most one person merged before adoption than where at least two did. In single-merger projects a shift in composition has a mechanical reading: the only person who can merge produces more of the merged work. The behavior component is close to zero in most rows but not in all: in the middle third it is +1.52 ([0.21, 2.83]), so less review of the same authors’ work is not excluded for every kind of project. The result therefore describes the average project, not a shift in the bulk of merged code.

**Not only single-merger projects.** In 590 repositories of the decomposition sample (32.4%) at most one person merged before adoption, so no second person may be available at all. The adoption effect does not rest on them. In the calendar-window sample it is +2.41 points ([1.12, 3.70]) in the 1,174 repositories with at least two human mergers before adoption and +2.74 ([1.30, 4.18]) in the 944 with at least three (S27). The composition reading as a whole rests on exploratory analyses of merged pull requests. The thirteenth stage supports one part of it on new data (article Section 6.6); the fourteenth did not support its registered prediction about contributors’ submissions (article Section 6.6).

Table S33b. The behavior–composition decomposition under other weights, in subgroups, and in placebo periods (exploratory; S28). Percentage points; adopting repositories relative to not-yet-treated repositories; 95% repository-cluster bootstrap intervals (999 resamples). The first row repeats Table S23e with another bootstrap seed, so its intervals differ slightly. Size is the number of human-attributed pull requests in the four months before adoption.

| Specification | Repos | Change | Behavior | Composition |
| --- | --- | --- | --- | --- |
| All, equal weights | 1,823 | +2.24 [0.15, 4.34] | +0.14 [−0.96, 1.25] | +2.10 [0.25, 3.95] |
| Weighted by pull requests | 1,823 | +0.24 [−1.23, 1.71] | +0.42 [−0.31, 1.15] | −0.18 [−1.57, 1.22] |
| Weighted, capped at the 95th percentile | 1,823 | +0.74 [−0.64, 2.11] | +0.11 [−0.70, 0.91] | +0.63 [−0.40, 1.66] |
| Smallest third (≤ 32) | 617 | +3.41 [−1.45, 8.27] | −0.75 [−3.34, 1.84] | +4.16 [0.03, 8.28] |
| Middle third (33–142) | 599 | +3.85 [0.68, 7.03] | +1.52 [0.21, 2.83] | +2.33 [−0.36, 5.02] |

| Specification | Repos | Change | Behavior | Composition |
| --- | --- | --- | --- | --- |
| Largest third (> 142) | 607 | −0.85 [−3.06, 1.36] | +0.03 [−1.08, 1.14] | −0.88 [−2.94, 1.19] |
| At most one merger before adoption | 590 | +4.33 [0.52, 8.13] | +0.61 [−1.03, 2.25] | +3.72 [0.27, 7.16] |
| At least two mergers | 1,233 | +0.93 [−1.29, 3.15] | −0.13 [−1.55, 1.29] | +1.06 [−0.80, 2.91] |
| At least three mergers | 988 | +2.50 [0.54, 4.45] | +0.74 [−0.43, 1.91] | +1.76 [0.32, 3.21] |
| Adoption month excluded | 1,655 | +1.88 [−0.41, 4.16] | +0.16 [−1.01, 1.32] | +1.72 [−0.27, 3.71] |
| Adoption dated by first agent pull request or first trace | 1,438 | +2.37 [0.38, 4.37] | −0.45 [−1.62, 0.72] | +2.82 [1.08, 4.57] |
| Placebo: months −8..−5 against −4..−1 | 679 | +0.07 [−1.97, 2.10] | −0.32 [−1.32, 0.69] | +0.38 [−1.30, 2.07] |
| Placebo: months −4, −3 against −2, −1 | 1,485 | −0.27 [−1.33, 0.80] | +0.01 [−0.52, 0.55] | −0.28 [−1.20, 0.64] |

### Eleventh stage: sample rule, timing, cohorts, rules and lead time

**Is the effect produced by how the sample and base month were chosen?** The registered rule selects repositories, and fixes each one’s base, on activity just before their own adoption. With a rule that is the same for every unit (at least five human pull requests merged in January–April 2025), the effect is +2.09 points with the registered base and +2.16 with a base pooled over four months (Table S23). The pooled base on the registered sample gives less (+1.22, [−0.16, 2.60]). The sample also requires ten merged agent pull requests by March 2026, which leaves late adopters less time to qualify. A fixed window of two months, the same for every cohort, gives larger effects (+3.61 with at least five and +4.33 with at least ten; S28). Projects below ten in all were not collected, so nothing here describes light use.

**Timing.** A burst of activity that brings both the agent and more self-merged work could produce part of the effect. Two placebo comparisons between pre-adoption periods show no change (Table S33b). Dating adoption by the first visible AI trace where it comes earlier (272 of 1,727 repositories) gives +2.46 points ([1.00, 3.92]). Leaving out the adoption month lowers the two-period estimate from +2.24 to +1.88, whose interval then includes zero ([−0.41, 4.16]). A burst that lasts for months would not be excluded by these checks. Robustness to violations of parallel trends is weak: in a relative-magnitudes analysis [64] the effect remains significant only if deviations after adoption stay below 0.25 (registered sample) or 0.35 (calendar-window sample) times the largest change between adjacent pre-adoption months.

Effects differ across cohorts, from −0.81 ([−4.98, 3.37]) for January 2026 to +5.59 ([1.66, 9.52]) for October 2025; without the last two cohorts, whose controls are few, the estimate is +2.20. By tertile of pre-adoption human pull requests it is +5.3 points ([1.7, 8.9]; 12% of the base level), +2.9 ([0.7, 5.2]) and −0.5 ([−2.1, 1.2]). The point estimates rise with agent use (S23), but the registered test of that gradient, H33, is not supported.

**Where is the effect not detected?** We read each repository’s branch rules in December 2026, after adoption (exploratory). In the 527 calendar-window repositories whose rules require an approving review, the effect is +0.37 points ([−1.76, 2.49]); in the 1,200 without such a rule it is

+3.29 ([1.50, 5.09]; difference −2.93, [−5.68, −0.18]). Nor is it detected in the 554 repositories whose rules require only status checks (−0.12, [−2.25, 2.00]). The rules therefore mark projects with more formal governance rather than the four-eyes control itself, and classic branch protection is not visible to outside readers. Without a required review, the effect survives weighting by pull requests (+2.50, [0.18, 4.81]).

**Volume and lead time.** Merged human pull requests rose by 0.19 log points on average over six months, and their median lead time fell by 0.17 log points ([−0.25, −0.08]; Table S23b). Within pull requests merged with and without a second person the fall is smaller (−0.10 in both), so part of the faster delivery is the changed mix of pull requests, not faster handling of comparable work.

### Twelfth stage (trace study): results

Both hypotheses were supported (Table S33d). Among all pull requests opened from people’s accounts in adopting repositories, 1.6% carried a visible AI trace in the four months before adoption and 16.6% in the six months after. More than half of these are agent pull requests that AIDev records, nearly all of which carry a trace (99.8%). Among the human-attributed pull requests that remain, 7.4% carry one. The difference-in-differences estimate for these is +4.0 percentage points (95% CI [3.3, 4.7]), with flat pre-adoption estimates (−0.2) and a jump in the adoption month that persists. Claude Code and Copilot account for most traces. Traced pull requests were merged without a second person in 43.8% of cases after adoption (55.9% for maintainers’ own), untraced ones in 27.7%, against 27.5% before adoption. Among untraced pull requests the share merged without a second person rose by 1.4 points ([−0.2, 2.9]; one-sided $p = 0.044$, supported under Holm), a small and uncertain residual: its two-sided interval includes zero, and it does not survive correction across all 42 tested hypotheses. The registration fixed the reading: with both hypotheses supported, unrecorded AI assistance and less review of comparable work both contribute. The second contribution may be as small as zero or as large as 2.9 points. In the same sample, the share merged without a second person rose by 1.7 points overall, and the share of pull requests that are both traced and merged without a second person by 1.8.

*Table S33d. Twelfth stage (registered, osf.io/xd623). Callaway–Sant’Anna average effects, not-yet-treated controls, base pooled over the four months before adoption; 999 repository-cluster bootstrap resamples. H35 and H36 are one-sided with Holm correction across the two; secondary rows are not tested.*

| Quantity (calendar-window sample, e = 0..5) | Effect (pp) | 95% CI | one-sided p |
| --- | --- | --- | --- |
| H35: share of human-attributed pull requests with an AI trace | +4.01 | [+3.30, +4.73] | <0.001 |
| H36: share merged without a second person, untraced pull requests | +1.36 | [−0.20, +2.93] | 0.044 |
| Share merged without a second person, all sampled pull requests | +1.71 | [+0.12, +3.30] | 0.017 |
| Share both traced and merged without a second person | +1.75 | [+1.24, +2.26] | <0.001 |
| Share traced, maintainers’ pull requests | +4.28 | [+3.47, +5.08] | <0.001 |
| Pre-adoption (e = −4..−2): traced / untraced no-second-person | −0.22 / −0.84 | [−0.68, +0.23] / [−2.14, +0.47] | |

**Who produces the traced work?** The registered estimates leave open whether traced pull requests are merged alone because they are AI-assisted or because of who writes them. Exploratory analyses after the registered run (S23d; author identity approximated by the e-mail of the first non-AI commit author, available for 99.2% of pull requests) favor the second. Within the same repository and month, traced pull requests were merged without a second person 4.2 points more often than untraced ones ([1.8, 6.7]); within the same repository, month and author class, −1.2 points ([−3.3, 0.9]); and within the same author in the same repository, −2.8 points ([−4.8, −0.7]). The people who produced traced pull requests after adoption had merged 57.7% of their pull requests alone in the four months before adoption, and merged 58.3% of their untraced and 41.7% of their traced pull requests alone afterwards; for all other authors the share was 22.1% before and 21.8% after. These people wrote 15.4% of the sampled pull requests before adoption and 21.8% after.

In these data, visible AI assistance is not associated with less review of a given person’s work; if anything, traced pull requests are merged alone less often than their author’s others. It comes disproportionately from people who already merge alone, mostly maintainers, whose share of merged work grew after adoption. This is consistent with the decomposition of the eleventh stage (article Section 6.6). H36’s residual of +1.4 points is a point estimate, not a bound, so some thinning of review of comparable work remains possible. The trace jump is partly built into the design, because adoption is dated by the first agent pull request of a tool: +3.0 of the +4.0 points are traces of that tool, +1.0 ([0.5, 1.5]) are traces of other tools, with no movement before adoption (Table S23c). The estimates do not depend on the trace rule’s known errors: with word boundaries on tool names and without matching any address at openai.com, the corrected rule gives +4.11 (H35) and +1.34 (H36) points (S23d). A strict rule that counts only markers written by the tools themselves gives 6.5% traced after adoption instead of 7.4%, +3.77 points ([3.12, 4.43]) for H35 and +1.46 ([−0.11, 3.02]) for H36 (S28).

## Thirteenth stage (author study): results

**The same author’s traced work is not merged alone more often.** Within the same repository and author, traced pull requests were merged without a second person 0.77 points *less* often than untraced ones (90% interval [−1.49, −0.05], inside the ±5-point margin; H37, 3,131 author cells in 1,437 repositories). The 95% interval ([−1.62, +0.08]) lies within ±2 points. Without holding the author constant, traced pull requests in the same repository and month were merged alone 6.1 points more often, so that gap lies between authors. Two limits apply. First, most cells cannot show a difference: in 58% the author never merged alone in the sample, and in 13% always. In the 915 cells where the outcome varies, the difference is −2.6 points (90% interval [−5.0, −0.3]; exploratory, and selected on the outcome). This gives no sign that traced work escapes review, but it supports “not more often” better than “equally often”. Second, untraced pull requests may include unrecorded AI assistance, which pulls the contrast toward zero.

**AI users merge more of their other work alone; where authors can be compared, merge rights and activity account for most of it.** On their untraced pull requests, AI users had a no-second-person share 30.1 points higher than other authors in the same repository ([27.9, 32.4]; H38). Across all sampled pull requests, AI users’ untraced work was merged alone in 47.8% of cases, their traced work in 43.4%, and other authors’ work in 15.1%. Table S33c shows what lies behind the gap (exploratory; S28). AI users hold a merge role (they merged someone else’s pull request in the window) twice as often as other authors, 51% against 25%, and among authors of untraced work a merge role alone goes with a share 41.2 points higher ([38.9, 43.5]). Such comparisons are possible only in repositories that have both kinds of author in the same role, where the gap is smaller to begin with. In the 928 repositories where authors can be

compared within a role, it falls from 14.9 to 6.0 points; in the 546 where they can also be compared at the same level of activity, from 10.3 to 1.8. Activity matters partly by construction: an author with one sampled pull request can be an AI user only if that one is traced (23% are), while 81% of authors with more than eight are. Traced work thus comes mainly from active people with merge rights (74% of traced pull requests, against 62% of untraced ones). Once role and activity are equal, little is left that would distinguish AI users as people who prefer to merge alone.

*Table S33e. Thirteenth stage (registered, osf.io/yfr5g): human-attributed pull requests merged April–September 2026 in the 1,727 calendar-window repositories. 999 repository-cluster bootstrap resamples; H37 is tested by two one-sided tests, H38 and H39 one-sided; Holm correction across the three. Secondary rows were pre-specified and not tested.*

| Quantity (April–September 2026) | pp | 95% CI | p | Units |
| --- | --- | --- | --- | --- |
| H37: traced minus untraced, within repository × author (equivalence, ±5) | −0.77 | [−1.62, +0.08]; 90%: [−1.49, −0.05] | <0.001 | 3,131 cells, 1,437 repos |
| H38: untraced share, authors with traced work minus other authors, within repository | +30.13 | [+27.91, +32.36] | <0.001 | 1,277 repos |
| H39: repository-mean traced share (null 10%) | 37.29 | [35.99, 38.59] | <0.001 | 1,675 repos |
| Traced minus untraced, within repository × author × month | −2.20 | [−3.25, −1.16] | | |
| Same, within repository × author, excluding agent bot commits | −0.61 | [−1.46, +0.25] | | |
| Same, authors with a merge role | −1.06 | [−2.11, −0.00] | | |
| Traced minus untraced, within repository × month (author not held constant) | +6.12 | [+4.86, +7.37] | | |
| Share of sampled pull requests by authors with traced work | 64.90 | [63.41, 66.40] | | |
| Share merged without a second person, all sampled | 38.49 | [36.72, 40.26] | | |

**AI-assisted work is now common.** The repository-mean share of traced pull requests was 37.3% ([36.0, 38.6]; H39), and AI users wrote 64.9% of the sampled pull requests. In the six months after the end of AIDev v5, more than a third of the human-attributed pull requests in these projects carry a visible AI trace, against 16.6% in the six months after adoption when pull requests recorded in AIDev are counted in the same way. Both figures include agent pull requests opened from people’s accounts, which cannot be separated after AIDev v5 ends.

**Agent–human comparisons depend on who is compared (exploratory).** In 944 repository-months of 515 repositories present in both the tenth and the thirteenth stages (April–June 2026), Copilot agent pull requests were merged without a second person 13.2 points more often than human-attributed pull requests, and 16.2 points more often than untraced ones (S25). The 3.1-point difference should not be read as a bias removed by cleaning the baseline, because dropping traced pull requests also drops the people who write them. Table S33c holds the person constant instead, in the repositories where the same person both started Copilot runs and authored other merged pull requests. There, agent pull requests were merged alone 10.7 points more often than human-attributed ones in the same month, but only 1.5 points more often than the same person’s own human-attributed pull requests ([−0.5, 3.5]) and 1.1 points more often than their untraced ones ([−0.9, 3.1]; 582 repository–person pairs). Compared only with authors who hold a merge role, the gap falls from 9.7 to 1.3 points ([−1.0, 3.6]). In these repositories, most of the agent–human gap in second-person review goes with who uses the agent, not with how agent work is treated.

Table S33c. What lies behind two gaps in the share merged without a second person (exploratory, S28; H38 is registered). Percentage points with 95% repository-cluster bootstrap intervals. The last two columns compare the same repositories, first without and then with the named characteristic held constant. Activity: 1, 2–3, 4–8 or more than 8 sampled pull requests.

| Held constant | Repos | Gap in these repositories | Gap with it held constant |
| --- | --- | --- | --- |
| *AI users minus others, untraced pull requests (April–September 2026)* | | | |
| Repository only (H38) | 1,277 | +30.13 [27.91, 32.36] | – |
| Merge role | 928 | +14.94 [13.18, 16.71] | +5.99 [4.48, 7.50] |
| Merge role and activity | 546 | +10.27 [8.40, 12.13] | +1.81 [0.03, 3.59] |
| *Copilot agent minus human-attributed pull requests (April–June 2026)* | | | |
| Repository and month only (S25) | 515 | +13.16 [10.39, 15.93] | – |
| Human author has a merge role | 446 | +9.74 [7.18, 12.29] | +1.31 [−0.95, 3.56] |
| Person | 427 | +10.71 [8.15, 13.27] | +1.53 [−0.45, 3.51] |

## Fourteenth stage (submission study): results

We detect no change in incumbent contributors’ monthly submissions (H42: −0.02 log points, 95% CI [−0.07, 0.02]) or in the share of their pull requests that received no response from another person within 30 days (H41: +0.40 points, [−1.18, 1.98]). Their 30-day merge rate was 1.60 points lower ([−3.42, 0.22]; one-sided $p = 0.042$), which does not survive Holm correction (0.126): a possible decline that these data neither establish nor exclude; the interval allows a fall of up to 3.4 points. Defining contributors to include authors whose earlier pull requests were never merged gives the same picture (merge rate −0.33, [−2.34, 1.68]). This agrees with the small fall in contributors’ merged pull requests in the calendar-window sample (−0.06, Table S31a); the larger −0.23 of Table S37b comes from the registered sample, whose volume estimates are biased downwards by its selection on base-month activity.

What did change is the volume of others. Incumbent maintainers submitted 0.17 log points more pull requests after adoption ([0.11, 0.22]), about 18% more, and new authors 0.43 more ([0.33, 0.53]). Across all human-attributed pull requests, the share with no response from another person within 30 days rose by 2.0 points ([0.6, 3.4]); for maintainers’ own pull requests we detect no change (+0.8, [−0.6, 2.1]). A reading in which contributors’ share of merged work falls because others submit more fits these secondary estimates and the decomposition, but it was formed after seeing them; the registered prediction was that contributors would submit less. Figure S7 shows both results together.

*Table S33f. Fourteenth stage (registered, osf.io/vt2k3): human-attributed pull requests created January 2025–February 2026, merged or not, in the 1,727 calendar-window repositories. Callaway–Sant’Anna average effects over $e = 0, …, 5$ by creation month, not-yet-treated controls, base pooled over the four months before adoption; 999 repository-cluster bootstrap resamples; H40–H42 one-sided with Holm correction across the three; other rows were pre-specified and not tested.*

| Quantity (incumbent contributors unless stated) | Estimate | 95% CI | One-sided p | Repos |
| --- | --- | --- | --- | --- |
| H40: 30-day merge rate (pp) | −1.60 | [−3.42, +0.22] | 0.042 (Holm 0.126) | 804 |
| H41: no response from another person within 30 days (pp) | +0.40 | [−1.18, +1.98] | 0.31 | 804 |
| H42: log(1 + pull requests created per month) | −0.02 | [−0.07, +0.02] | 0.16 | 1,682 |
| Contributors incl. never-merged authors: merge rate (pp) | −0.33 | [−2.34, +1.68] | | 889 |
| Incumbent maintainers: log(1 + pull requests created) | +0.17 | [+0.11, +0.22] | | 1,682 |
| New authors: log(1 + pull requests created) | +0.43 | [+0.33, +0.53] | | 1,682 |
| All human-attributed: no response within 30 days (pp) | +2.02 | [+0.61, +3.42] | | 1,604 |

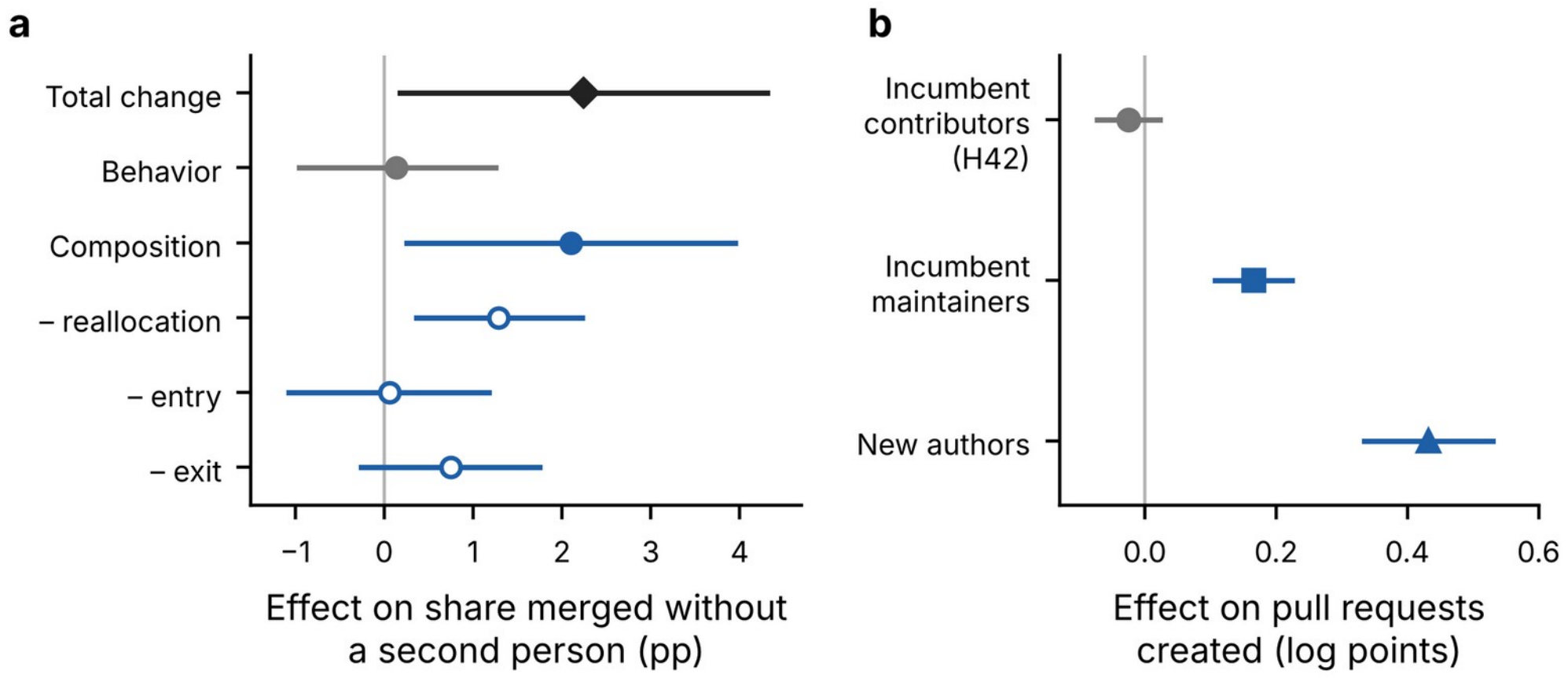

Figure S7. Composition and volume after adoption, AIDev-filtered class. (a) Behavior–composition decomposition of the effect of adoption on the share of human-attributed pull requests merged without a second person, 1,823 adopting repositories with equal weights, relative to not-yet-treated repositories (exploratory; Table S23e). (b) Effect of adoption on monthly pull requests created, merged or not, by author class (submission study; the incumbent-contributor row is registered hypothesis H42, not supported; the others are pre-specified secondary estimates; Tables S26 and S33f). Intervals are 95% repository-cluster bootstrap intervals.

## Stages 1–10: who verifies

**The pattern lies between people.** When the same person has more agent pull requests open in the same repository, the next one is no more likely to be merged without a second person: per doubling of the queue, the interval excludes increases larger than 0.5 percentage points (H19), and the same null holds on CodAGE. Between people in the same repository, by contrast, each doubling of a person’s agent pull requests goes with 7.3 points more merges without a second person in AIDev (exploratory) and about 11 points in the registered tenth stage (H25). Role accounts for about a third of the latter gradient (H26). The top tenth of invoker–repository pairs produce 70.3% of agent pull requests. In the terms of Remark 1 (S40.2), the thinning of verification with volume is mostly a composition effect. Heavier use may itself follow from frictionless merging, so this describes where agent work goes, not what would happen if one person’s volume were raised.

### The trace rule

*Trace rule.* The rule sees only visible traces, so the traced share is a lower bound. No human raters checked its precision or recall, which is a limitation of every result that uses traces. As a partial substitute, a strict rule counts only markers that the tools themselves write: tool accounts and addresses in commit authorship and co-author lines, and the Claude Code signature. It keeps 87% of the traces in both stages, and H35 and H37–H39 lead to the same conclusions (S28). It cannot measure missed traces, or whether a marked change was mostly written by AI. An audit found false positives from human names and addresses (82 of the 8,953 pull requests traced before the correction), and a corrected rule gives the same estimates (S23d). The rule reads only the first ten commits and 4,000 characters of the description. In 12.2% of traced pull requests, the trace is commits by agent bot accounts.

## S34. Fifteenth stage: the attribution error in projects not analyzed before

Section 6.2 of the article gives the main results. The stage was registered on OSF (osf.io/xy5us, 24 December 2026, 15:31 UTC) and is the last registered stage of the project. The plan states that its result is reported whatever it is.

**What was known at registration.** The results of stages 1 to 14, including the unplanned comparison of the two human classes (S31), and AIDev’s records of the agent pull requests of the sampled repositories, which define the sample. No human-attributed pull request of these repositories had been collected. The analysis script was checked on the stage-11 data, where it reproduces the published estimates before and after the correction, and on simulated records. In the 360 analyzed stage-11 repositories with 101 to 250 stars, the difference of H43 was +1.81 points (SE 0.49), the contrast of H44 +0.094 (0.019) and that of H45 +1.86 points (0.91). These values set the expected precision.

**Sample.** AIDev v5 holds 2,528 repositories that meet the conditions of article Section 5.5. None is in AIDev-pop, from which stages 11 to 14 were drawn. Some may be among the CodAGE repositories of stages 8 and 9, which used agent pull requests only. Repositories were collected in an order fixed by a hash, with the registered collector in eight parallel parts, as planned.

**Collection.** All 2,528 repositories were reached on 24 December 2026 between 15:38 and 17:59 UTC: 2,416 were found and 112 were not; none was a fork, none ended in an error, and there were no duplicate records. The 637,396 merged pull requests retrieved include 157,254 by bot or agent accounts and 235 without a recorded merger. The remaining 479,907 form the first human class. AIDev records 74,134 of them as agent work, all merged in or after the adoption month; without them, 405,773 form the second class. Of 2,384 repositories with any human pull request in the first class, 1,106 had at least five merged in January–April 2025 and were analyzed: 663 whose first agent works from a person’s account and 443 whose first agent uses a bot account. The analysis script was run once. There were no deviations.

**Tests.** H43 was tested alone; H44 and H45 were tested with Holm correction because H43 was supported. H44 also required a positive first estimate of the rise in human pull requests, which holds.

*Table S34a. Fifteenth stage: registered tests. One-sided p-values from the bootstrap standard error (999 repository resamples, seed 20270120).*

| Hypothesis | Estimate [95% CI] | p | Holm p |
|---|---|---|---|
| H43 (primary): difference between the two human classes in the effect on the share merged without a second person > 0 (pp) | +1.47 [0.93, 2.01] | $4.5 \times 10^{-8}$ | – |
| H44: difference in the effect on human pull requests merged, minus 20% of the first estimate, > 0 (log) | +0.143 [0.119, 0.167] | $2.6 \times 10^{-31}$ | $5.2 \times 10^{-31}$ |
| H45: difference of H43 where the first agent works from a person’s account, minus the same where it uses a bot account, > 0 (pp) | +1.88 [0.96, 2.79] | $2.9 \times 10^{-5}$ | $2.9 \times 10^{-5}$ |

*Table S34b. Fifteenth stage: pre-specified secondary estimates with the two human classes, not tested. Average over e = 0..5; the last three rows give the decomposition of S40.3 for adopting repositories against repositories not yet treated (1,306 and 1,289 adopting repositories). Drop: share of the first estimate that disappears, with its percentile interval.*

| Outcome | Bot-filtered class | AIDev-filtered class | Difference | Drop |
|---|---|---|---|---|
| Merged without a second person (pp) | +2.95 [0.70, 5.21] | +1.48 [−0.74, 3.71] | +1.47 [0.93, 2.01] | 50% [26, 154] |
| Human pull requests merged (log) | +0.389 [0.310, 0.467] | +0.168 [0.093, 0.244] | +0.221 [0.198, 0.243] | 57% [47, 70] |
| – without a second person (log) | +0.399 [0.325, 0.473] | +0.192 [0.122, 0.262] | +0.207 [0.183, 0.232] | 52% [43, 63] |
| – with a second person (log) | +0.104 [0.041, 0.168] | +0.030 [−0.033, 0.094] | +0.074 [0.064, 0.084] | 71% [44, 182] |
| No second person, first agent on a person’s account (pp) | +3.11 [0.54, 5.68] | +0.87 [−1.61, 3.35] | +2.24 [1.37, 3.12] | 72% [35, 293] |
| No second person, first agent on a bot account (pp) | +2.70 [−0.01, 5.42] | +2.34 [−0.39, 5.06] | +0.37 [0.14, 0.59] | – |

| Outcome | Bot-filtered class | AIDev-filtered class | Difference | Drop |
| --- | --- | --- | --- | --- |
| Two-period change in the unverified share (pp) | +2.53 [−0.50, 5.56] | +0.18 [−2.85, 3.21] | – | – |
| – behavior (pp) | −0.54 [−1.92, 0.83] | −1.03 [−2.41, 0.34] | – | – |
| – composition (pp) | +3.07 [0.58, 5.56] | +1.21 [−1.27, 3.70] | – | – |

*Table S34c. Fifteenth stage: the two inputs of the rule of article Section 6.3, and the placebo. Adopting repositories, e = 0..5, repository-months with at least three pull requests in both human classes. Compare Table S31c for the eleventh stage.*

| Quantity (3,835 repository-months, 1,031 repositories) | Estimate | 95% CI |
| --- | --- | --- |
| Mean contaminated share k (%) | 13.17 | [12.08, 14.27] |
| Repository-months with k > 0 (%) | 45.37 | [42.77, 47.97] |
| Agent minus human, second human class (pp) | +6.68 | [4.61, 8.75] |
| Agent minus human, first human class (pp) | +3.79 | [2.25, 5.34] |
| Mean gap, weighted by k (pp) | +9.94 | [7.59, 12.28] |
| Mean of k times the gap (pp) | +1.31 | [0.97, 1.65] |
| Error predicted from this k and the stage-11 gap of 15.90 points (pp) | +2.09 | [1.92, 2.27] |
| Placebo: months −2, −1 against −4, −3 (pp) | −0.55 | [−2.24, 1.13] |

**Reading fixed in the plan.** If H43 was supported, the article states that the error found in the eleventh stage also appears in projects not examined before and reports its size next to that of the eleventh stage, whether larger or smaller. If it was not, the abstract says so and the claim is limited to the projects of the eleventh stage. H44 and H45 decide whether the article may say, beyond that sample, that a substantial part of the measured rise in human work is agent work and that agents on people’s accounts drive the error. All three are supported, so the article makes these statements.

**What this stage does not show.** Both human classes rely on AIDev v5 to recognize agents, so the stage tests the result on new projects, not with another way to recognize agents; Table S30c does the latter on the twelfth-stage sample (exploratory). It does not confirm what remains of the effect of adoption: alone, the corrected estimate has an interval that includes zero, and so do those of the corrected decomposition. The sample requires at least ten merged agent pull requests, counted over the whole window, as in the eleventh stage.

**The two samples together (exploratory).** The eleventh and fifteenth stages share no repository and use the same estimator in their calendar-window form, so their estimates can be averaged with inverse-variance weights (S42_pool_samples.py). This was not planned, and it was computed after both results were known. Table S34d gives the averages with recorded agent pull requests excluded. The two estimates do not differ detectably in any row. The effect and its composition component are above zero in the average; the two-period change, which is less precise, is not. With the registered estimate of H32 (+1.77) in place of the calendar-window one, the average is +1.69 ([0.55, 2.84]). These averages take parallel trends as given; S38 combines the samples with a longer period before adoption, and there the interval includes zero once a linear trend is allowed.

*Table S34d. Corrected estimates of the eleventh stage (1,727 repositories) and the fifteenth (1,106), and their inverse-variance average, in percentage points. The last column gives the two-sided p-value of the difference between the two stages.*

| Quantity | Stage 11 | Stage 15 | Average | p |
| --- | --- | --- | --- | --- |
| Merged without a second person | +2.16 [0.76, 3.57] | +1.48 [−0.74, 3.71] | +1.97 [0.78, 3.15] | 0.61 |
| Two-period change | +2.24 [0.18, 4.30] | +0.18 [−2.85, 3.21] | +1.59 [−0.11, 3.29] | 0.27 |
| – behavior | +0.14 [−0.92, 1.21] | −1.03 [−2.41, 0.34] | −0.30 [−1.14, 0.54] | 0.19 |
| – composition | +2.10 [0.23, 3.97] | +1.21 [−1.27, 3.70] | +1.78 [0.29, 3.27] | 0.58 |

## S25. Thirteenth stage: collection, and agent–human comparisons with and without traced pull requests

**Collection.** The collector (`S20_collect_stage13.py`) ran unchanged, in two modes, on 22 December 2026, after registration (osf.io/yfr5g). All 1,727 repositories resolved by identifier; 1,675 had merged human-attributed pull requests in April–September 2026 (1,019,330 in all), and all 64,870 sampled pull requests were read. The analysis script (`S21_analyze_stage13.py`, SHA-256 `ac5fd6ce…`, as registered) was run once (output `RESULTS_stage13.md`, `RESULTS_stage13.json`, `RESULTS_stage13_flags.csv`, with authors hashed per repository). There were no deviations. AIDev v5 ends on 31 March 2026, so agent pull requests that were opened from people’s accounts later cannot be excluded; S30 gives the results without the 256 sampled pull requests that AIDev does record.

**Contamination of agent–human comparisons (exploratory).** `S22_contamination.py` was hashed on 21 December 2026, before the thirteenth stage’s data were collected (`HASH_S22.txt`), and run once. It uses each repository-month of April–June 2026 present in both the tenth stage’s Copilot collection and the thirteenth stage’s sample. In each, it compares the share of Copilot agent pull requests merged without a second person with that of human-attributed pull requests, all or untraced only; these differences are averaged over cells, with 999 repository-cluster bootstrap resamples (seed 20261224).

The difference between the two gaps, 3.05 points, was first read as a bias of the uncleaned baseline. Table S33c and S28 qualify this. Removing traced pull requests also removes the people who write them, who merge alone more often, and when the person is held constant the difference is −0.45 points ([−1.14, 0.24]).

*Table S25. Agent–human gap in second-person review with and without AI-traced pull requests in the human baseline (exploratory; `CONTAMINATION_stage13.md`). Intervals are normal approximations from the bootstrap standard error.*

| Quantity (944 repository-months, 515 repositories) | Estimate (pp) | 95% CI |
| --- | --- | --- |
| Copilot agent pull requests, no-second-person share | 39.17 | [35.35, 42.99] |
| Human-attributed, all sampled | 26.01 | [23.11, 28.92] |
| Human-attributed, untraced only | 22.96 | [20.15, 25.78] |
| Agent minus human, all (contaminated baseline) | 13.16 | [10.39, 15.93] |
| Agent minus human, untraced (cleaned baseline) | 16.21 | [13.27, 19.14] |
| Bias of the contaminated baseline | 3.05 | [2.01, 4.09] |
| Traced share of the human-attributed sample | 29.48 | [27.51, 31.45] |

## S26. Fourteenth stage: collection, deviations and secondary results

**Collection.** The registered collector (`S27_collect_m1.py`, SHA-256 `25ae9a01…`) retrieved, for each of the 1,727 calendar-window repositories resolved by identifier, all pull requests created 2025-01-01..2026-02-28 that were never merged and those merged after 2026-03-31, with their author, creation, closing and merge times, merger, and the first 30 reviews and comments with their times. Merged pull requests up to 2026-03-31 come from the eleventh-stage collection. The analysis covers 1,843,844 human-attributed pull requests, of which 296,272 were never merged and 5,263 were merged after 2026-03-31.

**Deviations.** (1) Part-way through collection, the collector was stopped and run as four parallel processes, each over a disjoint quarter of the remaining repositories (`split_m1.py`), writing to separate files that were then concatenated; the collector and its queries were unchanged. (2) For 19 repositories, a search returned an error during collection and their records were incomplete; they were collected again with the same collector (`repos_retry.csv`), all 19 succeeded, and the records of the first attempt were replaced. Both steps were completed before the registered analysis script (`S28_analyze_m1.py`, SHA-256 `8d80e75b…`) was run once; the plan asked for them to be recorded on OSF before that run, but they were recorded only after it. Merged pull requests from the eleventh-stage collection carry no times for reviews and comments, so any review or comment by another account counts as a response for H41, whatever its time, as registered. (3) The analysis was repeated with the correction of S30; none of the three hypotheses was supported before or after it.

The registration fixed three readings: H42 supported, with H40 and H41 not, supports the composition reading; H40 or H41 supported means displaced review; otherwise there is no detectable change. The third applies. Table S26 gives the pre-specified secondary estimates.

*Table S26. Fourteenth stage, secondary analyses (`RESULTS_m1.md`). Across all pull requests created in the window, 81.6% were merged within 30 days and 21.8% received no response from another person within 30 days. Intervals are normal approximations from the bootstrap standard error.*

| Class and outcome (secondary, pre-specified, not tested) | Estimate | 95% CI | Treated repos |
| --- | --- | --- | --- |
| Contributors incl. never-merged authors: merge rate within 30 days (pp) | −0.33 | [−2.34, +1.68] | 889 |
| Contributors incl. never-merged authors: no response within 30 days (pp) | +0.36 | [−1.37, +2.08] | 889 |
| Contributors incl. never-merged authors: log(1 + created) | −0.01 | [−0.06, +0.04] | 1,682 |
| Incumbent maintainers: merge rate within 30 days (pp) | +0.01 | [−0.82, +0.84] | 1,451 |
| Incumbent maintainers: no response within 30 days (pp) | +0.78 | [−0.56, +2.11] | 1,451 |
| Incumbent maintainers: log(1 + created) | +0.17 | [+0.11, +0.22] | 1,682 |
| New authors: log(1 + created) | +0.43 | [+0.33, +0.53] | 1,682 |
| All human-attributed: merge rate within 30 days (pp) | +0.61 | [−0.47, +1.70] | 1,604 |
| All human-attributed: no response within 30 days (pp) | +2.02 | [+0.61, +3.42] | 1,604 |
| All human-attributed: log(1 + created) | +0.18 | [+0.12, +0.24] | 1,682 |

# PART B. THE ATTRIBUTION ERROR

## S30. Correction of the AIDev match, and the effect at three levels of attribution

**The mismatch.** The registered plan of the eleventh stage excludes every pull request whose identifier appears in AIDev. AIDev’s `id` is the identifier that GitHub’s REST API gives to the pull request as an issue. The registered collector stored `databaseId` from the GraphQL API, which identifies it as a pull request. The two numbers differ for the same pull request, so the exclusion matched almost nothing: 90 pull requests, all by coincidence, because the identifier of one pull request happened to equal the issue identifier of another. Fourteen of these 90 are recorded in AIDev; the other 76 are not and were excluded by mistake. In a check on 384 repositories, 17,757 AIDev pull requests were found by repository and number, all with the same merge time, and none had the same identifier. The scripts of the twelfth and fourteenth stages, and the exploratory scripts on these data, took over the same comparison or its output. Pull requests by bot accounts (Copilot, Devin, Jules) were removed by the author filter all along. Those that Claude Code, OpenAI Codex or Cursor opened from a person’s account were not.

**The correction.** The exclusion now matches on repository and pull-request number. It finds 181,648 of the 182,022 pull requests that AIDev records as merged in the window in these repositories (99.8%). It removes 131,724 of the 1,981,500 pull requests counted as human in the eleventh stage and restores the 76, a net fall of 131,648 to 1,849,852. All of them were merged in or after the adoption month, so the estimates before adoption do not change. No other line of the registered scripts was changed, and seeds and resamples are the same. The scripts are in the replication package as registered and as corrected, with both sets of outputs. Stages 1–10 did not use this comparison. Anyone who joins AIDev to data from the GraphQL API should match on repository and number, and check that the match finds the expected pull requests.

Table S30a. Main estimates before and after the correction. Percentage points unless noted, with 95% intervals. Before: only bot and agent accounts were excluded in effect.

| Quantity | Before | After | Conclusion |
| --- | --- | --- | --- |
| H32: all adopters | +3.11 [1.73, 4.48] | +1.77 [0.43, 3.10] | Supported, both |
| H32 after trend adjustment | +3.52 (SE 1.01) | +2.18 (SE 0.99) | Holds, both |
| H33: high minus low early agent use | +3.05 [0.94, 5.15] | +1.43 [−0.53, 3.39] | **No longer supported** |
| H34: Copilot-first cohort | +2.46 [0.81, 4.10] | +2.16 [0.52, 3.81] | Supported, both |
| Calendar-window sample, pooled base (C) | +3.82 [2.46, 5.19] | +2.16 [0.83, 3.50] | Holds |
| Same, weighted by pull requests (E) | +1.66 [0.43, 2.90] | +0.78 [−0.42, 1.97] | **Interval now includes zero** |
| Registered sample, pooled base (D) | +2.59 [1.19, 3.98] | +1.22 [−0.16, 2.60] | **Interval now includes zero** |
| Decomposition: change | +4.51 [2.44, 6.57] | +2.24 [0.18, 4.31] | Holds |
| Decomposition: behavior | +0.29 [−0.83, 1.41] | +0.14 [−0.96, 1.25] | Not detected, both |
| Decomposition: composition | +4.22 [2.36, 6.07] | +2.10 [0.25, 3.95] | Holds |
| Relative-magnitudes breakdown $\bar{M}$ (registered / calendar) | 0.97 / 0.86 | 0.25 / 0.35 | **Weaker** |
| H35: traced share | +11.69 [10.62, 12.75] | +4.01 [3.30, 4.73] | Supported, both |
| H36: untraced, no second person | +1.37 [−0.20, 2.93] | +1.36 [−0.20, 2.93] | Supported, both |
| H40: contributors’ 30-day merge rate | −1.83 [−3.67, 0.02] | −1.60 [−3.42, 0.22] | Not supported, both |
| H41: contributors without a response | +0.54 [−1.05, 2.13] | +0.40 [−1.18, 1.98] | Not supported, both |
| H42: contributors’ submissions (log points) | −0.01 [−0.06, 0.03] | −0.02 [−0.07, 0.02] | Not supported, both |

**Levels of attribution.** S36_attribution_levels.py (exploratory; seed 20261231) estimates the effect at successive exclusion levels with the same 999 repository resamples, so that each difference has its own interval (Table S30b). The first two blocks use all merged pull requests; the third uses the pull requests sampled for the twelfth stage, for which traces were read.

Table S30b. Effect of adoption on the share of human-attributed pull requests merged without a second person, by what is excluded as agent work. Percentage points.

| Excluded | Estimate | 95% CI |
| --- | --- | --- |
| **Registered sample and estimator, 1,614 repositories** | | |
| Bot and agent accounts | +3.11 | [1.76, 4.45] |
| Also pull requests recorded in AIDev | +1.77 | [0.46, 3.07] |
| Difference | +1.34 | [1.05, 1.63] |
| **Calendar-window sample, pooled base, 1,727 repositories** | | |
| Bot and agent accounts | +3.82 | [2.46, 5.19] |
| Also pull requests recorded in AIDev | +2.16 | [0.83, 3.50] |
| Difference | +1.66 | [1.35, 1.97] |
| **Twelfth-stage sample, pooled base, 1,727 repositories** | | |
| Bot and agent accounts | +3.62 | [1.97, 5.26] |
| Also pull requests recorded in AIDev | +1.71 | [0.11, 3.31] |
| Also pull requests with a visible AI trace | +1.36 | [−0.22, 2.95] |
| Difference, first to second level | +1.91 | [1.49, 2.32] |
| Difference, second to third level | +0.35 | [0.04, 0.66] |
| Difference, first to third level | +2.25 | [1.71, 2.79] |

In both eleventh-stage samples, 43% of the first-level estimate disappears at the second level (bootstrap percentiles [29%, 73%] and [31%, 67%]). Of the 32,245 pull requests sampled after adoption, 10.0% are recorded in AIDev, and 99.8% of these also carry a visible trace, as expected, because AIDev itself identifies such pull requests largely by markers of this kind. The share merged without a second person after adoption is 66.6% for pull requests recorded in AIDev, 43.8% for traced ones that AIDev does not record, and 27.7% for the rest, the same as before adoption (27.7%).

**Agents recognized without AIDev.** S46_error_without_aidev.py (exploratory; seed 20261231) uses the twelfth-stage sample before any exclusion by AIDev: 88,208 pull requests, of which AIDev records 4,772. Agent work is recognized only from what we read in the pull request itself: branch, description and commits. The estimator, minimum cells and resamples are those of the third block of Table S30b. Three rules are used: the registered trace rule; the strict rule of S28, which counts only markers that the tools write themselves; and markers in the commits alone (Table S30c). The specification was fixed before its results were seen. The result with the registered rule was largely expected, because 99.8% of the pull requests that AIDev records also carry a trace, so it nearly equals the difference between the first and third levels of Table S30b, which was known. Of the 32,245 pull requests sampled after adoption, 16.6% carry a trace, 13.4% a strict one and 13.5% one in the commits; AIDev records 60.0% of the traced ones, 56.5% of those with a strict trace, 52.8% of those with one in the commits and 2.4% of the 1,917 traced only in their commits. If adoption is also dated by the first trace seen in the sample, the error is 3.67 points ([2.92, 4.43]) with traces and 2.95 ([2.37, 3.53]) with AIDev; that date places a traced pull request in the adoption month by construction, so we do not rely on it. The projects were selected with AIDev in every case.

Table S30c. The attribution error with agents recognized with and without AIDev (exploratory). Twelfth-stage sample, 1,727 repositories; effect of adoption on the share merged without a second person, in percentage points. Error: first row minus this row, on the same repository resamples.

| Left out of the human class | Source | Estimate [95% CI] | Error [95% CI] |
| --- | --- | --- | --- |
| Bot and agent accounts | Account | +3.62 [1.97, 5.26] | – |
| Also recorded in AIDev | AIDev | +1.71 [0.11, 3.31] | 1.91 [1.49, 2.32] |
| Also any visible trace | Pull request | +1.37 [−0.22, 2.95] | 2.25 [1.71, 2.79] |
| Also markers written by tools | Pull request | +2.39 [0.80, 3.98] | 1.23 [0.80, 1.66] |
| Also markers in commits | Commits | +2.44 [0.85, 4.03] | 1.18 [0.74, 1.62] |
| Also AIDev or any trace | Both | +1.36 [−0.22, 2.95] | 2.25 [1.71, 2.79] |

**Thirteenth stage.** AIDev v5 records 256 of the 64,870 sampled pull requests, opened before April 2026 and merged later. Without them, H37 is −0.70 ([−1.55, 0.16]; 90% [−1.41, 0.02]), H38 +30.12 ([27.89, 32.34]) and H39 37.09% ([35.79, 38.39]), with the same conclusions.

## S31. The same effects estimated with two human classes (exploratory)

**What is compared.** S37_attribution_bias.py (seed 20270101; output ATTRIBUTION_BIAS.md) repeats estimates of this article with two human classes. In the first, only pull requests by bot and agent accounts are excluded. In the second, those recorded in AIDev are excluded as well, matched by repository and number. Each estimate uses the estimator, sample and base period with which the article already reports it, and both classes use the same 999 repository resamples, so that every difference has its own interval. The script was written after the correction (S30), and none of these comparisons was planned. The fifteenth stage registered the comparison and ran it on other projects (S34).

Table S31a. Estimated effects of adoption with two human classes, average over e = 0..5. Drop: share of the first estimate that disappears, shown where that estimate differs from zero. Intervals can differ in the last digit from other tables because of the bootstrap seed.

| Outcome | Bot-filtered class | AIDev-filtered class | Difference | Drop |
| --- | --- | --- | --- | --- |
| **Merged pull requests, calendar-window sample (1,727)** | | | | |
| Merged without a second person (pp) | +3.82 [2.37, 5.28] | +2.16 [0.75, 3.58] | +1.66 [1.35, 1.97] | 43% |

| Outcome | Bot-filtered class | AIDev-filtered class | Difference | Drop |
| --- | --- | --- | --- | --- |
| Merged with a bot review (pp) | +3.96 [1.72, 6.20] | +3.63 [1.39, 5.86] | +0.33 [0.14, 0.52] | 8% |
| Human pull requests per month (log) | +0.304 [0.244, 0.364] | +0.187 [0.128, 0.246] | +0.117 [0.105, 0.128] | 38% |
| – without a second person | +0.310 [0.252, 0.368] | +0.184 [0.127, 0.240] | +0.126 [0.112, 0.140] | 41% |
| – with a second person | +0.162 [0.111, 0.214] | +0.117 [0.065, 0.168] | +0.046 [0.040, 0.051] | 28% |
| Median lead time (log hours) | −0.209 [−0.296, −0.122] | −0.167 [−0.253, −0.080] | −0.042 [−0.056, −0.029] | 20% |
| Maintainers’ pull requests (log) | +0.235 [0.176, 0.295] | +0.112 [0.054, 0.170] | +0.124 [0.111, 0.136] | 53% |
| Contributors’ pull requests (log) | −0.055 [−0.107, −0.002] | −0.062 [−0.115, −0.010] | +0.008 [0.005, 0.010] | – |
| New authors’ pull requests (log) | +0.453 [0.365, 0.541] | +0.417 [0.329, 0.505] | +0.036 [0.029, 0.043] | 8% |
| **Pull requests created, merged or not (stage 14)** | | | | |
| All human (log) | +0.305 [0.248, 0.361] | +0.178 [0.123, 0.234] | +0.126 [0.115, 0.138] | 41% |
| – incumbent maintainers | +0.316 [0.255, 0.376] | +0.166 [0.107, 0.224] | +0.150 [0.135, 0.164] | 47% |
| – incumbent contributors | −0.014 [−0.063, 0.034] | −0.025 [−0.073, 0.024] | +0.010 [0.007, 0.014] | – |
| – new authors | +0.473 [0.374, 0.571] | +0.432 [0.334, 0.531] | +0.040 [0.033, 0.048] | 9% |
| No response within 30 days (pp) | +3.63 [2.19, 5.08] | +2.02 [0.61, 3.43] | +1.61 [1.31, 1.92] | 44% |
| – maintainers | +1.37 [0.01, 2.73] | +0.78 [−0.57, 2.12] | +0.59 [0.36, 0.82] | 43% |
| – contributors | +0.54 [−1.10, 2.18] | +0.40 [−1.23, 2.04] | +0.14 [0.04, 0.24] | – |
| Merged within 30 days (pp) | +0.47 [−0.62, 1.56] | +0.61 [−0.47, 1.69] | −0.14 [−0.32, 0.04] | – |
| – contributors | −1.83 [−3.71, 0.06] | −1.60 [−3.45, 0.25] | −0.23 [−0.43, −0.02] | – |

**By the account of the first agent.** The error is larger where the first agent works from the person’s account, as expected, but it is not zero elsewhere, because many projects that began with Copilot later used other agents too.

Table S31b. Effect on the share merged without a second person, by the account of the first agent. Percentage points.

| Treated repositories (registered sample) | Bot-filtered class | AIDev-filtered class | Difference | Drop |
|---|---|---|---|---|
| All (1,614) | +3.11 [1.77, 4.44] | +1.77 [0.48, 3.06] | +1.34 [1.03, 1.64] | 43% |
| First agent uses a bot account (659) | +2.99 [1.38, 4.60] | +2.57 [1.00, 4.14] | +0.42 [0.20, 0.64] | 14% |
| First agent uses the person’s account (955) | +3.20 [1.58, 4.82] | +1.13 [−0.40, 2.67] | +2.07 [1.56, 2.57] | 65% |
| – Claude Code first (607) | +1.76 [−0.15, 3.67] | +0.27 [−1.58, 2.12] | +1.49 [0.89, 2.08] | – |
| – OpenAI Codex first (249) | +5.68 [2.85, 8.50] | +2.49 [−0.02, 5.00] | +3.19 [2.14, 4.24] | 56% |
| Person’s account minus bot account | +0.21 [−1.63, 2.05] | −1.44 [−3.17, 0.30] | +1.65 [1.09, 2.20] | – |

**The rule.** In one repository and month, let $N$ pull requests be taken as human, of which $A$ are recorded agent pull requests, and let $k = A/N$. If the outcome’s share is $a$ among the agent pull requests and $h$ among the rest, the measured share is $k\,a + (1 - k)\,h$, which differs from $h$ by $k\,(a - h)$. A comparison of agent work with the measured human share gives $(1 - k)\,(a - h)$ instead of $a - h$. For a count, the error is $A$ itself. An average over repository-months therefore needs the average of the product $k\,(a - h)$, not the product of two pooled averages (Table S31c).

Table S31c. The two inputs of the rule. Adopting repositories of the calendar-window sample, e = 0..5, repository-months with at least three pull requests in both human classes. Agent pull requests are those recorded in AIDev and opened from people’s accounts.

| Quantity (7,667 repository-months, 1,677 repositories) | Estimate | 95% CI |
|---|---|---|
| Mean $k$ | 7.84% | [7.23, 8.45] |
| Repository-months with $k > 0$ | 38.76% | [36.89, 40.63] |
| Mean $k$ where $k > 0$ | 20.24% | [19.04, 21.43] |
| Gap $a - h$ where $k > 0$ (pp) | +8.65 | [6.93, 10.38] |
| Same, with the uncorrected human class (pp) | +5.44 | [4.06, 6.81] |
| Difference between the two (pp) | 3.22 | [2.65, 3.79] |
| Mean gap, weighted by $k$ (pp) | +15.90 | [13.41, 18.39] |
| Mean of $k$ times the gap, all months (pp) | +1.25 | [1.02, 1.48] |
| Pooled over pull requests: $a$ / $h$ / $k$ | 57.2% / 18.4% / 4.5% | |

| **Quantity (7,667 repository-months, 1,677 repositories)** | **Estimate** | **95% CI** |
| --- | --- | --- |
| Mean $k$ by month since adoption, 0 / 1 / 2 | 9.9% / 9.7% / 7.4% | [8.9, 10.8] / [8.7, 10.8] / [6.5, 8.2] |
| Same, 3 / 4 / 5 | 6.0% / 6.3% / 6.8% | [5.2, 6.8] / [5.4, 7.1] / [5.9, 7.7] |

The mean of the product, 1.25 points, is smaller than the difference of 1.66 points in Table S31a, because repository-months that reach the minimum of three pull requests only when agent work is counted leave the sample after the correction. Among the pull requests sampled for the twelfth stage, those recorded in AIDev were merged without a second person in 56% of cases for Claude Code (3,489), 71% for Cursor (296) and 81% for OpenAI Codex (987).

The minimum number of pull requests. Table S31d varies the minimum that a repository-month needs after adoption, from one to five pull requests, and splits the attribution error into two parts. The first arises within the repository-months that are present in both human classes; weighted as in the estimate, it equals k times the gap exactly. The second comes from repository-months that reach the minimum only when agent pull requests are counted. The total error hardly changes with the minimum; the second part grows with it. The first part is 1.09 points at the registered minimum of three and differs from the 1.25 points of Table S31c only in its weights.

*Table S31d. The attribution error by the minimum number of pull requests per repository-month (exploratory). Effect of adoption on the share merged without a second person, in percentage points; base pooled over the four months before adoption, with at least three pull requests; 999 repository resamples (S48_components_and_threshold.py). The registered minimum is three.*

| Minimum | Bot-filtered class | AIDev-filtered class | Attribution error | Within common months (k times the gap) | From extra months |
| --- | --- | --- | --- | --- | --- |
| Calendar-window sample (1,727 repositories) | | | | | |
| 1 | +3.80 [2.32, 5.29] | +2.15 [0.68, 3.61] | +1.66 [1.33, 1.98] | +1.45 [1.17, 1.72] | +0.21 [0.09, 0.33] |
| 2 | +3.76 [2.33, 5.19] | +2.04 [0.65, 3.43] | +1.72 [1.39, 2.05] | +1.30 [1.04, 1.55] | +0.42 [0.24, 0.61] |
| 3 | +3.82 [2.37, 5.28] | +2.16 [0.75, 3.58] | +1.66 [1.35, 1.97] | +1.09 [0.86, 1.32] | +0.57 [0.37, 0.77] |
| 5 | +3.56 [2.17, 4.95] | +1.92 [0.59, 3.25] | +1.64 [1.29, 1.99] | +0.90 [0.71, 1.10] | +0.74 [0.47, 1.01] |
| Replication study (1,106 repositories) | | | | | |
| 1 | +3.68 [1.48, 5.87] | +2.13 [−0.06, 4.31] | +1.55 [1.11, 1.99] | +1.46 [1.11, 1.81] | +0.09 [−0.15, 0.33] |

| Minimum | Bot-filtered class | AIDev-filtered class | Attribution error | Within common months (k times the gap) | From extra months |
| --- | --- | --- | --- | --- | --- |
| 2 | +3.04<br>[0.84, 5.25] | +1.54<br>[−0.66, 3.74] | +1.51<br>[1.02, 1.99] | +1.34<br>[1.01, 1.67] | +0.17<br>[−0.18, 0.52] |
| 3 | +2.95<br>[0.70, 5.21] | +1.48<br>[−0.74, 3.71] | +1.47<br>[0.93, 2.01] | +1.24<br>[0.90, 1.58] | +0.23<br>[−0.15, 0.61] |
| 5 | +3.44<br>[1.13, 5.76] | +1.87<br>[−0.40, 4.14] | +1.58<br>[0.98, 2.17] | +1.07<br>[0.75, 1.39] | +0.50<br>[0.03, 0.98] |

**A check of the human class.** The function `human_baseline` in four-eyes-verify removes recorded agent pull requests by repository and number, reports the contaminated share and the share of recorded pull requests found, and warns when a join on identifiers finds far fewer of them, which is how the mismatch of S30 would have shown.

## S36. Published results with two human classes (exploratory)

Zhang et al. [87] associate the adoption of coding agents with 4–10% fewer distinct human contributors per pull request on AIDev repositories with matched controls, and note that agent pull requests opened from developers’ accounts may make part of this mechanical. We recomputed an outcome of this kind on the eleventh-stage registered sample (1,614 repositories) with the estimator of article Table 4 (Callaway–Sant’Anna, not-yet-treated controls, base month $e = -1$, average over $e = 0..5$) and both human classes of article Section 4.2.

**Data.** The 1,981,590 merged pull requests opened from non-bot accounts in the eleventh-stage collection, of which 131,738 are recorded in AIDev v5, matched by repository identifier and pull-request number as in the corrected scripts (article Section 5.4). The first count is 90 higher than the 1,981,500 pull requests of the registered run, because that run left out the 90 whose identifiers matched by coincidence (S30); the second human class is the same 1,849,852 pull requests. The check outcome below reproduces the registered estimates. A cell enters an outcome when it holds at least three pull requests of that class, as in the registered plan.

**Outcomes.** Per repository-month: (i) the share merged without a second person, as registered, used as a check; (ii) distinct human authors divided by pull requests; (iii) the mean number of distinct people per pull request, counting the author, a non-bot merger, reviewers and commenters.

**Uncertainty.** 999 repository resamples (seed 20270102), shared by both classes, percentile intervals.

*Table S36. Effects of adoption with two human classes on the registered sample of the eleventh stage (exploratory). Base level: mean in the month before adoption, second class. Percentages are relative to the base level.*

| Outcome | Base level | Bot-filtered class | AIDev-filtered class | Difference | Share of first estimate |
| --- | --- | --- | --- | --- | --- |
| Share merged without a second person (check) | 0.308 | +0.0311 [+0.0174, +0.0448] | +0.0177 [+0.0039, +0.0310] | +0.0134 [+0.0104, +0.0165] | 43% |
| Distinct human authors per pull request | 0.295 | −0.0245 [−0.0369, −0.0131] (−8.3%) | −0.0061 [−0.0185, +0.0055] (−2.1%) | −0.0183 [−0.0208, −0.0158] | 75% |
| Distinct people per pull request | 2.000 | −0.0507 [−0.0755, −0.0279] (−2.5%) | −0.0331 [−0.0575, −0.0108] (−1.7%) | −0.0176 [−0.0211, −0.0142] | 35% |

The check reproduces the registered estimates (+3.11 and +1.77 points). The pre-adoption event estimates are identical in both classes, because no recorded agent pull request falls before adoption: for authors per pull request −0.0057, +0.0011 and +0.0058 at $e = -4$, −3 and −2.

**Reading.** Agent pull requests opened from a maintainer’s account add pull requests without adding authors, so a bot-based human class shows fewer authors per pull request from the month of adoption. On our data this accounts for three quarters of the apparent fall, and what remains is not distinguishable from zero. The fall in people per pull request shrinks by about a third and remains. Our sample, controls and window differ from those of [87], so the reanalysis shows that the error can produce an effect of the size reported there, not by how much that estimate is off.

**Scripts.** `S43a_parse_shard.py` reads the eleventh-stage collection in parallel shards; the analysis cells are in `S43b_density.py`. Both are in the replication package.

The published study’s own data. We also ran the design of [87] on its public replication package (https://doi.org/10.5281/zenodo.23887338, CC BY 4.0), which holds one record per pull request. The sample (2,246 adopting and 3,798 control repositories), the adoption months, the matching weights and the estimator are theirs: Sun–Abraham, repository and month fixed effects, errors clustered by repository, average over months 1 to 12 after adoption, reference month −2 (their primary choice) or −1. We rebuilt their monthly panel from the records, and it equals theirs in every cell. Their script, run on that panel for the main sample, returns their published estimates (−0.0484 and −0.0191). Only the set of pull requests counted as human changes.

Of the 2,575,257 pull requests from January 2023 to May 2026 that the study counts as human in adopting repositories, 37,679 are recorded in AIDev v5, matched by repository name and pull-request number, and 64,373 carry one of the study’s own agent signatures; 99.8% of the first group are also in the second. Almost all of them (all but eight) come in or after the month of adoption, and one is in a control repository, because the study dates adoption by the first recorded or signed agent pull request and leaves out controls that have one. In months 1 to 12, they make up 5.1% (AIDev) and 8.2% (either source) of the pull requests counted as human in the average repository-month, and 3.5% and 6.0% of all.

*Table S36b. The estimate of [87] with three sets of human pull requests (exploratory). Outcome: distinct human contributors per pull request; mean before adoption among adopting repositories 0.478. 95% intervals from the repository-level influence values of both estimates, so that the interval of a difference takes their dependence into account. Last row of each block: as many pull requests as in the row above, drawn at random in each repository-month (mean of 20 draws).*

| Ref. month | Pull requests counted as human | Estimate [95% CI] | Difference from published | Share |
| --- | --- | --- | --- | --- |
| −2 | As published | −0.048 [−0.063, −0.034] | – | – |
| −2 | Without pull requests recorded in AIDev | −0.036 [−0.050, −0.021] | −0.013 [−0.015, −0.010] | 26% |
| −2 | Also without the study’s signatures | −0.028 [−0.043, −0.013] | −0.020 [−0.024, −0.017] | 42% |
| −2 | Placebo: same number at random | −0.031 [−0.046, −0.016] | −0.017 [−0.020, −0.015] | 36% |
| −1 | As published | −0.019 [−0.033, −0.005] | – | – |
| −1 | Without pull requests recorded in AIDev | −0.007 [−0.022, +0.007] | −0.012 [−0.014, −0.010] | 62% |
| −1 | Also without the study’s signatures | +0.001 [−0.014, +0.015] | −0.020 [−0.023, −0.017] | 104% |
| −1 | Placebo: same number at random | −0.002 [−0.017, +0.012] | −0.017 [−0.019, −0.014] | 88% |

The study’s own test. Its third research question groups 1,011 adopting repositories by the share of agent pull requests opened by user accounts after adoption (medians 2.4%, 16.6% and 66.7%). With reference month −2, the change in density is −0.032, −0.030 and −0.046, and the difference between the highest and the lowest group is −0.013 ([−0.083, 0.057]), which the authors call inconclusive. The groups also differ in size (median 149, 28 and 7 pull requests after adoption). Table S36b changes the count within each repository instead, so the interval of the difference is narrow. Reading. Recorded agent work accounts for 26% of the study’s primary estimate and 62% of its second one; with the study’s own signatures added, for 42% and all of it. With reference month −2, the estimate left (−0.028) is as large as the difference already present in month −1 (−0.028), before any recorded agent pull request; the study reports that month as possible early use. The difference hardly changes if both estimates use the same repository-months (−0.021 for both reference months). Removing the same number of pull requests at random gives 86% and 85% of the difference, because the outcome is a ratio with the number of pull requests below the line: what matters here is the volume that agents add under people’s accounts, not who wrote it. The study’s other primary outcome, the share of newcomers among contributors, shows no detectable change with either set (−0.015, [−0.031, 0.001], and −0.005, [−0.021, 0.011], reference month −2). Two limits remain: agent work without a record or signature stays in all rows, and AIDev ends in March 2026, two months before the study does.

The rule was fixed before the results were seen: first the pull requests that AIDev records, then also those with the study’s signatures. The placebo and the comparison on the same repository-months were added afterwards. Scripts: S50a_build_panel.py builds the monthly panel from the public package and AIDev; S50b_reestimate.py computes Table S36b from that panel, which is in our replication package. The estimates in Table S36b are from our implementation; the study’s own script gives the same values to within 0.0001.

The human sample that AIDev provides. Many of the studies in Table S39 compare agent pull requests with the 6,618 pull requests that version 3 of AIDev labels as human. They were created from January to June 2025 in 818 repositories with more than 500 stars. The public package of [54] (https://doi.org/10.5281/zenodo.18363153, MIT license) adds their commits, with messages, for 6,611 of them. We looked for agent work in three ways: pull requests that AIDev v5 records as agent work, matched by repository and number (86, or 1.3%); markers that the tools write themselves, by the strict rule of S28, in the description or a commit message (277, or 4.2%); and the broader trace rule of the article in the same places (399, or 6.0%). Recorded or strictly marked are 333, or 5.0%. Branch names and commit authors are not public, so these counts are lower bounds.

The published comparison. The first research question of [54] compares 5,080 merged human pull requests with 24,014 merged agent ones on five measures of size, with Cliff’s delta. We computed the measures and the statistic as in its notebook and obtained its five published values (0.5429, 0.4487, 0.2836, 0.4462 and 0.3158). We then changed only the human group (Table S36c). We added two outcomes that the tables of AIDev hold, the merged share and the time to merge. Table S39b gives four more studies that use this sample.

*Table S36c. Human minus agent pull requests, with the human sample of AIDev as labeled and without agent work (exploratory). First five rows: Cliff’s delta, positive where human pull requests are larger; as labeled, these are the published values of [54]. Difference: as labeled minus the second estimate; share: the part of the first estimate that disappears, not shown where that estimate does not differ from zero. Broad rule: recorded or with any trace. 95% intervals from the standard error over 999 repository resamples, shared by all human groups.*

| Human minus agent | As labeled | Without recorded or marked | Difference | Share | Share, broad rule |
| --- | --- | --- | --- | --- | --- |
| Commits | +0.543 [+0.364, +0.722] | +0.529 [+0.346, +0.713] | +0.013 [+0.008, +0.019] | 2.5% | 2.7% |
| Files touched | +0.449 [+0.347, +0.550] | +0.435 [+0.332, +0.538] | +0.014 [+0.009, +0.018] | 3.0% | 3.3% |
| Lines added | +0.284 [+0.165, +0.402] | +0.266 [+0.145, +0.387] | +0.018 [+0.012, +0.023] | 6.2% | 6.5% |
| Lines deleted | +0.446 [+0.347, +0.546] | +0.434 [+0.333, +0.535] | +0.013 [+0.009, +0.016] | 2.8% | 2.9% |
| Lines changed | +0.316 [+0.199, +0.433] | +0.299 [+0.180, +0.418] | +0.017 [+0.012, +0.022] | 5.3% | 5.7% |
| Merged, percentage points | +5.30 [−5.00, +15.60] | +5.69 [−4.61, +15.98] | −0.39 [−0.71, −0.07] | – | – |
| Time to merge, log hours | +1.307 [+0.699, +1.916] | +1.322 [+0.714, +1.931] | −0.015 [−0.029, −0.001] | −1.1% | −1.2% |

Reading. Without the recorded and marked pull requests, 231 or 4.5% of the human group, the five values fall by 2.5% to 6.2%, and all five remain in the same size category. The direction may surprise: the removed pull requests are larger than the other human ones (Cliff’s delta 0.33 to 0.45), and much larger than the recorded agent ones (0.65 to 0.83), so here the agent work that stays in the human group widens the difference. The merged share and the time to merge hardly change. The marked share rises from 2.0% of the pull requests created in January 2025 to 8.0% in June, so a sample from later months would probably carry a larger error.

The rules, the measures and the script S51_labeled_human_sample.py were hashed before any marker was counted, and the script was run once. It names the broad rule as the main one. We report the strict rule first instead, because 104 of the 122 pull requests that only the broad rule finds have a description written by a review tool (“Generated by PR Agent”), which says nothing about who wrote the code; the broad rule gives 2.7% to 6.5%. A second implementation of the statistic gave the same values. The script and its input, one row per pull request without account names, are in the replication package.

## S39. How recent studies define human work, and published results recomputed (exploratory)

Question and protocol. In how many studies can agent work done from people’s accounts remain in the group that is treated as human, how many of them say so, and how much do their results change without it? The protocol was written and hashed before the search. Known beforehand were eleven studies that we had found through AIDev and its citations.

Search. Four queries on arXiv, on titles and abstracts from 1 July 2025 to 30 December 2026, returned 497 papers. We left out 363 by title and 57 by abstract and examined the full texts of the other 77. The bibliographies of the studies that the first reading included cite 56 further arXiv papers from this period; none met the criteria by title or abstract. Of the 99 papers of MSR 2026 that Crossref lists for our terms, at least ten with a suitable title have no version on arXiv, and we did not read them.

By our reading, six of the included studies follow work before and after an adoption: 2605.25438, 2606.26289, 2607.01418 and 2607.01810 for coding agents, and 2607.13196 and 2611.22793 for AI reviewers. The other 50 compare agent and human work or describe it. Inclusion. A study is included if it analyzes records of real projects from 2025 or later and reports a result for a group of work or people that it treats as human, compared with agent work or followed after the adoption of an agent. Of the 77, 56 are included. The others study agent work alone, take their human values from earlier publications, use human work from before 2021, follow the adoption of something other than an agent, or report totals per project or developer without a human group.

Coding. Claude, a language model, coded all texts, in separate readings. The first reading used the first page and the passages that a keyword search selected, with a second look at unclear and influential cases. The second reading covered the whole texts, without their bibliographies. It was made by new instances of the model that saw neither the first codes nor the counts nor the article, under a protocol that was hashed before it began. Where the two readings differed on inclusion, on whether agent work can remain or on whether the paper mentions this, a third new instance read the whole text, without knowing that it was a disputed case, and the majority decided.

Agreement. The first and second reading agreed on the inclusion of 67 of the 77 studies (87%, Cohen’s $\kappa = 0.68$). Among the 50 studies that both included, they agreed on whether agent work can remain for 44 (88%, $\kappa = 0.77$) and on whether the paper mentions the problem for 40 (80%, $\kappa = 0.59$). They differed on 24 studies in at least one of the three. The majority settled all of these except the rule of one study (2607.12428), on which the second and third reading differed; its text names human authors but gives no rule, so we coded it as not stated. The new readings changed the counts: the first reading alone gave 52 included studies, with agent work able to remain in 48, of which 20 did not mention it. Disagreement mostly concerned studies without a clear human group and remarks that mention wrong labels in general terms.

Limits of the coding. All these readings are by the same model, so their agreement shows how steady the codes are, not that they are right. The first protocol foresaw that the authors check a sample; this has not been done, and no person has checked the codes. For each study, Table S39 therefore gives a few words of the paper on which its code rests, with the section, so that readers can check it. All words were found in the texts by a script. In the second reading, the end of two texts was missing; new instances read these two again in full, and their codes did not change. The bibliographies of the six studies that only the later readings include were not searched, and we did not look for public data that would allow their results to be recomputed. All readings are in the replication package.

Result. In 53 of the 56 studies, agent work can remain in the human class (Table S39). In 30, nothing beyond bot and agent accounts is removed; 20 of these use a sample that a dataset labels as human, mostly that of AIDev. In 23, agent work that is recorded, visibly marked or otherwise detected is removed, and the rest can remain. Three studies do not state a rule. Of the 53, 36 mention the problem and 17 do not.

A check that uses no codes. AIDev labels 6,618 pull requests as human, and a text search for this number finds it in 14 of the 56 texts. In 12 of them, AIDev’s sample is the human group from which the study starts (one of the 12 is the paper that introduces it). One text describes a human sample of the same size without naming its source (2606.22721), and one only cites the number (2610.36229). At least 5.0% of these pull requests are recorded in AIDev v5 as agent work or carry a marker that a tool writes itself (Table S36c). Three of the 12 then remove marked work or pull requests that AIDev lists twice. The search misses studies that use the sample without giving its size.

A model of another company. After these readings, gpt-oss-20b, a model with open weights by OpenAI, read the same 77 texts with the same task, under a protocol that was hashed before it saw any text. The model was chosen before any result, no other was tried, and the final codes were not changed. All 77 answers were usable. It agreed with the final codes on the inclusion of 64 of the 77 studies (83%, $\kappa = 0.51$). Among the 54 studies that both include, it agreed on whether the paper mentions the problem for 48 (89%, $\kappa = 0.78$), but on whether agent work can remain for only 26 (48%, $\kappa = 0.14$). If yes and reduced are taken together, agreement is 72%, but no better than chance ($\kappa = 0.03$). By its own codes, 65 studies are included, agent work can remain in 48, and 21 of these do not mention it. Agreement with the second reading alone is similar (86%, 88% and 52%).

What lies behind the disagreement (looked at afterwards). The task ties the answer on whether agent work can remain to the rule that defines the human class. In 16 of the 58 studies where the two can be compared, the model’s answer contradicts the rule that it had chosen itself; for example, it answers no where a paper excludes only the pull requests that AIDev records. In the second reading, this never happens. The model also names the same rule as the final code in only 23 of 54 studies. A smaller model may read such passages less well, but this does not prove our codes right. The share in Table 1 therefore depends on the model that codes, and a check by people remains to be done.

Check of the screening. The same model screened the titles and abstracts of all 496 papers (the 497 without an earlier version of this article), under a second protocol hashed before it began. Of the 56 included studies, it would keep 32, found 23 unclear and would leave out one. Of the 419 papers that we had left out, it would leave out 326, found 56 unclear and would keep 37. As the protocol foresaw for more than 25 such papers, we drew 25 at random and had their full texts read twice, and two of them a third time, by the procedure of the second reading. Seven meet the criteria: 2602.04226, 2604.20779, 2605.23108, 2606.07448, 2606.24429, 2607.05677 and 2609.37985. Agent work can remain in the human class of all seven (yes in three, reduced in four), and five do not mention it. Our screening thus missed some studies, by this sample about ten of the 37, and more may be among the unclear ones, which were not read. Following the protocol, we report this and do not add the seven to Table S39.

*Table S39. The 56 included studies. Human class: the rule that defines human work. Agent work: whether agent work done from a person’s account stays in the human class. Named: whether the paper mentions this. Last column: a few words of the paper on which the code rests, with their section.*

| Title (arXiv number) | Human class | Agent work | Named | Words in the paper (section) |
| --- | --- | --- | --- | --- |
| Who Said CVE? How Vulnerability Identifiers Are Mentioned by Humans, Bots, and Agents in Pull Requests (2601.19636) | Accounts that are not known bots or agents | Stays in | Yes | “classify each account to determine whether it corresponds to a bot” (Identifying Bots (Section 2)) |
| Testing with AI Agents: An Empirical Study of Test Generation Frequency, Quality, and Coverage (2603.13724) | Accounts that are not known bots or agents | Stays in | No | “checking the committer name to determine whether the author was” (3 Research Questions, RQ1 Approach, step 4 (AI Author Identification)) |
| Human-AI Synergy in Agentic Code Review (2603.15911) | Accounts that are not known bots or agents | Stays in | Yes | “These contributions remain in the human category” (II. Experiment Setup, B. Data Collection (Classifying Review Categories)) |
| Augmentation with Dilution? A Large-Scale Empirical Study of Human Contributor Ecosystems After AI Coding Agent Adoption (2606.26289) | Accounts that are not known bots or agents | Stays in | Yes | “the more agent work our panel counts as human” (4.2 Data Collection and Panel Construction) |

| Title (arXiv number) | Human class | Agent work | Named | Words in the paper (section) |
| --- | --- | --- | --- | --- |
| Decoupling Code Complexity from Newcomer Participation: A Causal Study of AI Coding Agent Adoption in OSS (2607.01810) | Accounts that are not known bots or agents | Stays in | Yes | “so every count reflects human contributors only” (IV-D. Outcome measures) |
| From Human-Centric to Agentic Code Review: The Impact of Different Generations of Generative AI Technology on Review Quality (2607.13196) | Accounts that are not known bots or agents | Stays in | No | “to distinguish human and bot accounts” (II.B Data Collection and Preprocessing, Labeling reviewers) |
| Engineering Signals of Human-AI Collaboration in the Agentic Coding Era: A Longitudinal Analysis of 33,228 Pull Requests from vLLM and SGLang with Implications for Biomedical AI Agents and Bioinformatics Pipeline Development (2608.13884) | Accounts that are not known bots or agents | Stays in | Yes | “which distinguishes bot accounts from human accounts” (3.3 Bot/Human Activity Decomposition) |
| Does the AI Reviewer Alleviate or Aggravate the Maintenance Burden? Evidence from GitHub Copilot Reviewer (2611.22793) | Accounts that are not known bots or agents | Stays in | Yes | “classify contributions based on the observable account type” (4.3. Variables) |
| Are Good First Issues Still Good for OSS Newcomers in the GenAI Era? (2612.19582) | Accounts that are not known bots or agents | Stays in | Yes | “experienced humans resolved 15 (9.7%), and newcomers resolved” (3.3.2 Core Concepts) |
| Human and GenAI Responses to Newcomers: From First Pull Requests to Subsequent Contributions (2612.28893) | Accounts that are not known bots or agents | Stays in | Yes | “we classified all remaining accounts as human responders” (3.2.1 Responder Types) |
| How Do Agents Perform Code Optimization? An Empirical Study (2512.21757) | Labeled by a dataset | Stays in | Yes | “limitations, including potential PR author-labeling errors and its” (3.1 Data Preparation) |

| Title (arXiv number) | Human class | Agent work | Named | Words in the paper (section) |
| --- | --- | --- | --- | --- |
| How AI Coding Agents Modify Code: A Large-Scale Study of GitHub Pull Requests (2601.17581) | Labeled by a dataset | Stays in | No | “932,791 Agentic PRs and 6,618 Human PRs across 116,211 repositories” (2 Method, Step 1: Dataset Collection) |
| Code Change Characteristics and Description Alignment: A Comparative Study of Agentic versus Human Pull Requests (2601.17627) | Labeled by a dataset | Stays in | No | “We also use a dataset of 6,618 human PRs (HPRs)” (2.1 Data collection) |
| Let’s Make Every Pull Request Meaningful: An Empirical Analysis of Developer and Agentic Pull Requests (2601.18749) | Labeled by a dataset | Stays in | No | “the AIDev dataset contains 6,618 human-authored PRs” (2.1 Data Preparation) |
| Who Writes the Docs in SE 3.0? Agent vs. Human Documentation Pull Requests (2601.20171) | Labeled by a dataset | Stays in | No | ““human_pull_request” (6,618 PRs from 818 repos) tables” (3.1 Data Collection) |
| Human-Agent versus Human Pull Requests: A Testing-Focused Characterization and Comparison (2601.21194) | Labeled by a dataset | Stays in | No | “provides 932,791 HAPRs and 6,618 HPRs from 116,211 GitHub repositories” (2 Data Preparation) |
| More Code, Less Reuse: Investigating Code Quality and Reviewer Sentiment towards AI-generated Pull Requests (2601.21276) | Labeled by a dataset | Stays in | No | “We separate the data into human-generated PRs (Human-PRs)” (2.1 Dataset) |
| Safer Builders, Risky Maintainers: A Comparative Study of Breaking Changes in Human vs Agentic PRs (2603.27524) | Labeled by a dataset | Stays in | No | “7,191 AI-generated pull requests and 1,402 human-authored pull requests” (4 Methodology) |
| When is Generated Code Difficult to Comprehend? Assessing AI Agent Python Code Proficiency in the Wild (2604.00299) | Labeled by a dataset | Stays in | No | “For human code, we filtered the merged PRs” (3.1 Data Preparation) |

| Title (arXiv number) | Human class | Agent work | Named | Words in the paper (section) |
| --- | --- | --- | --- | --- |
| From Industry Claims to Empirical Reality: An Empirical Study of Code Review Agents in Pull Requests (2604.03196) | Labeled by a dataset | Stays in | No | “categorical classification identifying reviewers as “User” (human) or “Bot” (CRA)” (2 Dataset Description) |
| Do AI Coding Agents Log Like Humans? An Empirical Study (2604.09409) | Labeled by a dataset | Stays in | No | “comprising 33,596 agentic PRs and 6,618 sampled human PRs” (3.1 Repository and PR Selection) |
| To What Extent Does Agent-generated Code Require Maintenance? An Empirical Study (2605.06464) | Labeled by a dataset | Stays in | Yes | “by matching committer names against known AI-agent account identifiers” (4 Research Questions, RQ3, Approach) |
| Predicting Acceptance and Review Effort in Human and Agent Pull Requests (2607.12057) | Labeled by a dataset | Stays in | No | “the human-only view contains only human-authored PRs” (III. Study Design, H. Experimental Views and Splits) |
| Beyond Test Presence: Assessing the Quality and Robustness of Agent-Generated Tests in Open-Source Projects (2607.12068) | Labeled by a dataset | Stays in | No | “requests created by human developers (Human-PRs)” (II. Study Design, Phase 1: Metadata Manifest Generation) |
| AgenTag: Attribution of AI Coding Agents from Behavioral Fingerprints (2608.00966) | Labeled by a dataset | Stays in | Yes | “sampled by AIDev from repositories with more than 500 stars” (IV. Study Design, A. Dataset) |

| Title (arXiv number) | Human class | Agent work | Named | Words in the paper (section) |
| --- | --- | --- | --- | --- |
| Not All Agents Are Equal: Code Quality and Post-Merge Maintenance Across Five Autonomous Coding Agents in the Wild (2609.17598) | Labeled by a dataset | Stays in | No | “AIDev’s human PR sample drawn from the same repositories” (3.1 Corpus construction) |
| Who Finishes the Job? A Study of Follow-Up Fixes and Commit Authorship on AI Coding Agent Pull Requests (2609.26847) | Labeled by a dataset | Stays in | Yes | “The human PRs are AIDev’s curated human pull request” (3.2 Dataset) |
| Co-Modifying Application Code and Deployment Infrastructure: A Causal Study of AI Agent Pull Requests (2610.12849) | Labeled by a dataset | Stays in | Yes | “the MOSAIC-3M human baseline may include uninstrumented AI assistance” (2.1 Target Datasets and Repository Quality Filtering) |
| Revisiting the Survival of Agent-Attributed Code: How Measurement Choices Decide the Verdict (2611.21784) | Labeled by a dataset | Stays in | Yes | “the human baseline may still contain AI-assisted code” (1 Introduction) |
| Characterizing Human-Agent Dynamics in Agent-authored Pull Requests (2612.33959) | Labeled by a dataset | Stays in | Yes | “Human denotes an account with no remaining agent” (II. Methodology, A. Data Collection & Structure) |
| AI Code in the Wild: Measuring Security Risks and Ecosystem Shifts of AI-Generated Code in Modern Software (2512.18567) | Code that a text detector does not flag | Reduced | Yes | “the sample is labeled “human-written”” (3.3 Cascade-Aggregation Framework) |
| A Large-Scale Comprehensive Measurement of AI-Generated Code in Real-World Repositories (2603.27130) | Work from before the first observed AI commit | Reduced | Yes | “reducing the chance of unmarked AI assistance” (III. Measurement Pipeline, A.3 Human Code Alignment (Pre-AI and stable-period controls)) |

| Title (arXiv number) | Human class | Agent work | Named | Words in the paper (section) |
| --- | --- | --- | --- | --- |
| Adoption and Impact of Command-Line AI Coding Agents: A Study of Microsoft’s Early 2026 Rollout of Claude Code and GitHub Copilot CLI (2607.01418) | People who never used the agents | Reduced | Yes | “PR creators who never used either tool” (5.1 Part 1: Synthetic-control estimate (CausalImpact), Dataset) |
| The Rise of AI Teammates in Software Engineering (SE) 3.0: How Autonomous Coding Agents Are Reshaping Software Engineering (2507.15003) | Recorded agent work removed | Reduced | No | “to serve as human-created PRs, i.e., Human-PRs” (3.2 Dataset Overview) |
| On Autopilot? An Empirical Study of Human-AI Teaming and Review Practices in Open Source (2601.13754) | Recorded agent work removed | Reduced | No | “we collected all non-AIDev PRs submitted between the first” (3.1 Data Collection) |
| Will It Survive? Deciphering the Fate of AI Agent-Authored Code in Open Source (2601.16809) | Labeled by a dataset, without recorded agent work | Reduced | Yes | “We also exclude five PRs that AIDev lists as both” (1 Introduction) |
| For Coding Agents, the Repository Matters (2606.28235) | Recorded agent work removed | Reduced | Yes | “We excluded pull requests whose numbers AIDev labels as” (III. Study Design, F. Human comparison) |
| VeeReview: Measuring Build-Verify Pairs in Agent-Authored Pull Requests from a V-Model Perspective (2610.29143) | Recorded agent work removed | Reduced | Yes | “contributors who drove an agent in the same repository” (4.3 Matched human cohort) |
| Are Coding Agents Generating Over-Mocked Tests? An Empirical Study (2602.00409) | Work with agent traces removed | Reduced | Yes | “while other commits as non-agent commits” (2.4 Detecting Agent Commits) |
| Investigating Autonomous Agent Contributions in the Wild: Activity Patterns and Code Change over Time (2604.00917) | Work with agent traces removed | Reduced | Yes | “the presence of agent watermarks in the PR description” (3.1 Data Curation) |

| Title (arXiv number) | Human class | Agent work | Named | Words in the paper (section) |
| --- | --- | --- | --- | --- |
| These Aren’t the Reviews You’re Looking For How Humans Review AI-Generated Pull Requests (2605.02273) | Work with agent traces removed | Reduced | Yes | “we filtered out pull requests whose bodies contained AIrelated keywords” (3.2.1 Filtering Human PRs) |
| Agentic Delegation and the Language Frontier of Software Developers: A Model and Evidence from Claude Code on GitHub (2605.25438) | Work with agent traces removed | Reduced | Yes | “only commits without the Claude co-author trailer” (8.2 Decomposing assisted and unassisted production) |
| Do These Violent Delights Have Violent Ends? Measuring the Post-Merge Fate of Agentic Code (2607.09902) | Work with agent traces removed | Reduced | Yes | “commit signature against known agent names” (III. Methods, 2 Commit & PR Collection & Classification) |
| How Do AI Coding Agents Contribute to Software Development? an Empirical Study of Agentic Pull Requests (2607.21832) | Work with agent traces removed | Reduced | Yes | “nor includes any of the agentic PRs’ evidences” (3.2 Data Collection) |
| How Do Coding Agents Optimize Software and Report Performance Validation? A Large-Scale Empirical Study of Open-Source Pull Requests (2610.03969) | Work with agent traces removed | Reduced | Yes | “does not confirm human authorship. We therefore exclude AI-assisted PRs” (3.1.2 Large-Scale Extension and Balanced Sample) |
| Reviewing Beyond the Change: Repository Size and Existing Code Across Agent and Human Pull Requests (2610.15567) | Work with agent traces removed | Reduced | Yes | “head branch and title carry no agent or AI-tool marker” (3.2 Arms and selection) |
| Do AI Coding Agents Write Infrastructure as Code Like Humans? An Empirical Study of GitHub Pull Requests (2610.34613) | Work with agent traces removed | Reduced | Yes | “all others are human (no agent trace found)” (III. Study Design, A. Data Collection and Authorship (Authorship labeling)) |

| Title (arXiv number) | Human class | Agent work | Named | Words in the paper (section) |
| --- | --- | --- | --- | --- |
| Testing with Coding Agents: A Large-Scale Comparison of Agent-Supported and Human-Authored Pull Requests (2610.35297) | Work with agent traces removed | Reduced | Yes | “places agent-supported PRs in the human-authored group” (4.2.3 Pull Request Classification) |
| Agent or Human? Detecting Commits by AI Coding Agents in the Absence of Authorship Signatures (2610.36229) | Work with agent traces removed | Reduced | Yes | “Human commits carry no recognized AI-assistance signature” (3.2 Commit Selection) |
| Agents on the Patch Path: Mining AI-Associated Security Remediation in GitHub Security Advisories (2611.09808) | Work with agent traces removed | Reduced | Yes | “not proof that no AI tool was involved” (5.1 Cohorts, paths, and outcome) |
| How AI Agents Refactor, and How We Perceive It (2612.17282) | Work with agent traces removed | Reduced | Yes | “a commit carries an AI co-author trailer” (3.2.2 Dataset-classified human PRs) |
| Tone and Toxicity: Unveiling Affective Dynamics Around AI Pull Requests (2612.31770) | Work with agent traces removed | Reduced | Yes | “person accounts whose comment does not say that it was” (4.2. Sentiment by Author Group (RQ2.1)) |
| Merged, but Maintained? Refactoring and Code Quality in Agent-Authored Pull Requests (2612.42292) | Work with agent traces removed | Reduced | Yes | “human-authored PRs exclude bot and agentic contributions” (III. Methodology, B. Data Extraction) |
| Hot Fixing in the Wild (2604.26892) | Not stated | Unclear | No | “we separate hot fix PRs authored by human developers” (3 Analysis Approach for Hot Fix Behaviours) |

| Title (arXiv number) | Human class | Agent work | Named | Words in the paper (section) |
| --- | --- | --- | --- | --- |
| Habituation at the Gate: Rising Approval and Declining Scrutiny in Human Review of AI Agent Code (2606.22721) | Not stated | Unclear | No | “we crawled review records for 6,618 human-authored PRs” (3.5 Calendar-Based Human PR Control) |
| Trust but Verify? Uncovering the Security Debt of Autonomous Coding Agents (2607.12428) | Not stated | Unclear | No | “A human author committed 50 of the 74 genuine” (3.2 RQ2: Genuine Secrets and Review Outcomes) |

What the studies themselves report. The infrastructure study [5] separates 27,842 pull requests with agent traces that people opened from 199,343 human ones. Their merged shares are 87.4% and 78.9%; that of pull requests opened by agent accounts is 76.3%. If the first group were counted as human, the human share would be 79.9%, and the gap to the agent accounts would be 3.6 instead of 2.6 points (our arithmetic). A study of developers who adopt Claude Code [60], which counts agent work on purpose, also reports its effects without commits signed by the agent: the number of languages used in a month rises by 1.66 instead of 2.53 in the month of adoption, by 0.69 instead of 1.23 one month later and by 0.29 instead of 0.69 two months later, which is 34%, 44% and 59% less.

Recomputed results. We looked for included studies in which agent work can remain, whose public data identify each pull request and whose main result can be recomputed without new labels or model training. Besides [87] (Table S36b) and [54] (Table S36c), five qualified. Targets, statistics and the removal rule were fixed and hashed before any result was recomputed without the removed pull requests (S52_PLAN.md). The rule is that of Table S36c: recorded in AIDev v5, or marked by the strict rule of S28. The other studies have no public package, a package that we could not reach, no identifiers, or a main result that needs new labels or training.

*Table S39b. Five published results with and without recorded or marked agent work in the human group (exploratory). n (removed): pull requests in the human group, and those that the rule removes. Ratios compare agents with people; the follow-up fix is one within 30 days. Repeated: our result with the same human group. Difference: repeated minus without; for ratios, of the logarithms. Share: the difference as a part of the repeated value; for ratios, of its logarithm; a negative share means that the result becomes stronger. 95% intervals from the standard error over 999 repository resamples shared by both versions (499 for [61]); they are wider than the published ones, which treat pull requests or lines as independent.*

| Study and result | n (removed) | Published | Repeated | Without recorded or marked | Difference | Share |
|---|---|---|---|---|---|---|
| [79]: follow-up fix, odds ratio | 4,063 (126) | 1.41 | 1.414 [1.03, 1.95] | 1.430 [1.04, 1.97] | −0.011 [−0.038, 0.015] | −3.3% |
| The same, verified fixes | 4,063 (126) | 1.62 | 1.622 [0.94, 2.78] | 1.709 [0.98, 2.98] | −0.052 [−0.159, 0.054] | −10.9% |
| [61]: changed line, hazard ratio, supervised agents | 1,327 (32) | 0.888 | 0.888 [0.61, 1.29] | 0.901 [0.62, 1.31] | −0.014 [−0.062, 0.034] | 11.5% |
| The same, Devin | 1,327 (32) | 0.896 | 0.896 [0.42, 1.89] | 0.906 [0.43, 1.92] | −0.011 [−0.059, 0.037] | 10.1% |
| [84]: weight of submitter attributes, % | 6,618 (333) | 69.00 | 69.00 [63.0, 75.0] | 69.64 [63.3, 76.0] | −0.64 [−1.82, 0.54] | −0.9% |
| [55]: projects where people change logging more often, % | 3,276 (152) | 58.4 (45 of 77) | 58.4 (45 of 77) | 58.4 (45 of 77) | 0.0 | 0.0% |
| [46]: merged share, % | 30,237 (187) | 72.3 (of 29,808) | 72.45 | 72.41 | 0.04 [−0.01, 0.08] | 0.0% |

Reading. We obtained the published values of the first four studies. Every direction and every ranking stays, and no difference in Table S39b can be told from zero; those of Table S36c can. For [46], we obtained the published number of bot pull requests (1,206) but 30,237 human ones instead of 29,808, so that row is not a reproduction; it is shown for completeness, and the article does not use it. Its human group contains no pull request recorded in AIDev, and commit messages are public for two thirds of it, so the count of 187 marked ones is a lower bound. With the difference of Table S36c, the changes range from none to 12% of the published effect.

Departures from the plan. For [61], we used 499 resamples instead of 999 because of the size of the data (644,177 lines), and the Breslow approximation for ties in the resamples; the estimates use the Efron rule. For [46], we report the merged share only, because we did not obtain the published share of pull requests with a response. Script: S52_published_results.py; it reads the public packages, which we do not redistribute.

# PART C. ROBUSTNESS OF THE REMAINING EFFECT AND OF THE DECOMPOSITION

## S23. Robustness of the eleventh-stage effect and delivery measures (exploratory)

This section complements article Sections 6.5 and 6.6 and examines whether selecting repositories and base months on activity just before each repository’s own adoption could produce the jump at $e = 0$. Script: `stage11_preregistered/exploratory/S8_stage11_robustness.py, repeated with the correction of S30;` output `ROBUSTNESS.md` and `ROBUSTNESS.json`, which also list per-cohort effects, per-cell counts of treated and control repositories and the Rambachan–Roth breakdown.

**Is the effect produced by how the sample and base month were chosen?** The registered rule selects repositories, and fixes each one’s base, on activity in the months just before its own adoption, which treated and not-yet-treated units meet at different calendar times. We re-estimated the effect with a rule that is the same for every unit: at least five human pull requests merged in January–April 2025, before the first adoption cohort (1,727 repositories, 1,392 shared with the registered sample). The base was pooled over the four months before each cohort’s adoption month (Table S23; exploratory). The effect is +2.09 points with the registered base and +2.16 with the pooled one, +1.22 ([−0.16, 2.60]) on the registered sample with the pooled base, and +2.34 among cells observed for $e = 0..2$; the pre-adoption estimates remain near zero (−0.29, [−1.18, 0.60]). Weighting repositories by their human pull requests gives +0.78 ([−0.42, 1.97]), not distinguishable from zero. The point estimates rise with early agent use, from +1.37 in the lowest tertile of agent pull requests to +2.65 in the highest, but the registered test of this gradient (H33) is not supported. The share of human pull requests reaching the 30-item cap of the collector did not change (+0.09, [−0.06, 0.24]), so the cap does not produce the effect. The effect is +0.37 points ([−1.76, 2.49]) in the 527 repositories whose branch rules require an approving review and +3.29 ([1.50, 5.09]) in the 1,200 without such a rule (difference −2.93, [−5.68, −0.18]). Rules and CI configuration were read through the GitHub API in December 2026 (`S10_rules_ci.py`, `S11_rules_ci_analysis.py`, output `RULES_CI.md`), after adoption, and classic branch protection is not visible to outside readers. The share of human pull requests with a review or comment by a bot rose by 3.63 points ([1.35, 5.90]); bot activity is not counted as a second person, and this rise is consistent with, but does not show, bot review replacing part of human review.

**Delivery measures.** Over the same months all merged pull requests, agent pull requests included, rose by 0.38 log points ([0.32, 0.43]), about 46%, and the median lead time of human pull requests fell by 0.15 log points ([−0.23, −0.07]), about 14%. By DORA’s throughput measures, adopting teams improved while the share of their human-attributed work merged with a second person declined in the average repository; part of the faster delivery reflects the changed mix of pull requests (Table S23b).

*Table S23. Eleventh stage, robustness of the effect to sample and base-month selection, and delivery measures (exploratory). Average effects over e = 0..5 with the registered estimator; 999 repository-cluster bootstrap resamples (seed 20261219); two-sided, uncorrected p. Row A reproduces the registered estimate of H32 (+1.77); its interval differs slightly from article Table 4 ([0.43, 3.10]) because the registered analysis used another bootstrap seed (20261213). The calendar-window sample uses one rule for every unit: at least five human pull requests merged in January–April 2025. The pooled base is the mean over the four months before each cohort’s adoption month (at least three pull requests), applied identically to treated and control units.*

| Specification (exploratory) | Repos | Effect on no-second-person share (pp, unless noted) [95% CI] | p |
| --- | --- | --- | --- |
| Registered sample and base (A, = H32) | 1,614 | +1.77 [+0.47, +3.07] | 0.008 |
| Calendar-window sample, base e = −1 (B) | 1,727 | +2.09 [+0.82, +3.35] | 0.001 |
| Calendar-window sample, pooled base (C) | 1,727 | +2.16 [+0.83, +3.50] | 0.002 |
| Registered sample, pooled base (D) | 1,614 | +1.22 [−0.16, +2.60] | 0.08 |
| C, weighted by human pull requests (E) | 1,727 | +0.78 [−0.42, +1.97] | 0.20 |
| C, cells observed for e = 0..2 only (F) | 1,727 | +2.34 [+1.23, +3.45] | <0.001 |
| C, lowest / middle / highest tertile of early agent pull requests | | +1.37 [−0.45, +3.19] / +2.30 [+0.42, +4.18] / +2.65 [+1.00, +4.30] | 0.14 / 0.017 / 0.002 |
| C, decomposition: within author class / composition | | +0.90 [−0.00, +1.81] / +1.26 [+0.25, +2.28] | 0.051 / 0.015 |
| C, rules require an approving review / no such rule | 527 / 1,200 | +0.37 [−1.76, +2.49] / +3.29 [+1.50, +5.09] | 0.74 / <0.001 |
| C, difference (approving review required − not) | | −2.93 [−5.68, −0.18] | 0.037 |
| C, by tertile of pre-adoption human pull requests (≤34 / 35–144 / >144) | 582 / 572 / 573 | +5.32 [+1.71, +8.93] / +2.92 [+0.67, +5.16] / −0.45 [−2.09, +1.19] | |
| C, no required review, weighted by human pull requests | 1,200 | +2.50 [+0.18, +4.81] | |
| C, CI configured (98% of repositories) | 1,697 | +2.16 [+0.76, +3.57] | 0.003 |
| C, share with bot review or comment | | +3.63 [+1.35, +5.90] | 0.002 |
| C, share reaching the 30-item collection cap | | +0.09 [−0.06, +0.24] | 0.23 |

| Specification (exploratory) | Repos | Effect on no-second-person share (pp, unless noted) [95% CI] | p |
| --- | --- | --- | --- |
| C, log all merged pull requests (log points) | | +0.38 [+0.32, +0.43] | <0.001 |
| C, log median lead time of human pull requests (log points) | | −0.15 [−0.23, −0.07] | <0.001 |

**Mechanics of the effect (Table S23b).** Specification C. Human pull requests only.

*Table S23b. Eleventh stage, mechanics of the effect (exploratory; `S13_mechanics.py`, `S16_class_counts.py`). Lead times and counts by class use base month $g - 1$ for class counts and the pooled base otherwise; author classes are defined relative to the adoption month of each cohort. Relative-magnitudes breakdown (registered / calendar-window sample): $\bar{M}$ = 0.25 / 0.35. Effects by cohort range from −0.81 (2026-01) to +5.59 (2025-10); per-cohort estimates and per-cell counts of treated and control repositories are in `ROBUSTNESS.md`.*

| Outcome (calendar-window sample) | Effect e = 0..5 [95% CI] |
| --- | --- |
| No-second-person share, cells with ≥ 1 / ≥ 3 / ≥ 5 pull requests (pp) | +2.36 [0.82, 3.90] / +2.16 [0.74, 3.59] / +1.86 [0.54, 3.18] |
| log(1 + human pull requests merged per month) | +0.19 [0.13, 0.24] |
| log(1 + pull requests merged without a second person) / with a second person | +0.18 [0.13, 0.24] / +0.12 [0.07, 0.17] |
| log(1 + median lead time, hours), all human pull requests | −0.17 [−0.25, −0.08] |
| log(1 + median lead time), within pull requests without a second person / with a second person | −0.10 [−0.19, −0.02] / −0.10 [−0.19, −0.01] |
| Maintainers, log(1 + merged pull requests): adoption month / e = 0..5 / e = −4..−2 | +0.25 / +0.11 [0.06, 0.17] / −0.08 [−0.13, −0.04] |
| Maintainers, log(1 + merged without a second person): adoption month / e = 0..5 / e = −4..−2 | +0.24 / +0.13 [0.08, 0.19] / −0.06 [−0.10, −0.02] |
| Contributors, log(1 + merged pull requests): adoption month / e = 0..5 / e = −4..−2 | +0.02 / −0.06 [−0.11, −0.01] / −0.02 [−0.06, +0.02] |
| Contributors, log(1 + merged without a second person): e = 0..5 | +0.02 [0.00, 0.04] |
| New authors, log(1 + merged pull requests) / without a second person: e = 0..5 | +0.42 [0.33, 0.51] / +0.05 [0.03, 0.08] |

**Twelfth stage, exploratory checks of the traces (Table S23c).** Run after the registered analysis, on the 83,436 sampled pull requests left by the correction of S30, and with the same estimator (`S17_trace_exploratory.py`; 999 repository-cluster bootstrap resamples, seed 20261224). Tool families are assigned from the matched trace text; a pull request can carry several.

*Table S23c. Twelfth stage, exploratory checks (not registered). Traced pull requests by family: Claude 1,841; Copilot 1,824; Jules/Gemini 244; Cursor 110; Codex 94; Devin 55.*

| Quantity (calendar-window sample, 1,727 repositories) | Estimate (pp) | 95% CI |
| --- | --- | --- |
| Trace share, tool family other than the first attributed agent, e = 0..5 | +1.02 | [0.54, 1.51] |
| Same, before adoption (e = −4..−2, base g − 1) | −0.09 | [−0.40, 0.22] |
| Trace share, tool family of the first attributed agent, e = 0..5 | +3.01 | [2.46, 3.56] |
| Trace share by tertile of merged agent pull requests (≤16 / 17–37 / >37) | +3.19 / +3.94 / +4.23 | [2.04, 4.34] / [2.69, 5.19] / [3.10, 5.36] |
| Within adopting repository-months (e = 0..5): no-second-person share, traced minus untraced | +4.23 | [1.77, 6.70] |

**Twelfth stage, who produces the traced work (Table S23d).** Added after the registered analysis, on the same data (`S19_revision_checks.py`; 999 repository-cluster bootstrap resamples, seed 20261222; output `REVISION_CHECKS.md`). The trace collector did not record the pull-request author, so author identity is approximated by the e-mail of the first commit author that is not an AI tool or bot (available for 99.2% of post-adoption pull requests). Cell comparisons average, over cells that contain both traced and untraced pull requests after adoption (e = 0..5), the difference in the share merged without a second person. The corrected trace rule adds word boundaries to tool names in trailers and author names, matches AI-tool addresses only (not any address at openai.com), and matches `aider` only as a tool account; it flags 4,421 sampled pull requests against 4,187 for the registered rule (4,033 both). Agent bot commits are commits authored by the accounts of the Cursor, Copilot, Claude, Devin or Jules agents inside pull requests opened by a person: 262 of 2,143 traced pull requests after adoption (12.2%).

*Table S23d. Twelfth stage, who produces the traced work, corrected trace rule and agent bot commits (exploratory; difference-in-differences rows use the estimator of Table S33d with a pooled base over e = −4..−1). The last within-cell comparison of Table S23c does not hold author constant; this table does.*

| Quantity | Estimate | 95% CI |
| --- | --- | --- |
| Traced minus untraced, within repository × month (1,429 cells) | +4.23 pp | [1.76, 6.71] |
| Same, within repository × month × author class (1,159 cells) | −1.19 pp | [−3.29, 0.90] |
| Same, within repository × author, e = 0..5 (826 cells) | −2.79 pp | [−4.83, −0.74] |
| Same, within repository × author × month (640 cells) | −3.23 pp | [−5.59, −0.87] |
| Authors with a traced pull request after adoption: share merged alone before adoption (e = −4..−1) / untraced after / traced after | 57.7% / 58.3% / 41.7% | 3,509 / 4,293 / 1,983 PRs |
| Other authors: before / after adoption | 22.1% / 21.8% | 19,258 / 22,520 PRs |
| H35 with the corrected rule | +4.11 pp | [3.38, 4.84] |
| H36 with the corrected rule | +1.34 pp | [−0.24, 2.92] |

| Quantity | Estimate | 95% CI |
| --- | --- | --- |
| Trace share, excluding pull requests with agent bot commits | +3.47 pp | [2.81, 4.14] |
| No-second-person share, excluding pull requests with agent bot commits | +1.68 pp | [0.09, 3.27] |
| Same, first agent with bot account / on user account | +2.25 / +0.79 pp | [−1.20, 5.70] / [−1.13, 2.71] |
| Difference, user minus bot account | −1.46 pp | [−5.30, 2.38] |
| Share of sampled pull requests with agent bot commits | +0.59 pp | [0.32, 0.86] |

**Eleventh stage, behavior–composition decomposition (Table S23e).** This analysis is exploratory and uses the person-level decomposition of S40.3 (`S23_decomposition.py`, which calls `four_eyes_verify.verification_decomposition`). It runs on all human-attributed pull requests in `stage11_panel.csv.gz`, with authors identified by sequential identifiers within each repository.

- **Periods:** for each adoption cohort g, period 0 is g − 4..g − 1 and period 1 is g..g + K. K is at most 5, and it is the largest value for which at least 50 repositories remain untreated through g + K. Those untreated repositories, over the same calendar months, are the controls.
- **Inclusion:** repositories need at least 5 pull requests in period 0.
- **Estimate:** cohort differences (treated mean minus control mean of each component) are averaged with weights equal to the number of treated repositories.
- **Uncertainty:** 999 repository-cluster bootstrap resamples, seed 20261225.
- **Sample:** 1,823 treated repositories; 3,368 repository-window rows.

*Table S23e. Behavior–composition decomposition of the effect of adoption on the share of human-attributed pull requests merged without a second person (exploratory). The behavior share of the effect is 0.06 (bootstrap 95% interval [−1.42, 0.70]). In treated repositories alone, before differencing against controls, the change is +2.36, behavior +1.37 and composition +0.99.*

| Component | Effect (pp) | 95% CI |
| --- | --- | --- |
| Change in the share merged without a second person | +2.24 | [0.18, 4.31] |
| Behavior (review of continuing authors’ work) | +0.14 | [−0.96, 1.25] |
| Composition (reallocation + entry + exit) | +2.10 | [0.25, 3.95] |
| Reallocation between continuing authors | +1.29 | [0.36, 2.23] |
| Entry of new authors | +0.06 | [−1.07, 1.18] |
| Exit of authors | +0.75 | [−0.26, 1.75] |

Raw components. The effects in Table S23e are differences between adopting repositories and repositories not yet treated. Table S23g shows the two groups separately. The behavior component is positive in both, so the absence of a detectable behavior effect is relative to a rise that the controls share. Several explanations are possible, a common upward drift or anticipation among repositories that adopt later, and our data do not separate them. The composition component is positive among adopting repositories and negative, with an interval that includes zero, among the controls; about half of the composition effect comes from the controls.

*Table S23g. Components of the decomposition by group (exploratory). Change in percentage points between the four months before and up to six months from adoption, with the cohort weights of Table S23e; 95% repository-cluster bootstrap intervals (S48_components_and_threshold.py).*

| Component | Adopting repositories | Repositories not yet treated | Difference (effect) |
| --- | --- | --- | --- |
| Total change | +2.36 [1.41, 3.31] | +0.12 [−1.66, 1.90] | +2.24 [0.18, 4.31] |
| Behavior | +1.37 [0.90, 1.84] | +1.23 [0.22, 2.23] | +0.14 [−0.96, 1.25] |
| Composition | +0.99 [0.22, 1.76] | −1.11 [−2.72, 0.51] | +2.10 [0.25, 3.95] |

**Eleventh stage, FOUR-EYES diagnostic of individual repositories (Table S23f).** This analysis is exploratory. The rules (`DIAG_RULES.md`) and the script (`S24_diagnose.py`) were hashed before the single run (`HASH_S24.txt`).

### How each repository is diagnosed

- **Periods:** as in Table S23e.
- **Components:** each one is adjusted by subtracting the mean of the cohort’s control repositories.
- **Uncertainty:** an interval for the change, from 200 resamples of pull requests within each period.
- **Labels:**
  - *Stable*, if the interval includes zero;
  - otherwise, the component with the largest adjusted value in the direction of the change: Discipline (behavior), Concentration (reallocation) or Replacement (entry and exit).

### Validation

- **Reliability:** the repository’s pull requests are split into two halves by a hash, and each half is diagnosed separately.
- **Known groups:** branch rules read in December 2026 (`rules_ci.csv`).
- **Link to AI:** the Spearman correlation with the post-adoption traced share of the stage-12 sample.

*Table S23f. FOUR-EYES diagnostic of the adopting repositories of the eleventh stage (exploratory). The median repository has 171 human-attributed pull requests across the two periods. Replacement diagnoses are concentrated in smaller repositories (median 48 pull requests before adoption, against 62 for Stable and 91.5 for Discipline).*

| Result | Value |
| --- | --- |
| Repositories diagnosed | 1,823 |
| Stable | 866 (47.5%) |
| Rise: Replacement / Discipline / Concentration | 229 / 144 / 112 (12.6% / 7.9% / 6.1%) |
| Fall: Discipline / Replacement / Concentration | 304 / 114 / 54 (16.7% / 6.3% / 3.0%) |
| Split-half correlation: change / behavior / reallocation / replacement | 0.70 / 0.57 / 0.65 / 0.55 (1,722 repositories) |
| Type agreement, repositories non-stable in both halves | 84.7% of 596; Cohen’s $\kappa = 0.74$ |
| Reallocation, required approval minus no pull-request rule | −1.28 pp [−2.14, −0.47] (565 vs 980 repositories) |

| Result | Value |
| --- | --- |
| Change, required approval minus no pull-request rule | −4.30 pp |
| Spearman ρ, composition vs post-adoption traced share | 0.054 [0.005, 0.105] (1,569 repositories) |
| Spearman ρ, behavior vs traced share | 0.071 |

## S24. Further checks of the decomposition and diagnostic (exploratory)

Two scripts were run after Table S23f, and repeated with the correction of S30. `S25_diag_checks.py` (output `DIAG_CHECKS.md`) re-ran the split-half diagnoses with a different seed (20261227); `S26_review_checks.py` (hash in `HASH_S26.txt`, recorded before the run; seed 20261228; output `REVIEW_CHECKS.md`) adds further checks of the decomposition, the diagnostic and the effect.

- **Stable versus non-stable across halves:** of 1,722 repositories, 617 are stable in both halves, 600 non-stable in both and 505 stable in only one. These counts come from the `S25_diag_checks.py` re-run, which explains the 600 here against 596 in Table S23f.
- **Composition and traced share, controlling for repository size:** the Spearman partial correlation, controlling for log pull requests, is 0.033.
- **Regression to the mean:** Discipline-fall repositories are not over-represented in the top quartile of the pre-period share (21.1%, against 25% expected).

*Table S24. Further checks of the decomposition, the diagnostic and the eleventh-stage effect (exploratory). Bootstrap intervals from 999 repository resamples. The all-cohort calendar-window estimate reproduces Table S23 (+2.16) from the panel file, which checks the reimplementation used for the cohort exclusion.*

| Check (`S26_review_checks.py`) | Result |
| --- | --- |
| Sample flow | 3,119 repositories with human-attributed pull requests; registered rule 1,614; calendar-window rule 1,727; decomposition rule 1,892, of which 1,823 treated (65 in the March 2026 cohort without controls, 4 without human-attributed pull requests after adoption); all 1,614 registered repositories are in the decomposition sample |
| Seven-label agreement across halves | 64.6%, κ = 0.48 (1,722 repositories); 67.7%, κ = 0.52 at or above the median of 187 pull requests |
| Stable versus non-stable across halves | 70.1%, κ = 0.40; 72.3%, κ = 0.45 at or above the median |
| Mixed: largest component not distinguishable from the runner-up | 36.7% of 957 non-stable repositories (200 resamples, 95% interval of the difference) |
| Variance across repositories / mean sampling variance | behavior 4.22, reallocation 4.17, replacement 3.42; implied SD of true effects 8.8 / 8.1 / 9.9 pp |

| Check (`S26_review_checks.py`) | Result |
| --- | --- |
| Reallocation as a share of the summed absolute components, approval minus no rule | −0.014 [−0.047, +0.019] |
| Share labeled Concentration-rise, approval minus no rule | −1.2 pp [−3.7, +1.2] (5.5% vs 6.7%) |
| Share labeled Discipline-fall, approval / no rule | 25.7% / 12.6% |
| Repositories with at most one human merger before adoption | 590 of 1,823 (32.4%) |
| Decomposition with four-month periods on both sides: change / behavior / reallocation / replacement | +2.66 [0.83, 4.35] / +0.34 [−0.55, 1.19] / +1.37 [0.69, 2.05] / +0.95 [−0.24, 2.13] pp (1,819 treated repositories) |
| Calendar-window effect (spec C), all cohorts / without the 2026-01 and 2026-02 cohorts | +2.16 [0.79, 3.50] / +2.20 [0.82, 3.59] pp (1,727 / 1,452 treated repositories) |

## S27. Eleventh-stage effect by number of mergers before adoption (exploratory)

`S29_merger_check.py` (SHA-256 `b36b63fe…`, recorded in `HASH_S29.txt` before the run; seed 20261229) re-estimates the calendar-window effect of the eleventh stage (specification C) after restricting treated and not-yet-treated repositories alike by the number of distinct human mergers in the four months before each repository’s adoption month. It was written to check whether the effect comes from projects in which no second person can review.

*Table S27. Callaway–Sant’Anna average effects over $e = 0..5$, not-yet-treated controls, base pooled over the four months before adoption, 999 repository-cluster bootstrap resamples (`MERGER_CHECK.md`). The single-merger count here (553) differs from the 590 of Table S33b because this sample is the calendar-window sample, not the decomposition sample.*

| Sample | Effect on no-second-person share (pp) | 95% CI | Repositories |
| --- | --- | --- | --- |
| All (reproduces specification C) | +2.16 | [+0.77, +3.53] | 1,727 |
| At least two human mergers before adoption | +2.41 | [+1.12, +3.70] | 1,174 |
| At least three human mergers before adoption | +2.74 | [+1.30, +4.18] | 944 |
| At most one human merger before adoption | +2.23 | [−1.30, +5.91] | 553 |

## S28. Further checks (exploratory)

`S30_revision_v20.py` (SHA-256 d668df5d…, recorded in `HASH_S30.txt` before the run; seed 20261230; output `REVISION_V20.md`) was run once on 23 December 2026. The decompositions in rows 1–12 of Table S28a and the contrasts by merge role in Table S28c repeat calculations made earlier, so their results were known when the script was written. The fixed-window rules, the second adoption date, the activity contrast and the person-level comparison were computed for the first time in this run. No check was registered. The tables show the results with the correction of S30.

**Weights and subgroups.** Weights are the human-attributed pull requests of a repository in the four months before adoption, for adopting and control repositories alike; the 95th-percentile cap is 731. Subgroups restrict adopting and control repositories by the same rule. **Fixed window.** The registered sample requires ten merged agent pull requests by 31 March 2026. The fixed-window rows require instead at least five or ten merged agent pull requests opened in the adoption month or the next. This also conditions on behavior after adoption, but gives every cohort the same time; repositories with fewer than ten in all were never collected. **Second adoption date.** The first month with a sampled pull request that carries a visible trace replaces the month of the first agent pull request where it is earlier (272 of 1,727 repositories). **Placebo.** Both placebo rows compare two periods before adoption.

*Table S28a. Decomposition of the change in the share merged without a second person: weights, subgroups, alternative rules and placebo periods. Realloc.: reallocation between continuing authors. Percentage points relative to not-yet-treated repositories; 95% intervals from 999 repository-cluster bootstrap resamples.*

| Specification | Repos | Change | Behavior | Realloc. | Entry | Exit |
| --- | --- | --- | --- | --- | --- | --- |
| All, equal weights (as Table S23e) | 1,823 | +2.24 [0.15, 4.34] | +0.14 [−0.96, 1.25] | +1.29 [0.41, 2.18] | +0.06 [−1.06, 1.17] | +0.75 [−0.33, 1.82] |
| Weighted by pull requests | 1,823 | +0.24 [−1.23, 1.71] | +0.42 [−0.31, 1.15] | −0.07 [−1.07, 0.93] | −0.41 [−1.22, 0.40] | +0.30 [−0.34, 0.95] |
| Weighted, capped at the 95th percentile | 1,823 | +0.74 [−0.64, 2.11] | +0.11 [−0.70, 0.91] | +0.46 [−0.30, 1.23] | +0.07 [−0.55, 0.69] | +0.10 [−0.51, 0.70] |
| Smallest third (≤ 32) | 617 | +3.41 [−1.45, 8.27] | −0.75 [−3.34, 1.84] | +1.87 [0.11, 3.64] | −0.23 [−2.82, 2.36] | +2.52 [0.45, 4.59] |
| Middle third (33–142) | 599 | +3.85 [0.68, 7.03] | +1.52 [0.21, 2.83] | +2.16 [0.85, 3.47] | −0.19 [−1.54, 1.16] | +0.36 [−1.33, 2.05] |
| Largest third (> 142) | 607 | −0.85 [−3.06, 1.36] | +0.03 [−1.08, 1.14] | −0.78 [−2.91, 1.34] | −0.55 [−1.22, 0.12] | +0.46 [−0.09, 1.00] |
| At most one merger | 590 | +4.33 [0.52, 8.13] | +0.61 [−1.03, 2.25] | +1.85 [0.01, 3.70] | −0.44 [−2.71, 1.82] | +2.31 [0.43, 4.19] |
| At least two mergers | 1,233 | +0.93 [−1.29, 3.15] | −0.13 [−1.55, 1.29] | +0.98 [0.09, 1.87] | −0.32 [−1.26, 0.61] | +0.40 [−0.63, 1.43] |
| At least three mergers | 988 | +2.50 [0.54, 4.45] | +0.74 [−0.43, 1.91] | +1.20 [0.52, 1.88] | −0.07 [−1.01, 0.87] | +0.63 [−0.18, 1.44] |
| Adoption month excluded | 1,655 | +1.88 [−0.41, 4.16] | +0.16 [−1.01, 1.32] | +1.14 [0.18, 2.09] | +0.12 [−1.07, 1.30] | +0.47 [−0.66, 1.60] |

| Specification | Repos | Change | Behavior | Realloc. | Entry | Exit |
|---|---|---|---|---|---|---|
| Placebo: −8..−5 against −4..−1 | 679 | +0.07 [−1.97, 2.10] | −0.32 [−1.32, 0.69] | +0.40 [−0.42, 1.22] | +0.04 [−0.85, 0.94] | −0.06 [−0.97, 0.86] |
| Placebo: −4, −3 against −2, −1 | 1,485 | −0.27 [−1.33, 0.80] | +0.01 [−0.52, 0.55] | −0.02 [−0.46, 0.42] | −0.03 [−0.49, 0.44] | −0.23 [−0.73, 0.27] |
| Fixed window: ≥ 5 agent pull requests | 1,007 | +3.10 [0.74, 5.45] | +0.60 [−0.60, 1.80] | +1.40 [0.36, 2.45] | −0.40 [−1.80, 1.01] | +1.49 [0.23, 2.76] |
| Fixed window: ≥ 10 agent pull requests | 658 | +3.59 [0.70, 6.48] | +0.50 [−0.85, 1.84] | +1.73 [0.53, 2.93] | −0.36 [−1.90, 1.18] | +1.72 [0.21, 3.24] |
| Stage-12 sample, registered date | 1,469 | +2.39 [0.44, 4.33] | −0.09 [−1.14, 0.96] | +1.51 [0.68, 2.35] | +0.77 [−0.23, 1.76] | +0.20 [−0.68, 1.09] |
| Stage-12 sample, second date | 1,438 | +2.37 [0.38, 4.37] | −0.45 [−1.62, 0.72] | +1.62 [0.72, 2.53] | +0.95 [−0.12, 2.01] | +0.25 [−0.67, 1.18] |

Composition is the sum of the last three columns. Before the comparison with controls, the mean changes in adopting and not-yet-treated repositories were +2.36 and +0.12 for the change, +1.37 and +1.23 for behavior, and +0.99 and −1.11 for composition. The top 1% of adopting repositories hold 24% of the pre-adoption pull requests.

*Table S28b. Calendar-window effect (specification C of Table S23) under alternative rules. Percentage points.*

| Rule | Repos | Effect [95% CI] |
|---|---|---|
| As in Table S23 | 1,727 | +2.16 [0.77, 3.56] |
| Fixed window: at least 5 merged agent pull requests | 956 | +3.61 [1.86, 5.37] |
| Fixed window: at least 10 merged agent pull requests | 633 | +4.33 [2.10, 6.56] |
| Adoption dated by the first agent pull request or first trace | 1,727 | +2.46 [1.00, 3.92] |

*Table S28c. Thirteenth stage: AI users minus other authors on untraced pull requests (H38), and traced minus untraced within author (H37). Percentage points. Activity: 1, 2–3, 4–8 or more than 8 sampled pull requests. Registered estimates repeated with this script’s seed.*

| Quantity | Estimate | 95% CI | 90% CI | Cells | Repos |
|---|---|---|---|---|---|
| H38, as registered | +30.13 | [28.03, 32.24] | [28.37, 31.90] | 1,277 | 1,277 |
| H38, within repository and merge role | +5.99 | [4.48, 7.50] | [4.72, 7.26] | 1,144 | 928 |
| H38, within repository, merge role and activity | +1.81 | [0.03, 3.59] | [0.31, 3.30] | 672 | 546 |
| H38, authors with a merge role | +8.83 | [6.40, 11.26] | [6.79, 10.87] | 603 | 603 |
| H38, authors without a merge role | +2.83 | [1.16, 4.50] | [1.43, 4.23] | 541 | 541 |
| Merge role minus none, untraced pull requests | +41.18 | [38.89, 43.48] | [39.26, 43.11] | 1,343 | 1,343 |
| H37, as registered | −0.77 | [−1.58, 0.04] | [−1.45, −0.09] | 3,131 | 1,437 |
| H37, cells in which the outcome varies | −2.64 | [−5.40, 0.13] | [−4.95, −0.32] | 915 | 694 |

In 58.0% of the H37 cells the author never merged alone in the sample, and in 12.8% always. AI users hold a merge role in 50.6% of cases, other authors in 24.8%; authors with a merge role wrote 74.2% of traced and 62.0% of untraced pull requests. Among authors with one sampled pull request, 23.5% are AI users; among those with more than eight, 81.4%.

*Table S28d. Copilot agent pull requests minus human-attributed pull requests, share merged without a second person, April–June 2026. Percentage points. The person of an agent pull request is the account that started the Copilot run; the person of a human-attributed pull request is its author.*

| Comparison | Estimate | 95% CI | 90% CI | Cells | Repos |
|---|---|---|---|---|---|
| Repository × month: all human-attributed | +13.16 | [10.49, 15.83] | [10.91, 15.40] | 944 | 515 |
| Repository × month: untraced only | +16.21 | [13.27, 19.14] | [13.74, 18.67] | 944 | 515 |
| Difference between the two | +3.05 | [1.95, 4.15] | [2.13, 3.97] | 944 | 515 |
| Repository × person: the invoker’s own, all | +1.53 | [−0.45, 3.51] | [−0.13, 3.19] | 582 | 427 |
| Repository × person: the invoker’s own, untraced | +1.08 | [−0.94, 3.10] | [−0.62, 2.77] | 582 | 427 |
| Difference between the two | −0.45 | [−1.14, 0.24] | [−1.03, 0.13] | 582 | 427 |
| Repository × month: authors with a merge role, all | +1.31 | [−0.95, 3.56] | [−0.59, 3.20] | 789 | 446 |

| Comparison | Estimate | 95% CI | 90% CI | Cells | Repos |
| --- | --- | --- | --- | --- | --- |
| Repository × month: authors with a merge role, untraced | +1.62 | [−0.67, 3.91] | [−0.30, 3.54] | 789 | 446 |
| Difference between the two | +0.32 | [−0.38, 1.01] | [−0.27, 0.90] | 789 | 446 |

Tables S28c and S28d compare different sets of repositories in different rows, because a comparison within a role, an activity level or a person is possible only where both sides occur. `S31_same_repos.py` (SHA-256 ec5d2eab…), written after these results were known, repeats the broad comparison in the repositories of each narrower one (Table S28e). The broad gaps are smaller there, 10 to 15 points, but the narrower comparison still removes 60% to 87% of them.

*Table S28e. The broad comparisons repeated in the repositories that carry the narrower ones (S31_same_repos.py, output SAME_REPOS.md). Percentage points, 95% intervals.*

| Repositories of | Repos | Broad gap there | Narrower gap |
| --- | --- | --- | --- |
| H38 within merge role | 928 | +14.94 [13.18, 16.71] | +5.99 [4.48, 7.50] |
| H38 within merge role and activity | 546 | +10.27 [8.40, 12.13] | +1.81 [0.03, 3.59] |
| Agent minus human, same person | 427 | +10.71 [8.15, 13.27] | +1.53 [−0.45, 3.51] |
| Agent minus human, authors with a merge role | 446 | +9.74 [7.18, 12.29] | +1.31 [−0.95, 3.56] |

In the person rows, 416 of the 427 repositories also have a repository-month comparison.

**Machine-written traces only.** No human raters checked the trace rule. `S32_strict_traces.py` (SHA-256 737fd018…, recorded in `HASH_S32.txt` before its single run on 23 December 2026; output `STRICT_TRACES.md`) repeats the stage-12 and stage-13 tests with a strict rule, fixed before any result with it was computed. A pull request is traced only if a commit author or co-author line carries an account or address of an AI tool, or the text carries the literal Claude Code signature or session link. Branch names, tool names without such an address and free phrases do not count. The strict rule keeps 3,640 of the 4,187 traces of stage 12 (86.9%) and 21,017 of the 24,107 of stage 13 (87.2%). In variant A every other pull request is untraced; in variant B those flagged only by the registered rule are left out. This check removes ambiguous traces. It does not measure missed ones.

*Table S28f. Hypotheses of stages 12 and 13 under the registered and the strict trace rule. Percentage points; 999 repository-cluster bootstrap resamples.*

| Quantity | Rule | Estimate | 95% CI | 90% CI | Repos |
| --- | --- | --- | --- | --- | --- |
| Rise in traced share (H35) | Registered | +4.01 | [3.30, 4.73] | [3.41, 4.62] | 1,727 |
| Rise in traced share (H35) | Strict | +3.77 | [3.12, 4.43] | [3.22, 4.32] | 1,727 |
| Rise in untraced share without a second person (H36) | Registered | +1.36 | [−0.20, 2.93] | [0.05, 2.68] | 1,727 |

| Quantity | Rule | Estimate | 95% CI | 90% CI | Repos |
|---|---|---|---|---|---|
| Rise in untraced share without a second person (H36) | Strict, A | +1.46 | [−0.11, 3.02] | [0.14, 2.77] | 1,727 |
| Traced minus untraced, same author (H37) | Registered | −0.77 | [−1.62, 0.08] | [−1.49, −0.05] | 1,437 |
| Traced minus untraced, same author (H37) | Strict, A | −1.28 | [−2.19, −0.36] | [−2.04, −0.51] | 1,369 |
| Traced minus untraced, same author (H37) | Strict, B | −1.28 | [−2.21, −0.35] | [−2.06, −0.50] | 1,350 |
| AI users minus others, untraced (H38) | Registered | +30.13 | [27.91, 32.36] | [28.27, 32.00] | 1,277 |
| AI users minus others, untraced (H38) | Strict, A | +29.69 | [27.42, 31.96] | [27.79, 31.59] | 1,231 |
| AI users minus others, untraced (H38) | Strict, B | +29.43 | [27.15, 31.71] | [27.52, 31.35] | 1,212 |
| Traced share (H39) | Registered | +37.29 | [35.99, 38.59] | [36.20, 38.38] | 1,675 |
| Traced share (H39) | Strict, A | +32.31 | [31.02, 33.61] | [31.23, 33.40] | 1,675 |
| Traced share (H39) | Strict, B | +33.70 | [32.37, 35.03] | [32.58, 34.81] | 1,671 |

All five hypotheses lead to the same conclusions under the strict rule. H37 stays inside the ±5-point margin, and its interval lies below zero, so traced work is, if anything, merged alone slightly less often. H36 is slightly larger, as expected when AI-assisted pull requests without a machine-written marker count as untraced, and its two-sided 95% interval still includes zero.

**Reproduction.** On the same day the registered analysis scripts of stages 11 to 14 (`S5_analyze.py`, `S15_analyze_traces.py`, `S21_analyze_stage13.py`, `S28_analyze_m1.py`) were rerun unchanged on the raw collections; every estimate, interval and p-value of H32 to H42 was identical to the registered run. A rerun of the same code could not reveal the identifier mismatch, which was found later the same day (S30).

## S38. Further robustness of the remaining effect (H32, exploratory)

These analyses were run after the fifteenth stage, on the eleventh-stage registered sample (1,614 repositories) and the share of human-attributed pull requests merged without a second person. They were not registered. The scripts are S44_robustness_H32.py in replication/robustness_S38, which also holds RESULTS_robustness_H32.json, and S43a_parse_shard.py in replication/reanalysis_S36. All standard errors and intervals rest on 999 repository resamples (seed 20270102).

**Event study without AIDev-recorded pull requests (AIDev-filtered class), percentage points.** $e = -4$: +0.31; −3: −0.20; −2: −0.53; 0: +1.97; 1: +0.85; 2: +1.82; 3: +1.62; 4: +2.44; 5: +2.11. The unweighted mean over $e = 0..5$ is +1.80 (SE 0.69).

**Smoothness analysis** [64]. The slope of the trend is unrestricted, and it may change by at most $M$ points between consecutive months ($\Delta SD(M)$). We report the shortest fixed-length confidence intervals among estimators that are affine in the event-study coefficients, for the unweighted mean over $e = 0..5$. With $M = 0$, a trend that continues in a straight line, the estimate is +2.17 points, interval [0.08, 4.27]. With $M = 0.01$, 0.02, 0.03, 0.05, 0.1 and 0.2 points the intervals are [0.06, 4.28], [0.00, 4.31], [−0.08, 4.36], [−0.32, 4.50], [−1.04, 4.98] and [−2.48, 5.97]; zero enters just above $M = 0.02$. A second implementation (the Python package diff-diff, version 4.2.1) gives the same intervals. The second differences observed before adoption, which include sampling error, are 0.18 and 0.86 points.

**Slope of the last two months**. A harsher check extends only the slope between $e = -2$ and $e = -1$ over the post-adoption months: the estimate is −0.04 points (SE 2.10), interval [−4.15, 4.07]. It ignores the earlier months and rests on two noisy estimates, so it does not rule out an effect; it shows that the data cannot exclude a rising trend that would explain it: the estimate rises from −0.53 at $e = -2$ to 0 at the base month. The registered linear fit over four pre-adoption months gave +2.18.

**Imputation estimator** [9]. Repository and month effects are fitted on repository-months before adoption (and on never-treated or not-yet-treated repositories); the effect is the weighted mean of observed minus imputed outcomes over $e = 0..5$.

*Table S38a. Imputation estimates of the effect of adoption on the share merged without a second person, in percentage points, by human class (exploratory).*

| Human class | Effect | 95% interval | Treated repository-months |
| --- | --- | --- | --- |
| Bot-filtered class | +2.77 | [1.46, 4.11] | 7,146 |
| AIDev-filtered class | +1.40 | [0.11, 2.79] | 7,011 |
| Difference (attribution error) | +1.36 | [1.08, 1.67] | |

By event time, the AIDev-filtered class: +1.79, +0.63, +1.49, +1.29, +1.66, +1.63 for $e = 0..5$.

**Longer period and both samples**. S45_long_pre_period.py applies the rule and estimator of the eleventh stage to the samples of the eleventh and fifteenth stages (1,614 and 1,066 repositories), with controls from the same sample, and weights each cohort-month effect by its number of treated repositories. It uses four or eight months before adoption; the earlier months come from the later cohorts (708 treated repositories at $e = -8$, against 2,355 at $e = 0$). The specification was fixed for the AIDev-filtered class before its results were seen, but after all results above were known; the bot-filtered class, on the same repositories, was added afterwards with nothing else changed. None of this was registered. We ran it to see whether more data make the remaining effect more certain. They do not (Table S38b). With both samples and eight months, the AIDev-filtered estimates before adoption are −1.06, −0.65, +0.28, −0.09, +0.47, +0.06, −0.32 for $e = -8$ to $-2$ (Wald $W = 3.76$, 7 df, $p = 0.81$). The interval that allows a linear trend includes zero in the AIDev-filtered class and excludes it in the bot-filtered class, where it still excludes zero with $M = 0.05$ ([0.61, 4.63]) and no longer with $M = 0.1$ ([−0.06, 5.36]). The mean difference between the classes is +1.28 ([0.98, 1.57]) in the eleventh stage, +1.07 ([0.66, 1.49]) in the fifteenth and +1.19 ([0.95, 1.43]) in both. A second formulation of the interval, solved with another optimizer, gives the same values.

*Table S38b. Effect of adoption on the share merged without a second person with a longer period before adoption and both samples, in percentage points (exploratory). Mean: unweighted over e = 0..5, parallel trends taken as given. Linear trend allowed: fixed-length 95% interval of [64] with M = 0. 999 repository resamples per sample.*

| Samples and months before adoption | Human class | Mean [95% CI] | Linear trend allowed [95% CI] |
|---|---|---|---|
| Stage 11, 4 months | Bot-filtered | +3.08 [+1.69, +4.47] | +3.45 [+1.31, +5.58] |
| Stage 11, 4 months | AIDev-filtered | +1.80 [+0.44, +3.17] | +2.17 [+0.08, +4.27] |
| Stage 11, 8 months | Bot-filtered | +3.08 [+1.69, +4.47] | +2.97 [+1.24, +4.71] |
| Stage 11, 8 months | AIDev-filtered | +1.80 [+0.44, +3.17] | +1.71 [+0.01, +3.42] |
| Stage 15, 4 months | Bot-filtered | +1.26 [−0.97, +3.49] | +2.22 [−1.14, +5.59] |
| Stage 15, 4 months | AIDev-filtered | +0.18 [−2.03, +2.40] | +1.15 [−2.21, +4.51] |
| Stage 15, 8 months | Bot-filtered | +1.26 [−0.97, +3.49] | +1.46 [−1.09, +4.02] |
| Stage 15, 8 months | AIDev-filtered | +0.18 [−2.03, +2.40] | +0.40 [−2.15, +2.95] |
| Both, 4 months | Bot-filtered | +2.46 [+1.26, +3.66] | +2.95 [+1.13, +4.78] |
| Both, 4 months | AIDev-filtered | +1.27 [+0.09, +2.45] | +1.76 [−0.03, +3.56] |
| Both, 8 months | Bot-filtered | +2.46 [+1.26, +3.66] | +2.38 [+0.95, +3.82] |
| Both, 8 months | AIDev-filtered | +1.27 [+0.09, +2.45] | +1.21 [−0.20, +2.62] |

The trend before adoption in the twelfth stage. H36 found a rise of 1.4 points among untraced pull requests. We applied the event study and the smoothness analysis to it as well (S47_trace_study_trend.py). The estimates at $e = −3$ and $−2$ are about as large as the effect, with intervals that include zero (joint Wald test of the three pre-adoption estimates, $p = 0.08$). With the month before adoption as base, the mean over six months has an interval that just includes zero; once a linear earlier trend is allowed, it is wide. An earlier trend can thus neither be established nor excluded, and we read H36 as weak evidence at most (Table S38c).

*Table S38c. H36 and the trend before adoption (exploratory). Untraced human-attributed pull requests of the calendar-window sample, base month $e = -1$, at least two sampled pull requests per repository-month, 1,727 repositories; fixed-length intervals of [64]; 999 repository resamples.*

| Quantity (untraced pull requests, share merged without a second person) | Estimate, pp | 95% interval |
| --- | --- | --- |
| Event time e = −4 | +0.26 | [−1.42, 1.93] |
| Event time e = −3 | −1.43 | [−3.08, 0.22] |
| Event time e = −2 | −1.31 | [−2.92, 0.30] |
| Mean over e = 0, …, 5, base month e = −1 | +1.64 | [−0.13, 3.40] |
| Same, slope may change by M = 0 points a month | +2.08 | [−0.82, 4.97] |
| Same, slope may change by M = 0.05 points a month | +1.94 | [−1.21, 5.10] |
| Same, slope may change by M = 0.2 points a month | +1.26 | [−3.71, 6.23] |
| Same, slope between e = −2 and −1 extended | −2.95 | [−9.19, 3.29] |

Checks after a critical reading of the draft (exploratory; S55_reading_checks.py). A new instance of a language model that had not seen the work read the complete draft as a reviewer. The following checks answer points that it raised. They use the calendar-window samples of the adoption study (1,727 repositories) and the replication study (1,106), 999 resamples. That reading had already computed the trend in volume and the resampling by owner; the results of the other checks were not known when their script was written.

Volume before adoption. The number of human-attributed pull requests was already growing in the months before adoption (Table S38d). A joint Wald test of the three earlier months gives $W = 9.58$ (3 df, $p = 0.02$) in the adoption study and $W = 6.38$ ($p = 0.09$) in the replication study. In the registered sample, which requires activity in the month before adoption, volume is lower on both sides of that month, and the average over $e = 0..5$ is −0.44 log points ([−0.51, −0.37]) with the AIDev-filtered class and −0.33 ([−0.40, −0.26]) with the bot-filtered class. The volume estimates of this article are therefore not effects of adoption. The two classes are identical before adoption, so their difference does not depend on this trend.

*Table S38d. Monthly number of human-attributed pull requests around adoption (exploratory). log(1 + count), Callaway–Sant’Anna estimates relative to month $e = -1$, not-yet-treated controls, calendar-window samples; 95% intervals from 999 repository resamples.*

| Month e | Adoption study, bot-filtered | Adoption study, AIDev-filtered | Replication study, bot-filtered | Replication study, AIDev-filtered |
| --- | --- | --- | --- | --- |
| −4 | −0.093 [−0.154, −0.031] | −0.093 [−0.154, −0.031] | −0.092 [−0.177, −0.007] | −0.092 [−0.177, −0.007] |
| −3 | −0.075 [−0.133, −0.017] | −0.075 [−0.133, −0.017] | −0.090 [−0.165, −0.014] | −0.090 [−0.165, −0.014] |
| −2 | −0.049 [−0.097, −0.001] | −0.049 [−0.097, −0.001] | −0.059 [−0.122, 0.005] | −0.059 [−0.122, 0.005] |

| Month e | Adoption study, bot-filtered | Adoption study, AIDev-filtered | Replication study, bot-filtered | Replication study, AIDev-filtered |
| --- | --- | --- | --- | --- |
| 0 | +0.430 [0.372, 0.487] | +0.266 [0.214, 0.319] | +0.671 [0.589, 0.753] | +0.394 [0.321, 0.468] |
| 1 | +0.292 [0.232, 0.353] | +0.156 [0.098, 0.214] | +0.444 [0.357, 0.531] | +0.182 [0.101, 0.263] |
| 2 | +0.217 [0.149, 0.284] | +0.122 [0.056, 0.188] | +0.248 [0.151, 0.346] | +0.052 [−0.043, 0.147] |
| 3 | +0.190 [0.112, 0.267] | +0.096 [0.019, 0.173] | +0.126 [0.020, 0.233] | −0.050 [−0.156, 0.055] |
| 4 | +0.147 [0.059, 0.235] | +0.056 [−0.031, 0.143] | +0.103 [−0.020, 0.227] | −0.077 [−0.198, 0.043] |
| 5 | +0.156 [0.049, 0.263] | +0.050 [−0.056, 0.156] | +0.068 [−0.074, 0.211] | −0.129 [−0.271, 0.013] |

Intensity of use, owners and early traces (Table S38e). Thirds are formed by the number of merged agent pull requests in AIDev, which is known only after adoption: up to 16, 17 to 37 and more in the adoption study, up to 15, 16 to 28 and more in the replication study. Adopting repositories of one third are compared with all repositories not yet treated. The error grows with use. The intervals change little if owners are resampled instead of repositories (1,314 and 947 owners). In the adoption study, 272 repositories carry a trace, in the up to four sampled pull requests a month, before their recorded adoption.

*Table S38e. The remaining effect and the attribution error under further checks, share merged without a second person, in percentage points (exploratory). – = not computed, because the replication study has no trace data.*

| Check | Adoption study: AIDev-filtered | Adoption study: error | Replication study: AIDev-filtered | Replication study: error |
| --- | --- | --- | --- | --- |
| As in Table 4, rows 4 and 6 | +2.16 [0.75, 3.58] | +1.66 [1.35, 1.97] | +1.48 [−0.74, 3.71] | +1.47 [0.93, 2.01] |
| Same, owners resampled | +2.16 [0.79, 3.54] | +1.66 [1.28, 2.04] | +1.48 [−0.75, 3.72] | +1.47 [0.87, 2.07] |
| Lowest third by merged agent pull requests | +1.37 [−0.46, 3.20] | +1.16 [0.73, 1.59] | +1.00 [−2.08, 4.08] | +0.17 [−0.33, 0.66] |
| Middle third | +2.30 [0.37, 4.22] | +1.56 [1.03, 2.08] | +1.87 [−1.11, 4.85] | +0.89 [0.21, 1.57] |
| Highest third | +2.65 [0.93, 4.36] | +2.13 [1.51, 2.75] | +1.58 [−1.06, 4.21] | +2.92 [1.73, 4.10] |
| Controls dropped from their first trace on | +2.34 [0.86, 3.82] | +1.66 [1.35, 1.98] | – | – |
| Repositories with an earlier trace left out | +2.60 [1.08, 4.13] | +1.72 [1.37, 2.08] | – | – |
| Adoption dated by the first trace where earlier | +2.46 [0.98, 3.95] | +1.59 [1.28, 1.91] | – | – |

Replacement and wrong labels (Tables S38f and S38g). If agents took over changes that people would have written and merged in the same way, these changes belong to human work, and part of the recorded pull requests should be counted back in. Table S38f counts back a fixed share in every repository-month; the bot-filtered and AIDev-filtered estimates are its two ends. The same calculation shows what follows if some recorded pull requests were not agent work: in an audit of 325 merged agent pull requests of AIDev by people, 20 (6.2%) were human and 16 (4.9%) unclear [62]. In the other direction, an audit of 200 pull requests that AIDev labels as human found undetected agent work in 5.5% ([2.8, 8.9]; [61]). If a share $u$ of our human class after adoption were such work, with the gap $g$ that we observe, the effect would fall by $g \cdot u/(1 - u)$. With $u = 5.5\%$ and $g = 8.6$ points (mean over project-months) or 15.9 (weighted by $k$), the remaining effect would be +1.66 or +1.24 instead of +2.16; in the replication study ($g = 6.7$ or 9.9), +1.09 or +0.90 instead of +1.48. The audited sample differs from ours in projects and period, so these are orders of magnitude.

*Table S38f. Effect of adoption on the share merged without a second person if a share of the recorded agent pull requests is counted as human work, in percentage points (exploratory).*

| Share of the recorded agent pull requests counted as human work | Adoption study | Replication study |
| --- | --- | --- |
| None (AIDev-filtered class) | +2.16 [0.75, 3.58] | +1.48 [−0.74, 3.71] |
| 6.2% (labeled human in the audit of [62]) | +2.35 [0.93, 3.77] | +1.76 [−0.47, 4.00] |
| 11.1% (human or unclear in that audit) | +2.46 [1.04, 3.88] | +1.86 [−0.38, 4.10] |
| 25% | +2.83 [1.40, 4.25] | +2.18 [−0.06, 4.42] |
| 50% | +3.27 [1.83, 4.71] | +2.53 [0.28, 4.78] |
| 75% | +3.57 [2.12, 5.01] | +2.76 [0.51, 5.02] |
| All (bot-filtered class) | +3.82 [2.37, 5.28] | +2.95 [0.70, 5.21] |

Table S38g compares incumbent authors, who had merged at least one pull request in the four months before adoption, within repositories: those with recorded agent pull requests in months 0 to 5 and the others who merged something in these months. If agents had taken over the small changes that people used to merge themselves, the own pull requests of the first group, and the share of these merged without a second person, should fall. Both rise. The groups are defined by activity after adoption, so the comparison is descriptive.

*Table S38g. Own pull requests of incumbent authors, excluding those that AIDev records, months 0 to 5 against the four months before adoption (exploratory). Means over repositories with both groups; log = log(1 + monthly count).*

| Change after adoption | With recorded agent pull requests | Other active incumbents | Difference |
| --- | --- | --- | --- |
| Adoption study (782 repositories) | | | |
| Own pull requests a month (log) | +0.150 [0.099, 0.201] | −0.011 [−0.041, 0.019] | +0.160 [0.107, 0.214] |
| – merged without a second person (log) | +0.149 [0.106, 0.192] | +0.021 [0.003, 0.039] | +0.128 [0.083, 0.173] |
| – merged with a second person (log) | +0.057 [0.015, 0.099] | −0.017 [−0.045, 0.011] | +0.074 [0.030, 0.118] |

| Change after adoption | With recorded agent pull requests | Other active incumbents | Difference |
| --- | --- | --- | --- |
| Share merged without a second person (pp) | +2.86 [1.57, 4.15] | +0.32 [−0.60, 1.23] | +2.54 [1.06, 4.03] |
| Replication study (373 repositories) | | | |
| Own pull requests a month (log) | +0.130 [0.056, 0.204] | +0.007 [−0.046, 0.060] | +0.123 [0.043, 0.203] |
| − merged without a second person (log) | +0.135 [0.072, 0.198] | +0.022 [−0.007, 0.051] | +0.113 [0.045, 0.181] |
| − merged with a second person (log) | −0.004 [−0.064, 0.056] | −0.004 [−0.054, 0.047] | −0.000 [−0.068, 0.068] |
| Share merged without a second person (pp) | +3.11 [0.91, 5.32] | −0.03 [−1.78, 1.71] | +3.15 [0.47, 5.82] |

Spread, weights and contributing repositories (Table S38h). The error of a project is the average, over months 0 to 5 with at least three pull requests in both classes, of the difference between its share with and without the recorded agent pull requests. The weighted estimates weight each repository by its human-attributed pull requests of the month without recorded agent work, with the same weights for both classes. Table S30a weights each class by its own pull requests. The controls behind the estimates number between 30 and 1,222 repositories, depending on cohort and month.

*Table S38h. Spread of the attribution error over repositories, estimates weighted by pull requests, and adopting repositories behind the estimates, calendar-window samples (exploratory). pp = percentage points.*

| Quantity | Adoption study | Replication study |
| --- | --- | --- |
| Repositories with an error value | 1,677 | 1,031 |
| − error is zero | 45% | 56% |
| − error is negative | 22% | 16% |
| Share of the absolute error held by the 5% of repositories with the largest errors | 56% | 53% |
| Plain average over project-months, no control group (pp) | +1.25 | +1.31 |
| Weighted by human pull requests: bot-filtered class (pp) | +1.14 [−0.14, 2.43] | +2.21 [−0.25, 4.68] |
| Weighted by human pull requests: AIDev-filtered class (pp) | +0.85 [−0.42, 2.12] | +1.63 [−0.83, 4.09] |
| Weighted by human pull requests: error (pp) | +0.29 [0.20, 0.38] | +0.58 [0.36, 0.81] |
| Adopting repositories that contribute, bot-filtered class | 1,593 | 921 |
| − per month, $e = 0$ to $e = 5$ | 1,502 to 962 | 822 to 407 |
| Adopting repositories that contribute, AIDev-filtered class | 1,571 | 882 |
| − per month, $e = 0$ to $e = 5$ | 1,453 to 938 | 766 to 375 |

Table S38i gives the monthly estimates of the registered sample, which Figure 1a of the article shows for the calendar-window sample.

*Table S38i. Effect of adoption on the share merged without a second person by month in the registered sample (1,614 repositories), relative to month e = −1, in percentage points. The bot-filtered estimates are exploratory.*

| Month e | Bot-filtered class | AIDev-filtered class |
| --- | --- | --- |
| −4 | +0.31 [−0.89, 1.51] | +0.31 [−0.89, 1.51] |
| −3 | −0.20 [−1.30, 0.90] | −0.20 [−1.30, 0.90] |
| −2 | −0.53 [−1.61, 0.55] | −0.53 [−1.61, 0.55] |
| 0 | +3.66 [2.46, 4.86] | +1.97 [0.83, 3.11] |
| 1 | +2.53 [1.08, 3.98] | +0.85 [−0.60, 2.30] |
| 2 | +3.22 [1.65, 4.79] | +1.82 [0.31, 3.33] |
| 3 | +3.04 [1.22, 4.86] | +1.62 [−0.12, 3.36] |
| 4 | +3.51 [1.28, 5.74] | +2.44 [0.24, 4.64] |
| 5 | +2.53 [−0.12, 5.18] | +2.11 [−0.50, 4.72] |

# PART D. MEASURES AND FORMAL MODEL

## S40. The FOUR-EYES measures and the decomposition

We call the framework FOUR-EYES after the four-eyes principle that code review institutionalizes [6]. It has verification measures (S40.1), one of which is the outcome of the article, and a decomposition that explains a change in them (S40.3). A four-step diagnostic built on them, which no project has yet used, is described in S37. The framework is a companion to delivery metrics such as DORA’s, not a replacement for them; we do not compute DORA’s own metrics.

### *S40.1 Verification measures*

Fix a repository and an observation period. Every measure below is computed over merged pull requests, which article Section 4 classifies as agent, bot or human work. Where production deployments are not observable, as in most open-source projects, merging into the default branch is the deployment event.

For a merged agent pull request c, let the *invoker* be the account that started the agent run (S21). We record four indicators: $\mathrm{NV}_c = 1$ when c received no review by a user account and no comment by a non-bot account (no visible human verification); $\mathrm{NO}_c = 1$ when no account other than the invoker reviewed or commented on it; $\mathrm{SM}_c = 1$ when the invoker merged it (self-merge); and $\mathrm{NS}_c = 1$ when it was self-merged or merged by a bot and $\mathrm{NO}_c = 1$ (no second person). Their means over merged agent pull requests are the *verification shares*. Decision latency is the time from ready-for-review to the merge or close decision, modeled as log(1 + hours). Review done outside GitHub is invisible, so all four shares can overstate unverified merges. A review that an agent posts from a person’s account counts as that person’s, so they can also understate them (article Section 8).

For a human-attributed pull request, the author takes the place of the invoker: NS = 1 when it was merged by its author or a bot, no other user reviewed it and no other non-bot account commented on it. The article calls such a pull request merged without a second person.

**What the measures target.** The invoker specified the task and decides whether to accept the agent’s output, but did not write the code. NV counts the invoker’s own review as verification; NO, SM and NS measure whether anyone else took part. We treat this second-person verification as the target for agent work, because the benefits of code review come from a reader other than the change’s originator [6], and because the invoker and the agent share the same, possibly mistaken, reading of the task. NS records whether a second person signed off on GitHub, not whether the change was understood, and review done locally or in pair programming leaves no trace. We therefore read it as a measure of the four-eyes control, not of code quality.

### *S40.2 Two ways verification can thin*

When agent output rises, a team’s verification can thin in two ways. Under individual shedding, people who face more agent output verify each change less, so more changes are merged with little or no review [40, 47]. Under composition, nobody changes behavior: people differ in how much they verify, and agent volume need not be spread evenly across them. A formal model is in S20. Its predictions of a velocity illusion, delivery metrics that improve while verification thins, found no support in the pilot and the first stage (S35), so the article uses only the distinction below.

**Remark 1** (Individual and aggregate shedding). *Index the people who decide on agent changes by* $j$*, with share* $w_j(\lambda)$ *of agent changes and probability* $u_j(\lambda)$ *of merging a change without verification at total load* $\lambda$*. The aggregate unverified share is* $U(\lambda)=\sum_j w_j(\lambda)u_j(\lambda)$*, and*

$$U'(\lambda)=\sum_j w_j(\lambda)u_j'(\lambda)+\sum_j u_j(\lambda)w_j'(\lambda). \tag{S1}$$

*The first sum is individual shedding and the second composition. Aggregate verification can thin with volume (*$U' > 0$*) when additional volume comes disproportionately from people with high* $u_j$ *and this composition term outweighs the first, even if every individual queues (*$u_j' \le 0$*).*

This is the ecological-inference problem [68, 74]: repository-level associations estimate $U'$ and cannot separate the two terms. All changes that a team integrates share its attention, so adoption can thin verification of human changes as well: maintainers may review each other’s work less (shedding), or pull requests that need another person’s review may be merged less often (composition). The adoption study estimates the sum, and the decomposition below separates the two.

### *S40.3 Behavior–composition decomposition*

A project’s unverified share can rise for two different reasons. Either the same authors’ work receives less second-person review, or more of the merged work comes from authors whose work is reviewed less. The verification shares alone cannot tell these apart, and neither can classical delivery metrics. We split the change exactly.

Fix a repository and two periods, 0 and 1. Let $w_{a,t}$ be author $a$'s share of the repository's merged pull requests in period $t$, and let $s_{a,t}$ be the share of $a$'s pull requests merged without a second person. The unverified share is then $S_t = \sum_{a} w_{a,t} s_{a,t}$. Let $C$ be the authors present in both periods, $N$ the entrants and $X$ the leavers. Bars denote period midpoints, for example $\overline{w}_a = \left(w_{a,0} + w_{a,1}\right)/2$ and $\overline{S} = \left(S_0 + S_1\right)/2$. Then

$$\Delta S = \sum_{a \in C} \overline{w}_a \Delta s_a + \sum_{a \in C} \Delta w_a \left(\overline{s}_a - \overline{S}\right) + \sum_{a \in N} w_{a,1} \left(s_{a,1} - \overline{S}\right) - \sum_{a \in X} w_{a,0} \left(s_{a,0} - \overline{S}\right). \quad \text{(S2)}$$

The four terms are, in order, *behavior*, *reallocation*, *entry* and *exit*. An author's unverified share $s_a$ depends both on whether the author merges their own pull requests and on whether others review them. Behavior therefore captures the review that the same authors' work receives, whether by the author or by others. In the notation of Remark 1, $s_a$ is $u_j$ and $w_a$ is $w_j$. The identity is exact and has no interaction term. It is the midpoint decomposition used for aggregate productivity [29], applied to verification, and the exact, discrete counterpart of Remark 1.

Behavior is zero when every continuing author keeps their own share. Composition, the sum of reallocation, entry and exit, is zero when nobody's weight changes.

The two parts call for different remedies. A behavior component points to review discipline. A composition component points to who writes and who merges, which review training cannot change but a merge rule might. To estimate an effect rather than describe a change, we compute the decomposition per repository and compare adopting repositories with repositories not yet treated over the same calendar months (article Section 6.6, Table S23e).

The behavior–composition decomposition is the part of FOUR-EYES that the main result needed. It shows how a project's unverified share can rise while, on average, no change is detected in the review that continuing authors' work receives. A per-person audit would then report little, while the share of the project's pull requests entering without a second reader grows. Projects differ, so each should read its own components and their intervals, not the average. We expect the decomposition to be useful beyond agents: any change that alters who writes code can be read with it.

## S12. Survival-based measures

These measures served as checks in the earlier stages (S40). Table S12a relates each to its classical DORA counterpart, and the subsections give the formal definitions.

*Table S12a. Classical DORA metrics and their FOUR-EYES counterparts. Each reduces to its classical counterpart in the coupled regime. Time to restore is not recalibrated here.*

| Classical | Hidden assumption | Failure mode with agents | FOUR-EYES | Observable proxy |
| --- | --- | --- | --- | --- |
| Deployment frequency | Each deployment reflects verified, understood work | Volume rises while survival falls (Prop. 2) | EMR, EDR | Reverts, rollbacks, line-level rewrite share |
| Lead time | Writing and reviewing proceed at comparable human speed | Synthesis is fast; review either queues (Prop. 3) or thins (A1) | HBR, decision latency, verification shares | Agent session events, reviews, comments, merger identity |
| Change failure rate | Passing checks are independent evidence of correctness | Agent writes code and tests (Remark 4) | SRRR, $\Delta_{SC}$ | Fix-linked human edits of introduced lines; test files in the change |

### *Notation*

Fix a repository and an observation period $[t_0, t_1]$ of length $|T|$. Let $C$ be the set of changes landed on the default branch in that period. Each change $c$ has a landing time $t_c$, an author class $a(c) \in \{H, A\}$ assigned by the procedure in article Section 4, and a verification outcome $V_c \in \{0, 1\}$, equal to 1 when required automated checks passed. Let $C_A = \{c \in C : a(c) = A\}$. Where production deployments are not observable, as in most open-source projects, landing on the default branch is the deployment event (S40.1). Each metric uses a follow-up window $\tau$; proportions are computed over changes landed at least $\tau$ before the end of the data.

### *Effective Merge Rate and Effective Deployment Rate*

A change *survives* if within $\tau_1$ it is not reverted, not part of a rolled-back deployment, and less than a share $\theta$ of the lines it introduced has been rewritten. With $w_c(\tau_1)$ the rewritten share,

$$S_c(\tau_1) = 1[\neg revert_c(\tau_1)] \cdot 1[\neg rollback_c(\tau_1)] \cdot 1[w_c(\tau_1) < \theta],$$

$$EMR = \frac{1}{|C_A|} \sum_{c \in C_A} S_c(\tau_1), EDR = \frac{|C_A|}{|T|} \cdot EMR.$$

EDR estimates the effective throughput $E$ of the formal model (S20), and its log ratio to $DF_A = |C_A| / |T|$ estimates $\Delta$. Defaults are $\tau_1 = 14$ days and $\theta = 0.5$. When every change survives, $EDR = DF_A$.

### *Human-in-the-Loop Bottleneck Ratio*

For each agent change, let $s_c$ be its synthesis time (agent work until the change is ready for review) and $h_c$ the human time (everything else until the merge decision). Then

$$HBR_c = \frac{h_c}{h_c + s_c} \in [0,1], HBR = median_{c \in C_A} HBR_c.$$

HBR is the human share of agent lead time. The bounded form stays defined as $s_c \to 0$, unlike $h_c / s_c$. Values near 1 mean that the human part of the process, not generation, sets the pace. Because $h_c$ is wall-clock time, it includes waiting as well as review effort, so HBR locates where lead time goes but does not measure how much attention a change receives; the verification shares and decision latency complement it.

### *Silent Regression and Rework Rate*

Let $R_c(\tau_2) = 1$ if within $\tau_2$ a human-authored fix modifies lines that c introduced, or c is reverted. Then

$$SRRR = Pr\left[R_c(\tau_2) = 1 \mid V_c = 1, a(c) = A\right],$$

stratified by *test provenance* $\pi_c \in \{\text{self}, \text{human}, \text{none}\}$: $\pi_c = \text{self}$ when the change adds or modifies tests (it brings its own tests), $\pi_c = \text{human}$ when it relies only on pre-existing tests, and *none* when the repository has none. The self-certification gap is $\Delta_{SC} = SRRR_{\text{self}} - SRRR_{\text{human}}$. This conditioning is what separates SRRR from DORA’s rework rate [16]. Default $\tau_2 = 30$ days. Where CI results are not observable, as in our data, $V_c$ cannot be conditioned on and SRRR is estimated as rework among merged changes.

**Time to restore.** DORA’s fourth dimension would need a counterpart that separates incidents an agent resolves from incidents it correctly escalates. Public repositories do not record incidents with escalation context, so we leave this dimension to future work.

## S20. Formal model

The article states the model conceptually (S40.2). This section gives the formal setup, propositions and proofs.

### *S20.1 Setup*

Consider a team over a stationary period. Changes arrive for integration at rate $\lambda$. Fully verifying one change takes v person-hours of human attention; the team can spend $B_v$ person-hours per unit time on verification, so its full-depth verification capacity is $\mu_v = B_v / v$ and its utilization is $\rho = \lambda / \mu_v$.

Generating a change costs $\kappa$ g person-hours of human attention, where g is what a fully human author would need. The *coupling coefficient* $\kappa \in [0,1]$ is the share of generation that remains paced by human attention: writing code, and also deciding what to build, invoking the agent, steering it and accepting its output. For a human-written change $\kappa = 1$; for an agent run that a person starts, steers and merges, $κ$ is smaller but bounded away from zero; $κ$ approaches zero only when agent runs no longer wait for a person. For a team whose changes have agent share $s$ and whose agent changes have coupling $κ_A$, the team-level coefficient is the mix $κ = (1 - s) + s κ_A$, so $1 - κ = s(1 - κ_A) \le s$: agent share bounds decoupling, and how agents are invoked ($κ_A$) determines how much of that bound is reached.

Let $d \in (0,1]$ be the *verification depth*, the fraction of full-depth verification actually performed. A change is correct—it persists without revert, rollback or substantial rework—with probability $q(d)$, increasing, with $q(1) = q^*$. Classical deployment frequency observes $DF = λ$; the *effective throughput* is $E = λ q(d)$.

**Assumption A1 (depth shedding).** When arrivals exceed capacity, reviewers keep queues bounded by reducing depth:

$$d = min(1, μ_v / λ).$$

### *S20.2 Propositions*

**Proposition 1** (Coupled regime). *If generation and verification draw on one human budget* $B = B_v$*, so that* $λ(κ g + v) \le B$*, then* $ρ \le v / (κ g + v) < 1$ *for* $κ > 0$*. Depth is never shed,* $d = 1$*, and* $E = q^* \cdot DF$*: deployment frequency is proportional to effective throughput.*

*Proof.* $ρ = λ v / B \le v/(κ g + v)$ by the budget constraint; $ρ < 1$ gives $d = 1$ under A1. ⬜

**Proposition 2** (Decoupled regime: the velocity illusion). *If arrivals are not limited by the human budget and* $λ > μ_v$*, then under A1*

$$\frac{d E}{d λ} = q(d)[1 - ε(d)], ε(d) = \frac{d q'(d)}{q(d)},$$

*so DF always rises with* $λ$ *while E falls whenever correctness is elastic in review depth (*$ε > 1$*). In all cases the divergence*

$$Δ(λ) = \log DF - \log E = -\log q(μ_v / λ)$$

*increases in* $λ$ *beyond* $μ_v$ *and decreases in* $μ_v$ *(Figure S4).*

*Proof.* With $d = μ_v / λ$, $E = λ q(μ_v / λ)$; differentiate and use $\partial d / \partial λ = -d / λ$. $Δ$ is increasing in $λ$ because $q$ is increasing and $d$ decreasing in $λ$. ⬜

**Proposition 3** (Queues saturate before failures appear). *For* $ρ < 1$*,* $d = 1$ *and* $q$ *is unchanged, so failure-based metrics do not move; yet under an M/M/1 approximation [40] the expected wait* $W_q = ρ / [μ_v (1 - ρ)]$ *grows without bound as* $ρ \longrightarrow 1$*. The human share of lead time therefore rises before change-failure measures move.*

**Remark 4** (Self-certification). *Let a change be faulty with prior probability* $f$*, and let tests detect a fault with sensitivity* $σ$ *and never reject a correct change. The probability that a passing change is faulty is*

$$r(\sigma) = \frac{f(1-\sigma)}{f(1-\sigma)+(1-f)},$$

*decreasing in σ. If an agent writes a change and its tests from the same, possibly mistaken, reading of the requirement, their errors are positively correlated, $\sigma_{\text{self}} < \sigma_{\text{ind}}$, and $r_{\text{self}} > r_{\text{ind}}$. This is Bayes’ rule applied to correlated test errors; we state it because it motivates stratifying rework by test provenance (S12).*

### *S20.3 Scope*

The model does not claim that agents produce worse code: Propositions 2 and 3 follow from capacity alone even if $q^*$ is unchanged, and the predictions depend only on monotonicity of q and the sign of $1 - \varepsilon$. Nor does it claim that decoupling has occurred. Proposition 1 predicts no divergence where generation stays human-paced, and Proposition 2 and Remark 4 apply only where ρ is high. The model gives directions, not magnitudes. Each prediction becomes testable once ρ, survival, latency and test provenance are observable, which S40 and article Section 4 provide.

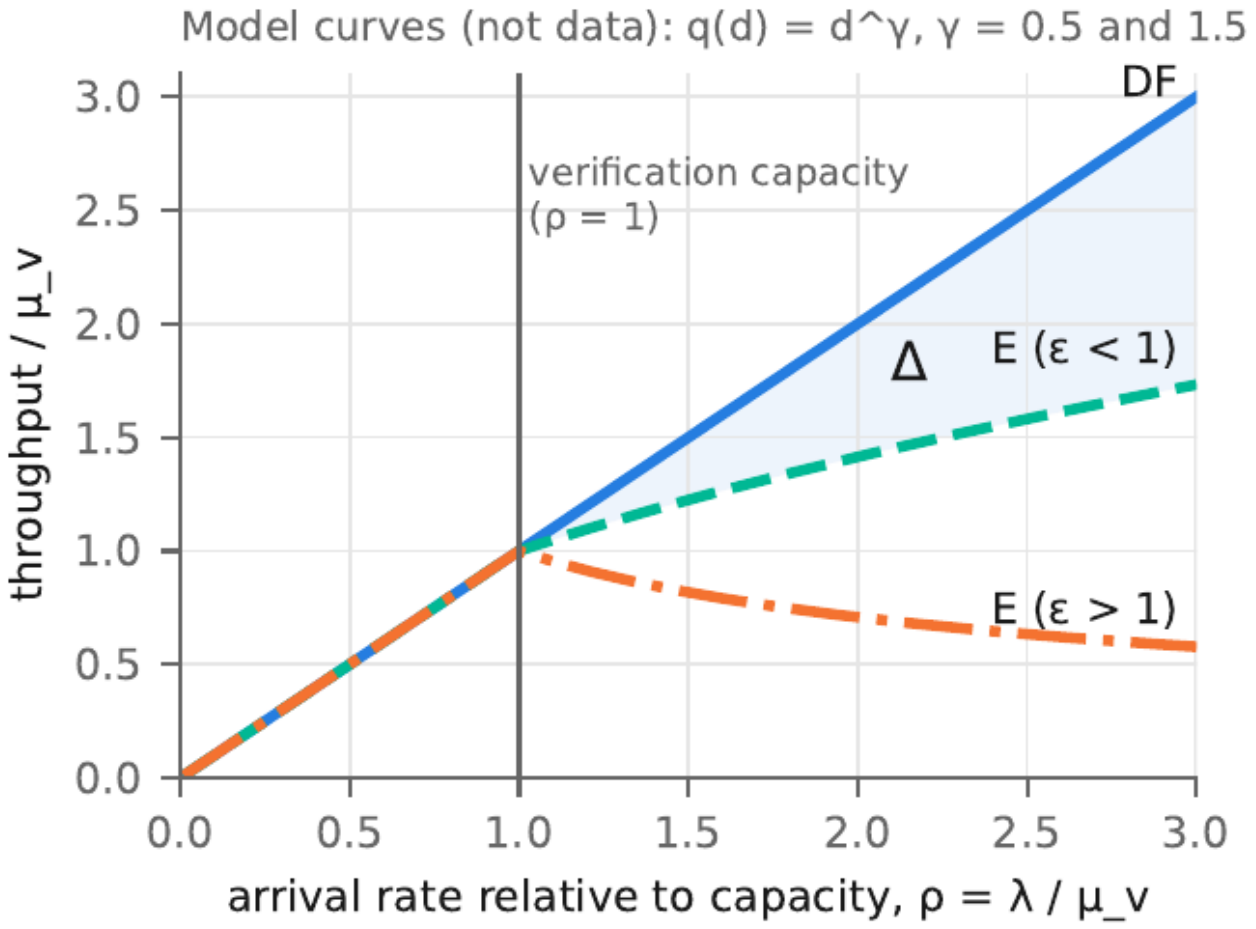

Figure S4. Model curves (illustrative, not data). Deployment frequency (DF) and effective throughput E as arrivals exceed verification capacity ($\rho > 1$), for correctness $q(d) = d^{\gamma}$ that is inelastic ($\gamma = 0.5$) or elastic ($\gamma = 1.5$) in review depth. The shaded gap is the divergence Δ.

## S37. The FOUR-EYES diagnostic and effects by account type and author class

### *S37.1 From measures to diagnosis*

FOUR-EYES combines the measures into a four-step diagnostic that a project can run on its own pull requests.

1. **Measure:** the verification shares NV and NS (S40.1).
2. **Attribute:** the share of merged work that is AI-assisted, including work that no agent attribution records. The trace rule flags pull requests whose branch, description, co-author trailers or commit authors name an AI tool (article Section 5.6).

3. **Decompose:** split the change in the unverified share between two periods into behavior, reallocation, and replacement, where replacement is entry plus exit (S40.3). Where comparable projects exist, subtract their components.
4. **Diagnose:** if a resampling interval for the change includes zero, the project is *Stable*. Otherwise, the change is a rise or a fall, and its type is the component that contributes most in that direction:
   - *Discipline* (behavior): the same authors’ work is reviewed differently, by themselves or by others. Candidate lever: review norms and time.
   - *Concentration* (reallocation): merged work moves toward people who merge alone. Candidate lever: a rule that requires an approving review.
   - *Replacement* (entry and exit): authors who were reviewed leave, and authors who merge alone arrive. Candidate lever: contribution and onboarding.

The levers are hypotheses that the diagnosis motivates, not tested prescriptions. Figure S6 summarizes the four steps. The diagnostic is implemented in four-eyes-verify (`diagnose`), which reports both components where the largest cannot be distinguished from the runner-up. No project has used it yet, so we present it as an illustration of the decomposition, not as a validated instrument.

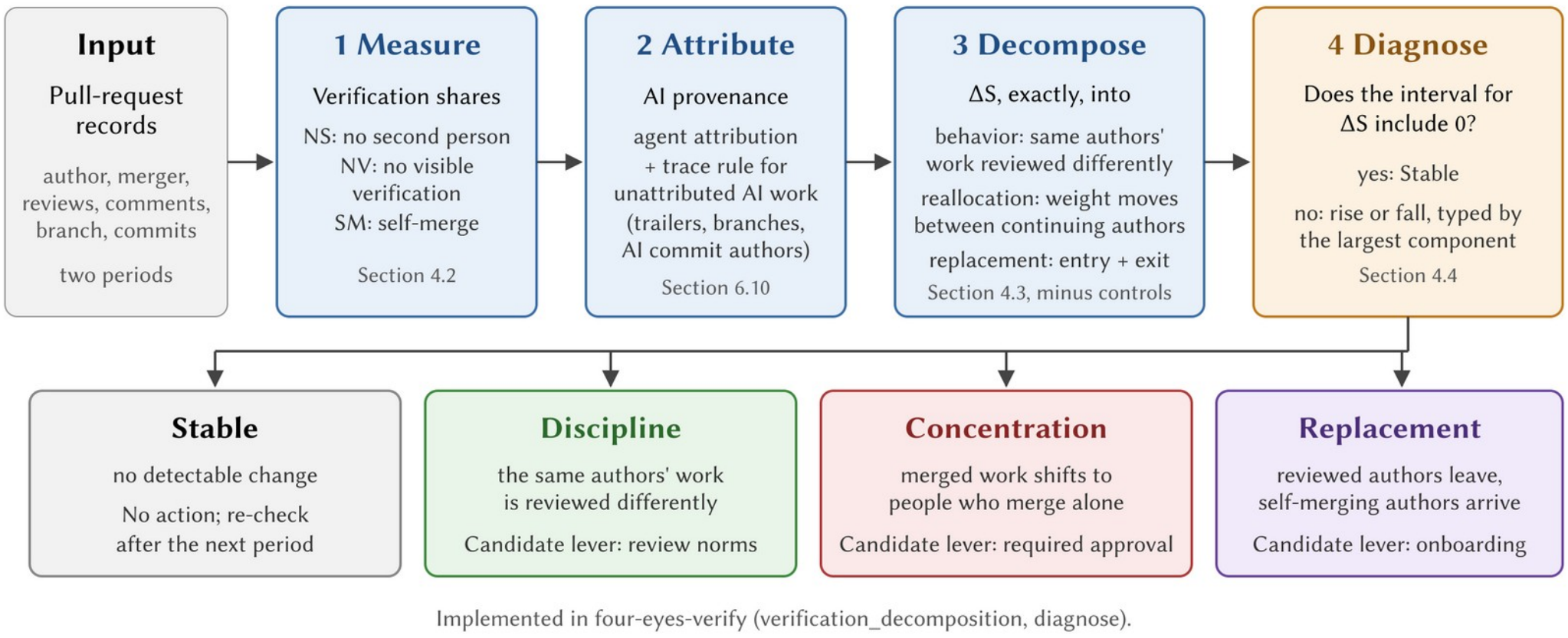

Figure S6. The FOUR-EYES diagnostic. Pull-request records from two periods are measured, attributed and decomposed; the project is then diagnosed as Stable, or by the component that dominates its change, each with a candidate lever.

**Diagnosing individual projects (exploratory).** Projects differ widely around the average. Applied to each of the 1,823 adopting repositories (Table S23f, S24), the FOUR-EYES diagnostic finds 47.5% Stable, 485 with a rising and 472 with a falling unverified share. The behavior component varies 4.2 times more across repositories than its sampling variance alone would produce. Its average near zero therefore hides projects where the same authors’ work is reviewed more and others where it is reviewed less. The components replicate moderately across random halves of a project’s pull requests ($r = 0.55$ to $0.65$), the seven labels less so ($\kappa = 0.48$).

### *S37.2 Effects by account type and author class*

Article Sections 5.7 and 6.1 refer to these estimates.

*Table S37b. Eleventh stage, exploratory analyses (article Section 5.7). Average effects over $e = 0..5$ with the registered estimator and bootstrap; two-sided, uncorrected p-values. Volume is log(1 + merged human pull requests per month) within each group, so class effects do not add up to the total; new authors have no pull requests before adoption by definition, so their volume effect is measured from zero.*

| Analysis | Treated repos | Effect on no-second-person share (pp) [95% CI] | p | Effect on volume (log points) [95% CI] |
| --- | --- | --- | --- | --- |
| *By first agent’s account* | | | | |
| Bot account (Copilot, Devin, Jules) | 659 | +2.57 [+0.95, +4.19] | 0.002 | −0.45 [−0.53, −0.36] |
| User’s account (Claude Code, Codex, Cursor) | 955 | +1.13 [−0.43, +2.70] | 0.16 | −0.43 [−0.51, −0.35] |
| Difference (user minus bot) | | −1.44 [−3.18, +0.31] | 0.11 | |
| *By author class* | | | | |
| Incumbent authors | 1,565 | +2.48 [+1.06, +3.89] | <0.001 | −0.21 [−0.26, −0.15] |
| Incumbent maintainers | 1,411 | +1.13 [−0.06, +2.32] | 0.063 | −0.15 [−0.20, −0.09] |
| Incumbent contributors | 701 | +0.43 [−0.70, +1.57] | 0.45 | −0.23 [−0.28, −0.18] |
| New authors | – | not estimable (none before adoption) | | +0.30 [+0.20, +0.39] |

# PART E. CHRONOLOGY AND EVIDENCE

## S22. Order and dates of design decisions

Times are UTC freezing or registration times from the replication package and OSF; decisions without a time are listed in the order in which they were taken.

| When | Decision | Informed by |
| --- | --- | --- |
| 2026-12-11 | Pilot on a random 10% of AIDev-pop (seed 20261211); three attribution-rule errors fixed | Pilot spot checks |
| 2026-12-11 22:36 | Stage 1 frozen (H1, H1b, H3) | Pilot |
| after stage 1 | H4 and H5 formulated; OpenAI Codex excluded from verification outcomes | Exploratory analyses of the stage-1 sample (S8) |
| 2026-12-12 19:35 | Stage 2 frozen (H4, H5) on the 2,238 repositories not yet used | Stage 1 |
| 2026-12-12 19:45 | Stage 3 frozen (H6–H8): within-repository test and rework | Stage 2 |
| 2026-12-12 21:41 | Stage 4 frozen (H9, H10): multi-maintainer projects | Concern that solo projects drive stage 2 |
| 2026-12-12 22:02 | Stage 5 frozen (H11): an outcome that needs no later reader | Stage 3 (H6) |

| When | Decision | Informed by |
| --- | --- | --- |
| before 22:21 | Two platform events examined as natural experiments; neither moved agent volume | – |
| 2026-12-12 22:21 | Stage 6 frozen (H12, H13): shift-share instrument | Associations in stages 2–4 |
| 2026-12-13 07:21 | Stage 7 frozen (H14, H15): who-merged signals | Concern about review done outside GitHub |
| 2026-12-13 08:18 | Stage 8 frozen (H16, H17): replication on CodAGE | Stage 7 |
| after stage 8 | Robustness analyses of stage 2 (S4) | Robustness check (alternative explanations) |
| 2026-12-13 12:05 | Stage 9 registered on OSF (osf.io/krwtn) | Stages 2–8 |
| after stage 9 | Composition analysis (S29) | Stage 9 null |
| 2026-12-13 18:57 | Stage 10 registered (osf.io/3vdsb), before data collection | Composition analysis |
| 2026-12-13 20:04 | Stage 11 registered (osf.io/wzv67), before data collection; no review data of human pull requests in its repositories had been examined | Stages 2–10 |
| 2026-12-14 | Stage-10 collector deviation recorded in the registration, before any outcome was computed | Partial API responses |
| 2026-12-16 | Stage-11 collector changed from the 2,115th repository on | Non-JSON API responses |
| 2026-12-18 | Stage 10 and stage 11 analysis scripts run once; stage-11 exploratory analyses (article Section 5.7) | Registered results |
| 2026-12-19 | Exploratory within-repository analyses of stage 10 and robustness analyses of stage 11 | Robustness check |
| 2026-12-19 | Stage-11 robustness script (`S8_stage11_robustness.py`) run once; Table S23 | Robustness check (base-month selection, collection cap, delivery measures) |
| 2026-12-20 | Stage 12 registered on OSF (osf.io/xd623) before trace data were collected; collection 2026-12-20/21; analysis run once | Robustness check (unattributed AI assistance) |
| 2026-12-21 | Exploratory checks of the traces (`S17_trace_exploratory.py`) and of who produces traced work (`S19_revision_checks.py`); Tables S23c, S23d | Robustness check (mechanical part of H35; author composition) |
| 2026-12-21 22:12 | Stage 13 registered on OSF (osf.io/yfr5g) before data collection; contamination script hashed | Exploratory author analyses (Table S23d) |

| When | Decision | Informed by |
| --- | --- | --- |
| 2026-12-22 | Person-level behavior–composition decomposition (`S23_decomposition.py`); Table S23e | Table S23d |
| 2026-12-22 15:41 | Diagnostic rules and script hashed, then run once (`S24_diagnose.py`); further checks (`S25_diag_checks.py`); Table S23f, S24 | Evaluation of the FOUR-EYES diagnostic |
| 2026-12-22 | Further checks hashed, then run once (`S26_review_checks.py`); S24, Table S24 | Robustness check (reliability of the full label, known groups, sample flow, window length, late cohorts) |
| 2026-12-22 | Stage 13 collection completed; `S21_analyze_stage13.py` and `S22_contamination.py` each run once; Tables S33e, S25 | Registered plan |
| 2026-12-22 17:50 | Stage 14 registered on OSF (osf.io/vt2k3) before unmerged pull requests were collected | Robustness check (merged-only data) |
| 2026-12-22 | Stage 14 collected (parallel processes; 19 repositories collected again), then `S28_analyze_m1.py` run once; Table S33f, S26 | Registered plan |
| 2026-12-22 | `S29_merger_check.py` hashed, then run once; Table S27 | Robustness check (single-maintainer projects) |
| 2026-12-23 17:37 | S30_revision_v20.py hashed, then run once; S28. The registered analyses of stages 11–14 were rerun from the raw collections and gave the same results | Robustness check (weighting, merge rights, timing of adoption, person-level comparison) |
| 2026-12-23 17:55 | S32_strict_traces.py hashed, then run once; S28 | The trace rule was not checked by human raters |
| 2026-12-23 | Identifier mismatch found: the registered scripts compared AIDev’s issue identifier with GitHub’s pull-request identifier and excluded almost no pull request recorded in AIDev. Matching changed to repository and number; no other line changed | A test of a new collector on the stage-11 records |
| 2026-12-23/24 | Registered analyses of stages 11, 12 and 14 and every exploratory script on their data repeated with the correction; S36_attribution_levels.py added; S30 | The mismatch |
| 2026-12-24 | S37_attribution_bias.py written and run: every estimate with and without the pull requests recorded in AIDev; S31. The article was framed around the attribution error after this correction; no estimate was changed | The size of the correction |

| When | Decision | Informed by |
|---|---|---|
| 2026-12-24 15:31 | Stage 15 registered on OSF (osf.io/xy5us) before any human pull request of its repositories was collected | The comparison of human classes had not been planned; it needed a test on projects not examined before |
| 2026-12-24 18:23 | S39_analyze_stage15.py run once, after collection had ended (15:38–17:59) without deviations; S34 and article Section 6.2 | The registered plan |
| 2026-12-24 | Average of the corrected estimates of stages 11 and 15 computed (S42_pool_samples.py); S34, Table S34d | The precision of what remains after the correction |
| 2026-12-25 | S43b_density.py run: distinct human authors per pull request with both human classes; S36 | The outcome reported by [87] |
| 2026-12-25 | S44_robustness_H32.py run: imputation estimator, and an extension of the slope of the last two months before adoption; S38 | Robustness check (parallel trends) |
| 2026-12-25 | S44_robustness_H32.py extended with the fixed-length intervals of [64], which the first version did not compute; S38. The 90 coincidental matches traced; S30 | Robustness check (parallel trends) |
| 2026-12-25 | S45_long_pre_period.py: both samples, eight months before adoption; specification fixed beforehand for the AIDev-filtered class, the bot-filtered class added after its results; S38, Table S38b. The remaining effect is not claimed as established | Whether more data make the remaining effect more certain |
| 2026-12-25 | S46_error_without_aidev.py: the comparison of human classes on the stage-12 sample with agents recognized from traces alone; S30, Table S30c | Both human classes of stages 11 and 15 rest on one dataset |
| 2026-12-30 | S47_trace_study_trend.py, S48_components_and_threshold.py and S49_rerun_stage15_from_panel.py: trend before adoption for H36 (Table S38c), raw components of the decomposition (Table S23g) and the minimum number of pull requests per month (Table S31d) | Robustness check (parallel trends in stage 12, drift among controls, sample rule) |
| 2026-12-30 | S50a_build_panel.py and S50b_reestimate.py: a published estimate recomputed on its authors’ public data with and without recorded agent pull requests (Table S36b) | Search for a published study whose data allow the test; removal rule fixed before the results |
| 2026-12-30 | S51_labeled_human_sample.py hashed, then run once: the human sample of AIDev, used by many studies, and a published comparison with and without agent work in it (Table S36c) | Whether the error also matters in direct comparisons of agents and people |

| When | Decision | Informed by |
|---|---|---|
| 2026-12-30 | Protocol of the literature search hashed, then 497 arXiv papers screened and the full texts of 77 examined; S52_PLAN.md hashed, then five published results recomputed (S39) | How common the problem is among recent studies, and how much it changes their results |
| 2026-12-30 | Protocol of the second reading hashed; then the 77 full texts read again in full by new instances of the model, and 24 of them a third time (S39) | How steady the codes of the literature search are |
| 2026-12-30 | Two protocols hashed; then gpt-oss-20b read the 77 texts and screened all 496 titles and abstracts, and 25 papers left out before were read in full (S39) | Whether the codes and the screening of the literature search depend on one model |
| 2026-12-30 | S55_reading_checks.py: volume before adoption, replacement of human work, error by intensity of use, published audits, traces before adoption, resampling by owner, spread and weights of the error (Tables S38d to S38h); article reframed around effects on human-only work, and the share of studies that are exposed no longer used as a claim | Critical reading of the complete draft by a new instance of a language model (Claude) that had not seen the work before |

## S32. Hypotheses by part of the model, and claims with their evidence

Table S32a links each part of the model (S20, S35.2; Remark 1 in S40.2) to the hypotheses that test it. Table S32b lists every claim of the article with its evidence and the status of that evidence.

Table S32a. From model to hypotheses.

| Model element | Prediction | Hypotheses |
| --- | --- | --- |
| Proposition 1 (coupled regime) | While generation is human-paced, classical and effective throughput agree | H1b |
| Proposition 2 (velocity illusion) | Divergence grows with agent output per human | H1 |
| Assumption A1 (depth shedding) vs. Proposition 3, first part (queueing) | As agent volume grows, depth shedding predicts quicker decisions and more merges without review or without a second person; queueing predicts slower decisions | H4, H5, H7–H10, H12–H17, H31 |
| Proposition 3, second part (failures lag) | Failure-based signals have not yet moved while verification thins; H6 and H11 test the alternative that unverified changes carry more rework or findings | H6, H11 |
| Remark 4 (self-certification) | Changes certified by their own tests carry more rework | H3 |
| Remark 1 (individual vs. aggregate shedding) | If shedding is individual, a person verifies less when their own queue is longer; unverified changes break CI more. If it is compositional, people who use agents more merge more of it without a second person, and the authors who need a second person contribute a smaller share | H18–H24 (individual); H25–H30, H37, H38, H42 (composition) |
| Shared verification budget (S40.2) | Adopting an agent draws on the attention that verifies human work, so second-person verification of human pull requests falls after adoption; if review is displaced, contributors’ pull requests are merged or answered less | H32–H34, H36; H40, H41 |
| Attribution (article Section 4.2) | AI-assisted work outside agent attribution grows after adoption and is common; where agent work is recorded as human, effects of adoption are overstated | H35, H39; H43–H45 |

Table S32b. Claims of this paper and the evidence behind them. Registered: plan deposited on OSF before outcomes were computed (stage 9) or new data were collected (stages 10–15); frozen: plan hashed before outcomes were computed, not deposited (stages 1–8); exploratory: not pre-specified.

| Claim | Evidence | Status of the evidence |
| --- | --- | --- |
| The registered estimate of the effect of adoption on the share of human-attributed pull requests merged without a second person is +1.8 pp in the average repository; it is not claimed as established | Stage 11, H32 and H34 (article Table 4); H33 not supported | Registered before data collection, reported with one correction (article Section 5.4); causal under parallel trends, pre-trend gate passed; supported under Holm within the stage, not across all stages; not established by the later analysis of both samples (S38) |
| Agent pull requests recorded as human inflate this estimate from +1.8 to +3.1 pp when only bot accounts are excluded (difference 1.3 pp, [1.1, 1.6]) | Article Figure 1c and Table 4, S30, S31 | Exploratory; found through an error in our own scripts |
| The same agent pull requests account for about 40% of the apparent rise in human pull requests, and hide 37% of the agent–human gap in merges without a second person | Article Table 6, S31 | Exploratory; not planned, examined because of the correction |
| When only bot accounts are excluded, recorded agent work also inflates a published effect of adoption, by 26% or 62% of the estimate, depending on its reference month | Article Section 6.4, Table S36b | Exploratory; the study’s own data, panel and design; removal rule fixed before the results |
| In published direct comparisons of agents and people, the same removal changes no conclusion; five measures of size fall by 2.5% to 6.2% | Article Section 6.4, Tables S36c and S39b | Exploratory; five studies on the human sample of AIDev, January to June 2025; statistics and rule fixed before the results |
| Of 56 recent studies, 30 leave out at most bot and agent accounts from their human class, 23 also leave out recorded, marked or detected agent work, and 3 do not state their rule | Article Section 2.5 and Table 1, S39 | Protocols fixed before the search and before the second reading; coded by a language model in two readings, three where these differed; not checked by a person; a model of another company agrees with 48% of the codes on this |
| The error is also present when agents are recognized from traces in the pull requests, without AIDev (2.3 pp, [1.7, 2.8]; 1.2 pp with narrower rules) | Article Section 6.1, Table S30c | Exploratory; projects and adoption dates still from AIDev; agent work without a trace not seen |

| Claim | Evidence | Status of the evidence |
| --- | --- | --- |
| The same error appears in 1,106 projects with 5 to 100 stars that no earlier stage had used: +1.5 pp ([0.9, 2.0]) in merges without a second person and 57% ([47%, 70%]) of the apparent rise in human pull requests; it is larger where the first agent works from a person’s account | Stage 15, H43–H45 (article Table 5, S34) | Registered before any human pull request of these projects was collected; no deviation; both human classes rely on AIDev to recognize agents |
| In these projects, the corrected effect of adoption has an interval that includes zero (+1.5 pp, [−0.7, 3.7]; +0.2 pp, [−2.0, 2.4], under the rule of stage 11), and so does that of its composition component (+1.2, [−1.3, 3.7]) | Stage 15, secondary (S34) | Pre-specified, not tested; stage 11’s remaining effect and its composition reading are not confirmed here |
| The two samples together give a corrected effect of +2.0 pp ([0.8, 3.2]) and a composition component of +1.8 ([0.3, 3.3]) if parallel trends hold; with a linear earlier trend allowed, the interval of the effect includes zero (S38) | Stages 11 and 15 (article Section 6.5, Table S34d) | Exploratory; averaged after both results were known; not established once a linear trend before adoption is allowed (S38, Table S38b) |
| In the adoption study, the effect keeps its sign under other sample, base-period and adoption-date rules, and is absent in placebo periods, but it is not robust to a plausible earlier trend (S38); it is larger in smaller projects | S23, S28 (Table S33b) | Exploratory, added after the registered analysis; intervals include zero without the adoption month and with a pooled base on the registered sample |
| The effect is not detected when projects are weighted by pull requests (+0.8 pp, [−0.4, 2.0]), nor is a shift in composition | S23, S28 (Table S33b) | Exploratory; dominated by a few very large projects |
| The effect is of similar size in projects with at least two or three human mergers before adoption (+2.4 and +2.7 pp) | S27 | Exploratory; script hashed before the run |
| The effect is not detected where branch rules require an approving review or status checks and is +3.3 pp where they do not | S23, S33 | Exploratory; rules read after adoption, mark governance rather than review alone |

| Claim | Evidence | Status of the evidence |
| --- | --- | --- |
| In the average project, the point estimates place almost all of the rise in whose work is merged (+2.1 of +2.2 points, [0.3, 4.0]); no average change in review of the same authors’ work is detected (+0.1, [−1.0, 1.3]) | Decomposition (S40.3), Table S23e | Exploratory; no equivalence margin set |
| The FOUR-EYES components replicate across split halves (r = 0.55 to 0.65), its labels agree moderately (κ = 0.48), and its reallocation component is lower in projects with required review | Tables S23f, S24 | Exploratory; rules hashed before the run; labels mixed in 37% of non-stable projects; not evaluated with users |
| After adoption, 7.4% of human-attributed pull requests carry a visible AI trace (+4.0 pp); 16.6% do if pull requests recorded in AIDev are counted | Stage 12, H35 (Table S33d) | Registered before trace data were collected; partly expected from how adoption is dated |
| The same person’s traced and untraced work is merged alone about equally often | Stage 13, H37 (Table S33e); S23d | Registered before data collection; 71% of cells cannot show a difference |
| AI users merge their untraced work alone more often than other authors (+30 pp), a gap that mostly disappears at equal merge role and activity (from +10.3 to +1.8 pp in 546 repositories) | Stage 13, H38 (Table S33e); S28 (Table S33c) | Gap registered; explanation exploratory |
| More than a third of human-attributed pull requests carried a visible AI trace in April–September 2026 | Stage 13, H39 (Table S33e) | Registered before data collection; includes agent pull requests opened from people’s accounts, which cannot be separated after AIDev v5 ends |
| The agent–human gap in second-person review mostly disappears when the person is held constant (from +10.7 to +1.5 pp, [−0.5, 3.5], in 427 repositories) | S25, S28 (Table S33c) | Exploratory; Copilot only |
| Among untraced pull requests, the share merged without a second person rises slightly (+1.4 pp), so less review of comparable work may also contribute | Stage 12, H36 (Table S33d) | Registered; supported under Holm within the stage, not across all stages; two-sided interval includes zero |

| Claim | Evidence | Status of the evidence |
| --- | --- | --- |
| Human pull-request volume rose and lead time fell after adoption, partly through the changed mix; volume was already rising before adoption, so its rise is not claimed as an effect of adoption (S38) | S23 | Exploratory |
| No detectable change in contributors’ submissions, merge rate or responses; whether their work was displaced remains open | Stage 14, H40–H42 (Table S33f) | Registered before the unmerged pull requests were collected; none of the three hypotheses supported; 83.6% of the pull requests had been analyzed before |
| Maintainers and new authors submitted more after adoption | Stage 14, secondary (Table S33f) | Pre-specified, not tested |
| Most merged agent pull requests are merged by their invoker (80%, 91%, 90%) | Stages 7, 8 and 10 (H30) | Frozen (7, 8); registered before data collection (10) |
| A person’s own queue does not predict less verification of agent work | Stage 9, H18–H20, H23–H24 (Table S29b) | Registered before outcomes were computed |
| Agent work is concentrated among people who merge it without a second person | Table S29c; stage 10, H25–H29 (Table S29d) | Exploratory, then replicated in a stage registered before data collection |
| Verification of agent work is thinner where agent volume is higher | Stages 2–4, H4–H10 (Table S29a) | Frozen; associations, sensitive to how volume is defined |
| No detectable rework or static-analysis cost of missing verification | H6, H11 | Frozen; limited power; CI hypotheses not tested |
| No support for a divergence of classical and effective throughput | Stage 1, H1, H1b (S14) | Frozen; H1 not supported, H1b inconclusive |

# SUPPLEMENTARY MATERIAL 2. STAGES 1–10: AGENT-ATTRIBUTED PULL REQUESTS

This file accompanies the article and Supplement 1. It reports the ten stages that came before the five studies of the article. Sections, tables and figures with the prefix S are those of the two supplements; Table S0 in Supplement 1 says which file holds each section. References without the prefix, and reference numbers in brackets, point to the article and its bibliography. SQ1 to SQ4 are the questions of these stages (S14, S35).

## S35. Overview of stages 1–10

This section gives the questions, hypotheses, unit of analysis and main results of the first ten stages. SQ3 and SQ4 are the two questions on agent-attributed pull requests stated below; SQ1 and SQ2 belong to the first stage (S14).

**SQ3.** Where does the lead time of attributed agent pull requests go, does visible human verification shrink as agent volume grows, and is the shrinkage individual or compositional?

**SQ4.** Do agent changes merged without visible human verification carry more post-merge rework, new static-analysis findings or CI breakage?

### *S35.1 All frozen-plan hypotheses*

As a stricter check on stages 1–8, Holm correction was applied once across their sixteen tested hypotheses: H4, H5, H7, H8, H9 and H10 remain significant, while H14 and H15 do not, so they are treated as convergent evidence.

*Table S35a. All frozen-plan hypotheses, in the order the stages were run. “Supported”: the one-sided test rejects after Holm correction within its stage; † Not significant under Holm correction across the sixteen tested hypotheses of stages 1–8. ‡ Not significant under Holm correction across all 42 tested hypotheses. Stages 9–15 were preregistered publicly (osf.io/krwtn, osf.io/3vdsb, osf.io/wzv67, osf.io/xd623, osf.io/yfr5g, osf.io/vt2k3, osf.io/xy5us). Numbering follows the frozen plans; there is no H2, because the frozen plan of stage 1 numbers its hypotheses H1, H1b and H3. Samples and freezing times are in Table S33a. Details in article Tables 4 and 5 and Tables S33d–S33f for stages 11–15, and in S14–S17, S21 and S29 for stages 1–10.*

| Stage | Hyp. | Prediction | Outcome (one-sided p) |
| --- | --- | --- | --- |
| 1 | H1 | Classical and effective throughput diverge more at high intensity | Not supported (0.98) |
| 1 | H1b | No divergence at low intensity (equivalence) | Inconclusive |
| 1 | H3 | Self-tested agent changes are reworked more | Not supported (0.55) |
| 2 | H4 | Higher arrival rate, faster decisions | Supported ($<0.001$) |
| 2 | H5 | Higher arrival rate, more merges without visible verification | Supported ($<0.001$) |
| 3 | H6 | Unverified agent changes are reworked more | Not supported (0.88) |
| 3 | H7 | H4 within repositories | Supported ($<0.001$) |
| 3 | H8 | H5 within repositories | Supported (0.001) |

| Stage | Hyp. | Prediction | Outcome (one-sided p) |
| --- | --- | --- | --- |
| 4 | H9 | H5 in multi-maintainer projects | Supported (<0.001) |
| 4 | H10 | H4 in multi-maintainer projects | Supported (<0.001) |
| 5 | H11 | Unverified agent changes add more static-analysis findings | Not supported (0.51) |
| 6 | H12 | Instrumented volume increases unverified merges | Not tested (weak instrument) |
| 6 | H13 | Instrumented volume speeds decisions | Not supported (0.85) |
| 7 | H14 | Higher arrival rate, more merges without a second person | Supported (0.009)† |
| 7 | H15 | Higher arrival rate, more self-merges | Supported (0.011)† |
| 8 | H16 | H15 on CodAGE | Not supported (0.86) |
| 8 | H17 | H14 on CodAGE | Not supported (0.96) |
| 9 | H18 | Longer personal queue, more merges without visible verification | Not supported (0.78) |
| 9 | H19 | Same, no second person | Not supported (0.16) |
| 9 | H20 | Longer personal queue, faster decisions | Not supported (0.98; slower) |
| 9 | H21, H22 | Unverified agent changes newly break CI more often | Not tested (sample below minimum) |
| 9 | H23, H24 | H18 (self-merge) and H19 on CodAGE | Not supported (0.49, 0.26) |
| 10 | H25–H28 | Who invokes the agent more merges more of it without a second person: overall, within role, visible verification, maintainers (Copilot, April–June 2026) | Supported (all <0.001) |
| 10 | H29, H30 | Top decile of pairs merges more without a second person; share above one half | Supported (both <0.001) |
| 10 | H31 | H5 in the new period | Supported (<0.001) |
| 11 | H32 | Adoption raises the share of human pull requests merged without a second person | Supported (0.005; Holm 0.014)‡; causal conditions met |
| 11 | H33, H34 | Larger with high early agent use (post-treatment split, descriptive); holds in the Copilot-first cohort | H33 not supported (0.077); H34 supported (0.005; Holm 0.014)‡ |
| 12 | H35 | Adoption raises the share of human-attributed pull requests with a visible AI trace | Supported (<0.001) |
| 12 | H36 | Among pull requests without a trace, adoption raises the share merged without a second person | Supported (0.044)‡ |

| Stage | Hyp. | Prediction | Outcome (one-sided p) |
| --- | --- | --- | --- |
| 13 | H37 | Within the same author, traced and untraced pull requests are merged without a second person equally often (equivalence, ±5 pp) | Supported (<0.001) |
| 13 | H38 | AI users merge their untraced pull requests alone more often than other authors in the same repository | Supported (<0.001) |
| 13 | H39 | The repository-mean share of traced pull requests exceeds 10% | Supported (<0.001) |
| 14 | H40 | Adoption lowers the 30-day merge rate of incumbent contributors’ pull requests | Not supported (0.042; Holm 0.126) |
| 14 | H41 | Adoption raises the share of their pull requests with no response from another person within 30 days | Not supported (0.31) |
| 14 | H42 | Adoption lowers their monthly pull-request submissions | Not supported (0.16) |
| 15 | H43 | With the bot-filtered class, the effect of adoption on merges without a second person is overstated | Supported (<0.001) |
| 15 | H44 | More than 20% of the apparent rise in human pull requests is recorded agent work | Supported (<0.001) |
| 15 | H45 | The difference of H43 is larger where the first agent works from a person’s account | Supported (<0.001) |

### S35.2 Coupling and the velocity illusion

Classical delivery metrics assume that generating and verifying a change draw on one budget of human attention. If generation decouples from that budget and reviewers keep queues bounded by verifying less deeply (Assumption A1), deployment frequency can keep rising while the rate of changes that persist stalls, a velocity illusion (Propositions 1–3 and Remark 4, S20). The pilot found the decoupled regime essentially absent from public data, and the first stage found no support for divergence (Table S35a). The article therefore uses only the distinction between individual shedding and composition (S40.2).

### S35.3 Unit of analysis of stages 1–8

A *landed change* is a first-parent commit on a repository’s default branch: a merge commit, a squash commit or a direct push. Its introduced lines are the added lines of the diff against its first parent, excluding lock files, minified assets and snapshots. Changes with more than 3,000 added lines or 25 files are excluded as bulk operations.

### S35.4 Attributing landed changes

Changes are attributed through a provenance ladder; each change takes the first rung that applies.

1. *AIDev pull request.* The landed commit references a pull-request number recorded in AIDev for that repository (squash subject “(#N)” or “Merge pull request #N”), or one of that pull request’s commits lies on the first-parent chain (rebase or fast-forward).

2. *Signature.* Co-authorship trailers, footers or author identities of agents, or merges of agent-prefixed branches. This rung also catches tools that are not autonomous agents (for example code-scanning autofixes), so it is used only in sensitivity analyses.

3. *Bot.* Dependency and release bots identified by account names or merged branch names (dependabot, renovate and similar); excluded from both classes.

4. *Human.* All remaining changes. This class can contain unlabeled AI-assisted work, which can bias agent–human differences, often toward zero.

Primary analyses of stages 1–8 use rung 1 only. Three rule errors found in pilot spot checks were fixed before the stage-1 data were mined.

### *S35.5 Survival and rework*

Survival is traced with `git blame --reverse --first-parent` over 30 days after each change: a line counts as rewritten within 14 days if the next commit touching it landed in that window, and reverts are detected from revert references [72]. Rework within 30 days is a modification of introduced lines by a human-class commit whose message contains a fix keyword, or a revert. The precision of this heuristic was not validated by human raters; an LLM-assisted check of 265 flagged commits puts it between 56% and 77%. Its errors are unlikely to depend on whether a change came from an agent or was reviewed, so they mainly bias contrasts toward zero (S13).

### *S35.6 SQ3: Where does agent lead time go, and why is verification thinner at higher volume?*

This section summarizes the first ten stages; Table S35b gives the main estimates and S29 the full tables. **Lead time is human time.** In the pilot, Copilot work sessions lasted a median 16 minutes and the human part of lead time a median 4.9 hours (Figure S2).

**Most agent pull requests enter on one person’s decision.** Of 117,428 merged non-Codex agent pull requests in the stage-2 repositories, 79.6% were merged by the person who had started the agent, close to the 77.5% that [84] report for the account that opened them, and 58.2% involved no second person. The shares merged by that person were 90.7% on CodAGE and 89.6% for Copilot in April–June 2026.

**Verification is thinner where volume is higher, but no effect of volume is identified.** Higher arrival rates go with faster decisions and more merges without visible verification, across repositories, within them over time and in projects with several people (H4, H5, H7–H10). A doubling of the rate goes with about 2.0 percentage points more such merges. The association depends on how volume is defined, it does not replicate on CodAGE, where nearly every merge is a self-merge, month-to-month data fit feedback from frictionless merging to agent use better than volume driving review away, and the instrument was too weak to identify an effect (S4, S16, S17).

**The pattern lies between people.** When the same person has more agent pull requests open in the same repository, the next one is no more likely to be merged without a second person: per doubling of the queue, the interval excludes increases larger than 0.5 percentage points (H19), and the same null holds on CodAGE. Between people in the same repository, by contrast, each doubling of a person’s agent pull requests goes with about 11 points more merges without a second person in the registered tenth stage (H25). Role accounts for about a third of this gradient (H26). The top tenth of invoker–repository pairs produce 70.3% of agent pull requests. The thinning of verification with volume is thus mostly a composition effect.

*Table S35b. Main results of stages 2–10 on agent-attributed pull requests. NV: share merged without visible verification; NS: without a second person. Coefficients per log unit of volume, except for H6 and H11, which compare changes merged without visible verification with reviewed ones; repository-clustered 95% intervals. All estimates are in S29.*

| Question | Estimate [95% CI] | Stage and status |
| --- | --- | --- |
| NV on arrival rate, across repositories (H5) | +0.029 [0.014, 0.045] | 2; frozen, supported |
| NV on monthly volume, within repositories (H8) | +0.014 [0.005, 0.024] | 3; frozen, supported |
| NV on arrival rate, multi-maintainer projects (H9) | +0.098 [0.056, 0.140] | 4; frozen, supported |
| NS on the person’s own open queue (H19) | +0.002 [−0.002, 0.007] | 9; registered, not supported |
| NS on monthly volume, same person | +0.011 [0.006, 0.016] | AIDev; exploratory |
| NS on the person’s agent pull requests, between people in a repository | +0.105 [0.087, 0.123] | AIDev; exploratory |
| Same, Copilot, April–June 2026 (H25) | +0.160 [0.082, 0.238] | 10; registered, supported |
| Same, with role fixed effects (H26) | +0.103 [0.076, 0.131] | 10; registered, supported |
| 30-day rework or revert (H6) | −0.022 [−0.058, 0.015] | 3; frozen, not supported |
| New static-analysis finding (H11) | −0.001 [−0.059, 0.058] | 5; frozen, not supported |

### *S35.7 SQ4: Does missing visible verification predict rework or static-analysis findings?*

Not detectably. Among 2,992 changes from 63 repositories, those merged without visible human verification were reworked or reverted within 30 days no more often than reviewed ones (H6: −2.2 percentage points within repositories, adjusted for size and agent, 95% CI [−5.8, 1.5]). A broader definition of rework that includes agent commits, which often carry the follow-up fixes [79], gives the same null (−1.2 points, [−4.5, 2.1]; exploratory). Rework can only be observed when someone later edits the code, so this bounds the detectable cost of missing verification rather than proving there is none.

New static-analysis findings, which do not depend on a later editor, were about as frequent in unverified as in reviewed changes (42.8% against 41.7%; H11, 1,055 pull requests in 39 repositories; S15), which excludes an increase larger than about six points. Too few pull requests had check runs on both commits to test CI breakage (H21, H22; S21).

**Answer to SQ3.** Nearly all of an agent pull request’s wall-clock lead time is human time. Where agent volume is higher, decisions are faster and more agent pull requests are merged without visible review or a second person. This is mainly not individual depth shedding: a longer personal queue does not reduce verification, in two datasets. Agent work is concentrated among people who verify less, also within roles and among maintainers in a later period.

**Answer to SQ4.** Not detectably. Agent changes merged without visible verification are neither reworked more often nor flagged more by static analysis, within limited power; the CI hypotheses could not be tested because too few pull requests had check runs on both commits.

## S14. First stage: divergence and self-certification

### *Design*

The analysis plan, analysis script and miner were frozen at 2026-12-11 22:36 UTC. The sampling script was hashed before it was first run. All of this happened before any held-out repository was cloned, and the SHA-256 hashes are in the replication package. The study was not registered on a public registry.

**Population and strata.** Eligible repositories are non-fork AIDev-pop repositories outside the pilot with at least ten merged agent pull requests and a first agent pull request by 31 December 2025 (2,338 repositories). *Intensity* $I_r$, agent pull requests per week divided by the number of distinct humans acting on them, proxies utilization $\rho$. We drew 50 repositories from the top decile of $I_r$ (HIGH) and 50 from below the median (LOW); thresholds, seeds and exclusion rules are in S10.

**Divergence.** For each repository, $S_{\text{pre}}$ is mean survival of traced human changes in the year before the first agent pull request, and $S_{\text{post}}$ is mean survival after adoption, weighting traced agent and human means by the landed composition. The divergence $D_r = \log S_{\text{pre}} - \log S_{\text{post}}$ is the increase in log(DF/EDR) after adoption.

**Hypotheses.**

**H1**
$\overline{D}_{\text{HIGH}} - \overline{D}_{\text{LOW}} > 0$ (stratified repository bootstrap, 5,000 draws, one-sided).

**H1b**
In LOW, $\overline{D}$ lies within $\pm 0.05$ (equivalence via the 90% bootstrap interval, i.e., two one-sided tests [71]), as Proposition 1 predicts.

**H3**
Among AIDev-attributed agent changes that bring their own tests or rely on existing tests, the coefficient of *self* in a linear probability model of 30-day rework on self-provenance, log lines added and repository fixed effects is positive (repository-clustered errors, one-sided).

H1 and H3 test SQ1 and SQ2. SQ3 had no frozen-plan hypothesis in this stage and is tested by H4, H5 and H7–H10 in later stages; SQ4 is tested by H6 (S21). H1 and H3 are corrected with Holm’s procedure [35]. With about 20 analyzable repositories expected in HIGH, the H1 contrast has limited precision: the realized 95% interval has a half-width of 0.21 on the log scale. Everything else in this stage, including the SQ3 analyses, agent–human contrasts by stratum and the robustness analyses added afterwards (Table S2), is exploratory.

### *Sample*

Of the 100 held-out repositories, 64 met the frozen eligibility rules: 44 of 50 LOW and 20 of 50 HIGH. Most HIGH exclusions were projects created with agents, which lack the human history a before–after comparison needs, so the 20 analyzed HIGH repositories do not represent the stratum as a whole (S7). Median post-adoption agent share of landed changes was 49.9% in HIGH and 13.9% in LOW, and OpenAI Codex accounted for 73.5% of decided agent pull requests in HIGH against 2.7% in LOW.

### ***SQ1: Do classical and effective throughput diverge?***

H1 is not supported. Mean divergence was −0.017 in LOW and −0.270 in HIGH, a difference of −0.253 (95% bootstrap CI [−0.489, −0.063]; one-sided $p = 0.98$; Figure S1). Negative D means that survival was higher after adoption than before. The equivalence test H1b was inconclusive: the 90% interval for LOW, [−0.062, 0.022], lies mostly but not entirely within ± 0.05.

The negative HIGH estimate is not evidence that agents improved survival. Table S2 reports exploratory robustness checks. Pre-adoption survival of human changes was low in HIGH (0.66, against 0.86 in LOW). The analyzed HIGH repositories were younger (median 17 against 24 months of history before adoption, within the two-year mining window), and D rose with project age (Spearman $\rho = 0.37$, $n = 64$). Adjusting for log project age shrinks the HIGH–LOW contrast to −0.143 (95% CI [−0.394, 0.108]). Excluding Codex-dominant repositories leaves it at −0.290 unadjusted and −0.160 adjusted, both with intervals that include zero. Under the alternative survival rule that counts only human rewrites, stratum means were −0.039 (LOW) and −0.266 (HIGH). Taken together, these checks give no evidence of divergence in either direction: the unadjusted contrast reflects the project life cycle, with early high-churn development preceding adoption in high-intensity projects.

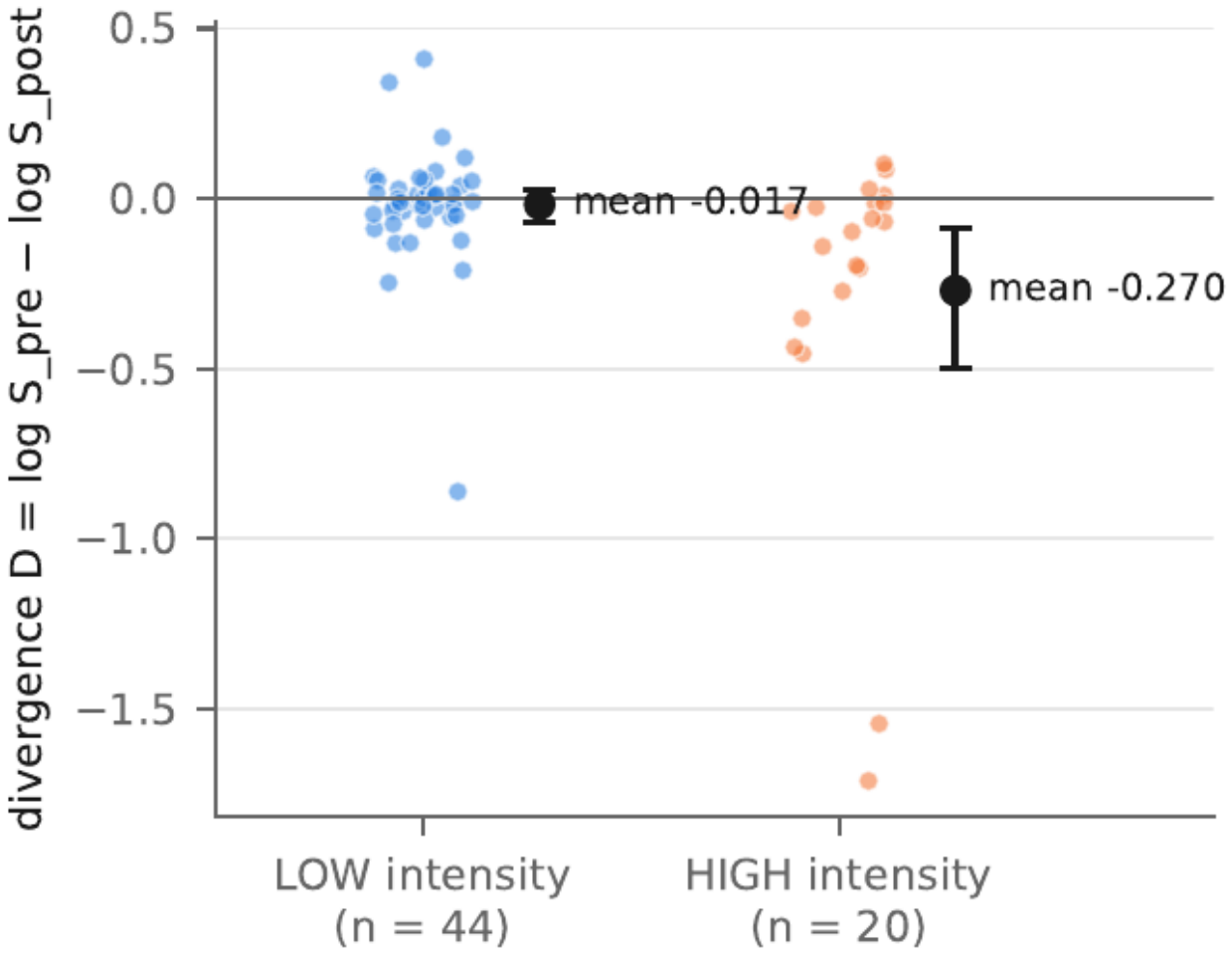

Figure S1. SQ1. Divergence $D_r = \log S_{\text{pre}} - \log S_{\text{post}}$ per repository, by intensity stratum, with means and 95% bootstrap intervals. Positive values would indicate that deployment frequency outran effective throughput after adoption.

### ***SQ2: Do changes that bring their own tests carry more rework?***

H3 is not supported. Agent changes that added or modified tests were reworked more often in raw terms (13.6% against 8.6%), but they were much larger (median 145 against 20 added lines). With size and repository fixed effects, the coefficient was −0.2 percentage points (95% CI [−3.9, +3.5]; one-sided $p = 0.55$; $n = 2,995$ changes in 63 repositories). Within size quartiles the two groups had similar rework rates, and rework rose steeply with size in both (Figure S3). Neither H1 nor H3 was rejected under Holm correction in the first stage.

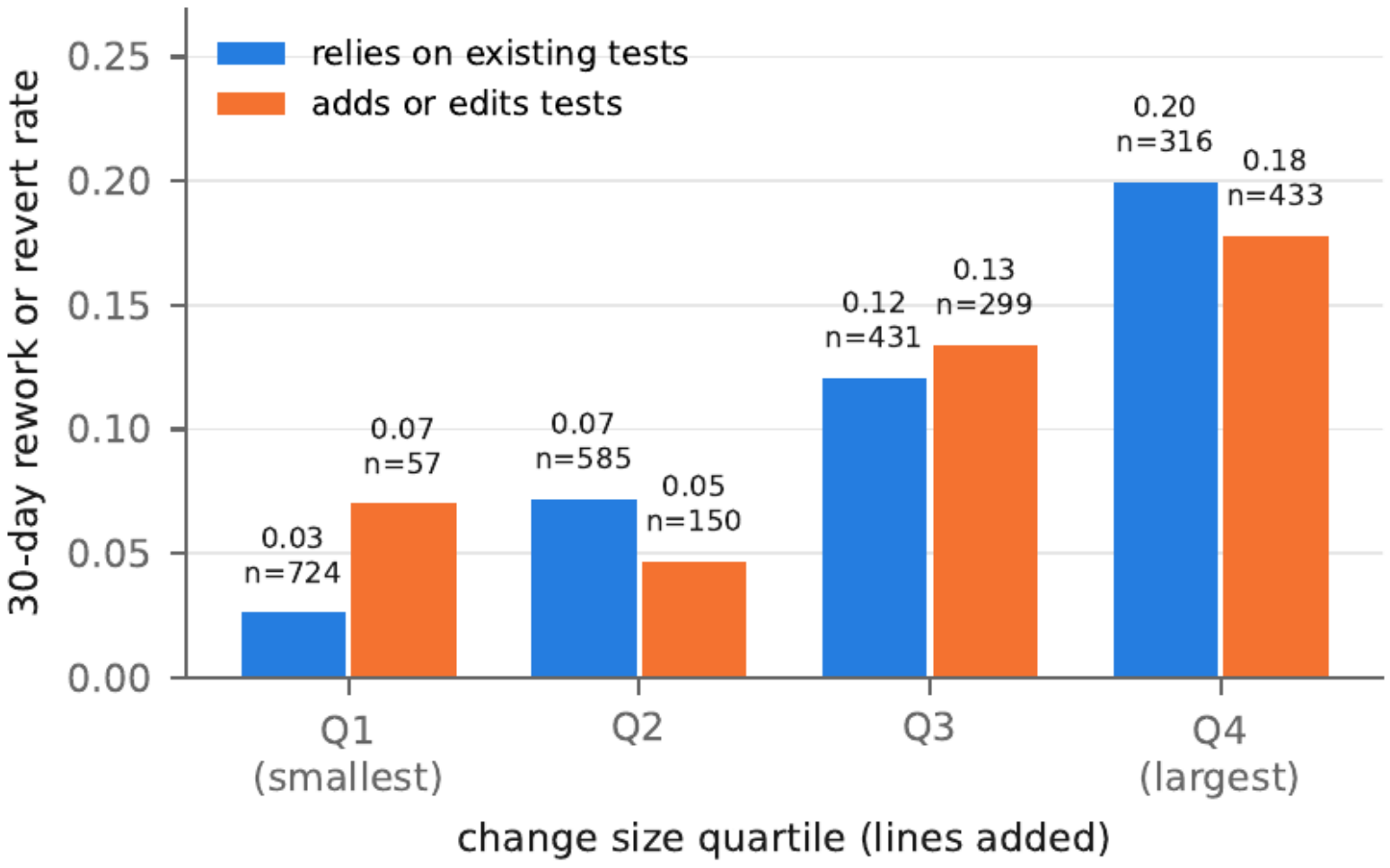

Figure S3. SQ2. Thirty-day rework or revert rate of AIDev-attributed agent changes that add or edit tests versus those that rely on existing tests, within quartiles of lines added.

## S15. Fifth stage: static-analysis findings

### *Design*

Rework (H6) needs a later editor, so it is a weak signal exactly where nobody reviews. Static-analysis findings need no second reader. The fifth stage asks whether agent changes merged without visible verification introduce more such findings. Its plan and scripts were frozen at 2026-12-12 22:02 UTC, before any of its repositories were cloned, and run once.

**Sample.** The frame is the 109 Python repositories that met the H6 eligibility rule but were not in the H6 sample. We drew 60 at random (seed 20261214). In each, up to 60 merged non-Codex agent pull requests were mapped to their landed default-branch commits.

**Measurement.** For every added or modified Python file of a landed change, we ran `ruff` with a fixed, broad rule set (S9) on the file before and after the change. The outcome is whether the change increased the number of findings.

**Hypothesis.** H11 predicts that changes merged without visible human verification are more likely to introduce at least one new finding. We estimate it with a linear probability model with log Python lines added, agent fixed effects and repository fixed effects, with repository-clustered errors, in repositories with at least three measured pull requests in each verification group. A pre-specified secondary outcome is new findings per 100 added Python lines.

### *Results*

H11 is not supported. Of the 60 sampled repositories, 39 had at least three measured pull requests in each verification group, giving 1,055 pull requests, 470 of them merged without visible verification. Changes merged without visible verification introduced at least one new static-analysis finding about as often as reviewed changes (42.8% against 41.7%). Within repositories, adjusted for size and agent, the difference was −0.1 percentage points (95% CI [−5.9, +5.8]; one-sided $p = 0.51$). New findings per 100 added Python lines did not differ either (−0.18, [−0.60, +0.25]). The interval excludes an increase larger than about six percentage points.

## S16. Sixth stage: platform events and a shift-share instrument

### *Design*

All results on verification of agent work are associations. We first examined two platform events that might have shifted agent volume independently of maintainers (premium-request billing for the Copilot agent in July 2025 and weekly usage limits for Claude Code in August 2025); neither moved agent volume, so no outcome was estimated (S3).

**Shift-share instrument (H12, H13).** As a second attempt, the sixth stage used a shift-share instrument [25]. Each repository’s mix of agents in its first two months of agent use was combined with each agent’s monthly pull-request volume in all other repositories. The logarithm of this predicted volume instruments the logarithm of the repository’s monthly agent pull requests, with repository and calendar-month fixed effects and the H7 and H8 outcome definitions. Agent-level growth varied strongly (Claude Code grew roughly tenfold between October 2025 and March 2026 while Codex first declined and then recovered) and is driven by launches and pricing rather than by one repository’s maintainers. The plan and script were frozen at 2026-12-12 22:21 UTC. They required, before any outcome was estimated, a positive first stage with a repository-clustered $F \geq 10$ in each outcome sample. H12 predicts a positive instrumented effect on the share merged without visible verification and H13 a negative effect on decision latency. A smoke test on a 5% subsample, run before the freeze with random outcomes, already showed a negative first stage in all three outcome samples; we froze the plan unchanged and recorded this in the frozen file.

### *Results*

The instrument was weak. For the share merged without visible verification (H12; 3,637 repository-months in 808 repositories), the first stage was positive but below the frozen threshold ($F = 7.0$), so H12 was not tested. For decision latency (H13; 4,849 repository-months in 1,059 repositories) it passed narrowly ($F = 11.0$). The instrumented coefficient was +0.55 (95% CI [−0.48, +1.59]; one-sided $p = 0.85$), and the reduced form was also positive and not significant. H13 is not supported. The ordinary within-repository estimate on the same sample, −0.28, lies inside the instrumented interval, so the two cannot be distinguished. The causal effect of agent volume on verification of agent work therefore remains unidentified with public data; the eleventh stage identifies a different quantity, the effect of adoption on verification of human work. The associations in Table S29a survive some but not all of the alternatives in S4. We cannot say how much of them is caused by volume itself rather than by months in which maintainers are both more active and quicker to merge, or by agent use that grows where merging is frictionless.

## S17. Eighth stage: replication on independent data

### *Design*

All earlier stages use AIDev. The eighth stage replicates the who-merged test on CodAGE [23], a dataset of agent-attributed GitHub events built independently from GH Archive and covering January 2024 to mid-April 2026, restricted to repositories that are not in AIDev-pop. CodAGE keeps the actor of every pull-request event, so the person who opened and the person who merged each pull request are known. It does not keep human reviews. We used the two agents whose pull requests are opened by the person using the agent, Cursor and Claude Code, so that the opener is the invoker. Merges are identified from merge events; October and November 2025 were excluded because GitHub trimmed event payloads in that period and merges cannot be identified reliably. H16 and H17 repeat H15 and H14 with the same cell definition, without the star control, which CodAGE lacks. The plan and script were frozen at 2026-12-13 08:18 UTC, after inspecting only the schema and the monthly counts of event types, and run once.

### *Results*

**Independent replication.** On CodAGE, 42,337 merged Cursor and Claude Code pull requests in 17,456 repositories outside AIDev-pop had a known merger. The level replicates and is higher: 90.7% were merged by the person who had opened them, and 99.5% involved no second person at merge. The relation with volume does not replicate. Among the 502 repository–agent cells with at least ten merges, the self-merged share was 97–99% in every quartile of arrival rate. Neither H16 (−0.009, 95% CI [−0.027, +0.008], $p = 0.86$) nor H17 (−0.002, [−0.004, +0.000], $p = 0.96$) was supported; the within-repository secondary estimate was positive but imprecise (+0.017, [−0.010, +0.044], 27 repositories). With nearly every merge already a self-merge, there is little room for the share to rise. CodAGE covers repositories of any popularity, many of them likely maintained by one person, so the level is partly a statement about who uses these agents. Across two independently built datasets, then, merging an agent’s work without a second person is the norm; that it becomes more common as volume grows is supported in popular repositories but not in the broader population.

## S21. Extended descriptions of the stages

This section describes the designs and results of these stages in full; numbers of tables and figures without the prefix S refer to the article.

### *Second stage: full description*

Exploratory analyses of the stage-1 sample (S8) suggested that visible human verification of agent pull requests shrinks as agent volume grows. Because these hypotheses were formed after seeing those data, we tested them on repositories not used in any earlier analysis. The plan and script were frozen at 2026-12-12 19:35 UTC, before any outcome was computed for the new population. The script was run once.

**Population.** All 2,238 eligible repositories (same eligibility rules as above) that were in neither the pilot nor the stage-1 sample. OpenAI Codex pull requests are excluded, because their review happens in the Codex interface before the pull request exists. The unit of analysis is a repository–agent cell. Latency analyses use cells with at least ten decided pull requests, and review analyses use cells with at least ten merged pull requests.

**Predictor.** The arrival rate $\lambda_r$ is the number of agent pull requests in the repository (all agents, as load) per week between the first and last one. Unlike the intensity strata, it contains no review information, so it cannot be mechanically linked to the outcomes.

**Hypotheses.**

**H4**
The coefficient of $\log \lambda_r$ on the log of the cell’s median time from ready-for-review to decision is negative.

**H5**
The coefficient of $\log \lambda_r$ on the share of the cell’s merged pull requests with no visible human verification is positive. A pull request has no visible human verification when it received no review by a user account and no comment by a non-bot account.

Both use OLS with agent fixed effects, log stars and the calendar quarter of the first agent pull request as controls, repository-clustered errors, one-sided tests and Holm correction. Per-agent slopes and quartile means are pre-specified descriptive analyses.

### *Third stage: full description*

A third stage addressed two limitations of the second. Its plan and scripts were frozen at 2026-12-12 19:45 UTC, before any repository in its sample was cloned and before any within-repository monthly outcome was computed. Each script was run once, with Holm correction across H6–H8.

**Within-repository association (H7, H8).** The second stage compares repositories, so repositories with many agent pull requests might simply differ from the rest. H7 and H8 reuse the second-stage repositories but use only variation over time within each repository. The unit is a repository-month, with load measured as the number of agent pull requests created that month. Outcomes are the month’s median decision latency (H7, predicted negative) and its share of merged non-Codex agent pull requests without visible human verification (H8, predicted positive). Both are estimated with repository and calendar-month fixed effects and repository-clustered errors.

**Does missing verification predict rework? (H6, SQ4).** From the second-stage repositories with at least five merged non-Codex agent pull requests both with and without visible verification (765 repositories), we drew 80 at random (seed 20261213) and mined them with the unchanged miner. The unit is a landed change attributed to a merged non-Codex AIDev pull request. H6 predicts that changes merged without visible human verification are more likely to be reworked or reverted within 30 days. We estimate this with a linear probability model with log lines added, agent fixed effects and repository fixed effects, so changes are compared within the same repository.

### *Fourth stage: full description*

In a repository maintained by one person, review by someone else is impossible, so the share of agent pull requests without visible verification might only reflect how many projects are solo. The fourth stage tests this alternative. Its plan and script were frozen at 2026-12-12 21:41 UTC and run once.

**Population.** The population is the 731 AIDev-pop repositories that no earlier stage used: not forks, not in the pilot, and not eligible for stages 1–3, with at least ten merged non-Codex agent pull requests. Most of them adopted agents in 2026.

**Team size.** Team size $n_{\text{people}}$ is the number of distinct non-bot accounts that authored an agent pull request, started a Copilot run, or merged an agent pull request. It uses no review information. Multi-maintainer repositories have $n_{\text{people}} \geq 3$.

**Hypotheses.** H9 and H10 replicate H5 and H4 on multi-maintainer repositories, with the same cells, predictor and controls plus $\log n_{\text{people}}$. H9 predicts a positive coefficient on the share without visible verification, and H10 a negative coefficient on decision latency, with Holm correction across the two. As pre-specified secondary analyses, we also estimate both on all 731 fresh repositories and re-estimate the within-repository model H8 on stage-2 repositories with $n_{\text{people}} \geq 3$.

### *Seventh stage: full description*

The verification measure of H5 counts only reviews and comments on GitHub, so review done elsewhere is invisible, and the invoker’s own comments count as verification. GitHub does record, for every merged pull request, who merged it. The seventh stage re-tests H5 with two signals built on this record. Its plan and script were frozen at 2026-12-13 07:21 UTC, before either signal was computed on real data, and run once.

The *invoker* is the account that started the Copilot session (first `copilot_work_started` event) or, for other agents, the pull-request author. A pull request is *self-merged* when the merger is the invoker. It has *no second person* when it was self-merged or merged by a bot, and no account other than the invoker reviewed or commented on it. H14 predicts that the share without a second person rises with the agent-PR arrival rate, and H15 that the self-merged share does. Population, cells, predictor and controls are those of H5, with Holm correction across the two. These repositories were used for H5, but the outcomes are new. Within-repository versions (as H8) are pre-specified secondary analyses.

### *Ninth stage: preregistered person-level tests*

The first eight stages leave two gaps. Their predictors are aggregates (a repository’s arrival rate, a repository-month’s volume), which cannot separate a person’s response to load from differences between the people who use agents (Remark 1, S40.2); and their outcomes, survival and rework, need a later reader. The ninth stage addresses both. Its plan, scripts, sampling frame and SHA-256 hashes were registered on OSF before any of its outcomes were computed (registration `osf.io/krwtn`, submitted 13 December 2026 at 12:05 UTC and approved before the analyses were run, which each ran once). All its hypotheses are one-sided, with Holm correction across the seven. The registration names them HA1–HA3 (H18–H20), HB1–HB2 (H21–H22) and HC1–HC2 (H23–H24).

**Study A: personal load (AIDev).** For each merged non-Codex agent pull request with an identifiable invoker and merger, Q counts the other agent pull requests by the same invoker in the same repository that were open when it was created. Q is measured at creation rather than at decision, so that a person merging a batch in one sitting cannot produce a mechanical association. Linear models of NV (H18), NS (H19) and log decision latency (H20) on $\log(1+Q)$ include fixed effects for invoker × repository, ISO week of the merge and agent, with repository-clustered errors. The design compares the same person in the same repository when their own queue is longer or shorter. The sample comprises 144,195 pull requests in 3,106 invoker–repository pairs (with at least ten merged pull requests and some variation in Q) and 2,386 repositories.

**Study B: CI breakage (AIDev and GitHub API).** From the stage-2 repositories not used in stages 1 or 3 and having at least five merged agent pull requests with and without visible verification, 100 repositories and up to 60 pull requests per repository (4,506 in all) were drawn before registration. For each pull request we collected the completed check runs on the merge commit and on its first parent. A pull request newly breaks CI if a check that succeeded on the parent fails on the merge commit, an outcome that does not depend on any later reader. Linear models of this indicator on NV (H21) and NS (H22) include repository and agent fixed effects. The plan fixed a minimum of 1,000 analyzable pull requests in 30 repositories, below which H21 and H22 are not tested (its wording, “fewer than 1,000 PRs in fewer than 30 repositories”, can be read as requiring both shortfalls; the registered script requires both minimums, and we follow the script), and an equivalence margin of ± 3 percentage points for interpreting a null.

**Study C: replication (CodAGE).** Study A’s design applied to CodAGE (Cursor and Claude Code pull requests in repositories outside AIDev-pop), with self-merge (H23) and no second person (H24) as outcomes: 14,730 pull requests in 500 repositories. A repository-level multi-maintainer replication was considered and dropped before registration because only 76 CodAGE repositories have three or more active people.

### *Tenth stage: concentration in a new period (preregistered)*

The ninth stage and the composition analysis locate the volume–verification association between people. The tenth stage tests this on data that no earlier analysis had seen. It was registered on OSF (osf.io/3vdsb, 13 December 2026, 18:57 UTC) before any of its data were collected. Its population is every GitHub Copilot coding-agent pull request merged between 1 April and 30 June 2026, after the end of AIDev v5, in public non-fork repositories with more than 100 stars, retrieved from the GitHub GraphQL search and REST timeline APIs. The invoker is the actor of the first `copilot_work_started` event; NV, NO, NS and SM are defined as in S40.1. The role of an invoker in a repository is owner (the login is the repository owner), maintainer (they merged a pull request invoked by someone else in that repository) or other.

Hypotheses (one-sided, Holm correction across all tested hypotheses). The models are linear probability models with repository and month fixed effects and repository-clustered errors, estimated in repositories with at least two invokers. The coefficient of the log number of a person’s agent pull requests in the repository is positive for NS (H25), also with role fixed effects (H26), for NV with role fixed effects (H27), and for NS among maintainers only (H28). The NS share of the top decile of invoker–repository pairs exceeds that of the other pairs (H29), and the NS share of all analyzed pull requests exceeds one half (H30); both are tested with a 2,000-draw repository bootstrap. Across repositories with at least ten analyzed pull requests, the coefficient of the log weekly agent-PR rate on the NV share, controlling for log stars, is positive (H31, a replication of H5). Gates fixed before data required at least 150 repositories with two or more invokers for H25–H27, 50 with two or more maintainers for H28 and 100 qualifying repositories for H31.

Deviations. For five search pages, GitHub returned the same partial response on every retry (data with an internal error for individual nodes), which the registered collector treated as a failure. Collection continued with a version that accepts such pages and skips the null nodes, as recorded in an update to the registration before any outcome was computed. In all, 17 nodes were skipped, and the pull requests merged before 29 April 2026, 12:00 UTC (8,621 of 21,574, 40%) were collected with the original script. A first run of the unchanged analysis script was stopped by its environment before it produced any output; the script was then run once to completion.

### *Results of the second, third, fourth and seventh stages*

**Second-stage test.** On the 2,238 held-out repositories, both hypotheses were supported (Table S29a). A higher arrival rate of agent pull requests was associated with shorter decision latency (H4: $\beta = -0.112$ per unit of log $\lambda$, 95% CI $[-0.171, -0.054]$, one-sided $p < 0.001$; 2,243 cells in 1,946 repositories). It was also associated with a larger share of merged pull requests without visible human verification (H5: $\beta = +0.029$, $[+0.014, +0.045]$, $p < 0.001$; 2,017 cells in 1,836 repositories). Both survive Holm correction. The effects are moderate. Across quartiles of arrival rate, the share without visible verification rises from 36% to 45%, and the median decision time falls from 1.54 to 1.21 hours. In practical terms, a doubling of a repository’s agent-PR rate goes with about 2.0 percentage points more merges without visible verification and decision latency about 7.5% shorter (on the 1+h scale). Arrival rate spans a factor of about twelve between the 10th and 90th percentiles of cells (0.6 to 7.5 agent pull requests a week), so across the observed range these add up to the quartile differences above. The level is notable in its own right: even in the lowest quartile, about a third of merged non-Codex agent pull requests in these popular repositories show no human review or comment. Per-agent slopes are reported in S6.

**Within repositories.** The association also holds over time inside the same repository, which rules out explanations based on fixed differences between repositories (Table S29a). In months with more agent pull requests, decisions were faster (H7: $\beta = -0.256$, 95% CI $[-0.309, -0.202]$, $p < 0.001$; 6,249 repository-months in 1,258 repositories). A larger share of merged agent pull requests had no visible human verification (H8: $\beta = +0.014$, $[+0.005, +0.024]$, $p = 0.001$; 4,746 repository-months in 997 repositories). Both survive Holm correction. The within-repository latency effect is about twice the cross-sectional one, while the effect on the share without verification is about half.

**Not an artifact of solo projects.** If thinning verification only reflected solo projects, it would vanish where several people work on the code. It does not. On 731 repositories that no earlier stage used, restricted to the 297–300 with at least three active people (median five), the association was stronger than in the second stage. A higher arrival rate went with a larger share merged without visible human verification (H9: $\beta = +0.098$, 95% CI $[+0.056, +0.140]$, $p < 0.001$) and with shorter decision latency (H10: $\beta = -0.409$, $[-0.544, -0.274]$, $p < 0.001$). Both survive Holm correction. Across quartiles of arrival rate in these repositories, the share without visible verification rose from 40% to 56.5%. In the pre-specified secondary analyses, the effects were also present on all 731 fresh repositories (share: $+0.069$, $[+0.045, +0.094]$; latency: $-0.198$, $[-0.279, -0.118]$). The within-repository share effect held on stage-2 repositories with at least three people ($+0.018$, $[+0.007, +0.029]$; 652 repositories).

**Who merged.** Measuring verification by who merged gives the same picture. Of 117,428 merged non-Codex agent pull requests in the stage-2 repositories, 79.6% were merged by the person who had started the agent, and 58.2% involved no second person at all. The new signal agrees with the original one for 75% of pull requests; most disagreements (23,039) are pull requests that the invoker commented on but that no one else reviewed. Both shares rise with arrival rate after the stage-2 adjustments (H14: $+0.021$, 95% CI $[+0.004, +0.039]$, $p = 0.009$; H15: $+0.015$, $[+0.002, +0.027]$, $p = 0.011$; both hold under Holm correction within the stage but not across stages 1–8). Within repositories, months with more agent pull requests also had more pull requests without a second person ($+0.019$, $[+0.009, +0.028]$) and more self-merges ($+0.012$, $[+0.003, +0.021]$). The effects are small, and unlike H5 they are not visible in raw quartile means (54.2% to 53.5% without a second person), so they appear only once agent mix, cohort and popularity are held fixed. The stronger finding is the level: most agent changes in these projects enter the default branch on the decision of a single person, the one who asked the agent for them.

### *Results of the tenth stage*

The collection returned 21,574 Copilot pull requests in 3,365 repositories. All timelines were retrieved, 99.9% had an identifiable invoker, and 21,473 pull requests in 3,360 repositories and 4,176 invoker–repository pairs were analyzed. Every registered gate was passed (359 repositories with two or more invokers, 53 with two or more maintainers, 334 with at least ten pull requests), and all seven hypotheses are supported after Holm correction (Table S29d).

The level is higher than in AIDev: 67.3% of the analyzed pull requests were merged without a second person (H30; 95% bootstrap interval [60.7%, 72.7%]), 89.6% were merged by the person who started the agent, and 33.3% had no visible human verification. By role, owners merged 91.9% of their agent pull requests without a second person, maintainers 73.1% and other invokers 54.4% (pre-specified descriptive). Within a repository, people who invoked the agent more often merged a larger share of its pull requests without a second person: +0.160 per log unit of their pull requests (H25), or 11 percentage points per doubling. Role fixed effects reduce this by about a third, to +0.103 (H26), so merge rights account for part of the gap but not most of it; among maintainers alone it is +0.108 (H28). The association is weaker but present for visible verification (+0.033, H27). The top decile of invoker–repository pairs merged 18.0 percentage points more of their pull requests without a second person than the other pairs (H29). Across repositories, the share without visible verification rises with the agent-PR rate, more steeply than in the second stage (+0.109 per log unit against +0.029; H31). The registration recorded the exploratory AIDev estimates that motivated the hypotheses before any data were collected. The new estimates are at least as large between people (+0.160 against +0.105), with role fixed effects (+0.103 against +0.056), among maintainers (+0.108 against +0.090) and for the level (67% against 58%). The top-decile contrast is smaller: 18 points against 25 (67% and 42%) in AIDev.

### *Results of the ninth stage*

**Personal load does not thin verification.** When the same person has more agent pull requests open in the same repository, the agent pull request they open next is no more likely to be merged without verification or without a second person. The estimates are precise: per doubling of the personal queue, the intervals exclude increases larger than 0.3 percentage points for NV and 0.5 for NS. Decisions become slightly slower, by about 1.9% per doubling (95% interval 0.1% to 3.7%), the direction of queueing rather than depth shedding. All pre-specified secondary analyses agree: the queue measured at decision time, only same-agent pull requests, repositories with at least three people and Copilot alone give coefficients between −0.005 and +0.002, none significant. The same null holds on CodAGE. In the raw data the unverified share falls from 64.5% for pull requests opened with no other open ($Q = 0$) to 39.2% for $Q \geq 8$; this difference lies between people, not within them. The slightly slower decisions also contrast with H7, where busier months within a repository brought faster decisions; together the two results are consistent with composition, busier months bringing more work from the people who merge quickly.

**CI breakage.** Of the 4,506 sampled pull requests, 848 in 69 repositories had completed check runs on both the merge commit and its parent; most projects run checks on pull-request branches only, or report CI through commit statuses, which the registered plan did not read. After the registered restrictions, 731 pull requests in 46 repositories remained, below the pre-specified minimum, so H21 and H22 were not tested. Descriptively, 11.4% of these merges newly broke a check: 5.8% of those without visible verification and 15.4% of those with it. Within repositories, the differences are −3.8 percentage points for NV (95% interval −7.9 to +0.4) and −10.6 for NS (−18.9 to −2.3), opposite to the registered prediction. Larger and riskier changes attract review, and failing checks on a pull request prompt comments, so these contrasts do not show that review harms code; they show no sign that unreviewed agent changes break builds more often.

### *Results of the eleventh stage*

Of the 3,418 registered repositories, 3,417 were collected; one, a package registry whose collection failed after 27,488 pull requests, was logged as an error and excluded as registered. A further 246 returned no merged pull requests, most likely because they had been renamed or transferred, and were dropped with 52 others that had no human-attributed pull requests. Of the remaining repositories, 1,227 had fewer than five human pull requests in the four months before adoption and 278 had no defined outcome in the base month, leaving 1,614 analyzed repositories, above the registered minimum of 300. Duplicate records (36,902), agent and bot pull requests (464,557) and pull requests without a recorded merger (3,121) were excluded.

The registered estimates are in Table 4 of the article, the event study in Figure 1, and the exploratory analyses by account type and author class in Table S37b. All of them, and all analyses in S23–S28 that use the data of stages 11, 12 and 14, are reported with the correction described in S30; the estimates before it are given there. In the base month, 30.8% of human pull requests in the analyzed repositories had no second person (median 12.5%).

## S29. Stages 2–10: result tables and composition analysis

This section holds the tables and the exploratory composition analysis that the article summarizes in Section 5.3. The designs and results of these stages are in S14–S17 and S21. Expressed per doubling of agent volume, the supported verification effects of stages 2–7 are +2.0 (H5), +1.0 (H8, within repositories), +6.8 (H9, multi-maintainer), +1.5 (H14) and +1.0 (H15) percentage points of merges without verification or without a second person, and decision latency is shorter by 7.5% (H4), 16% (H7) and 25% (H10).

*Table S29a. SQ3 and SQ4, second, third, fourth, fifth and seventh stages (held-out repositories, Codex excluded from outcomes). H4 and H5 compare repositories, with agent and first-quarter fixed effects and log stars. H7 and H8 use variation within repositories over months, with repository and calendar-month fixed effects. H9 and H10 repeat H5 and H4 on fresh multi-maintainer repositories, adding log team size as a control. H6 and H11 compare changes within repositories, with agent and repository fixed effects and log lines added. Repository-clustered 95% intervals; one-sided p-values; Holm correction within each stage.*

| Hypothesis and outcome | Coefficient [95% CI] | p | Units |
| --- | --- | --- | --- |
| *Second stage, across repositories (log agent-PR arrival rate)* | | | |
| H4: log median decision latency | −0.112 [−0.171, −0.054] | <0.001 | 2,243 cells, 1,946 repos |
| H5: share without visible verification | +0.029 [+0.014, +0.045] | <0.001 | 2,017 cells, 1,836 repos |
| *Third stage, within repositories (log agent PRs in the month)* | | | |
| H7: log median decision latency | −0.256 [−0.309, −0.202] | <0.001 | 6,249 months, 1,258 repos |
| H8: share without visible verification | +0.014 [+0.005, +0.024] | 0.001 | 4,746 months, 997 repos |
| *Fourth stage, multi-maintainer repositories* | | | |
| H9: share without visible verification | +0.098 [+0.056, +0.140] | <0.001 | 304 cells, 297 repos |
| H10: log median decision latency | −0.409 [−0.544, −0.274] | <0.001 | 311 cells, 300 repos |
| *Seventh stage, who merged (stage-2 repositories)* | | | |

| Hypothesis and outcome | Coefficient [95% CI] | p | Units |
| --- | --- | --- | --- |
| H14: share without a second person | +0.021 [+0.004, +0.039] | 0.009 | 2,009 cells, 1,829 repos |
| H15: share self-merged by the invoker | +0.015 [+0.002, +0.027] | 0.011 | 2,009 cells, 1,829 repos |
| *Third and fifth stages (predictor: merged without visible verification)* | | | |
| H6: 30-day rework or revert | −0.022 [−0.058, +0.015] | 0.88 | 2,992 changes, 63 repos |
| H11: introduces a new `ruff` finding | −0.001 [−0.059, +0.058] | 0.51 | 1,055 PRs, 39 repos |

*Table S29b. Ninth stage (preregistered, osf.io/krwtn). Coefficients of log(1+Q), where Q is the number of the invoker’s other agent pull requests open in the repository when a pull request was created; invoker × repository, ISO week and agent fixed effects; repository-clustered 95% intervals; one-sided p in the registered direction.*

| Hyp. | Outcome | Coefficient [95% CI] | p | PRs |
| --- | --- | --- | --- | --- |
| *Study A, AIDev-pop (3,106 invoker–repository pairs, 2,386 repositories)* | | | | |
| H18 | No visible verification | −0.003 [−0.010, +0.004] | 0.78 | 144,195 |
| H19 | No second person | +0.002 [−0.002, +0.007] | 0.16 | 144,195 |
| H20 | Log decision latency | +0.028 [+0.002, +0.053] | 0.98 | 144,188 |
| *Study C, CodAGE (500 repositories)* | | | | |
| H23 | Self-merge | +0.000 [−0.007, +0.007] | 0.49 | 14,730 |
| H24 | No second person | +0.000 [−0.001, +0.002] | 0.26 | 14,730 |

### *Composition analysis (exploratory)*

After the ninth stage, we estimated the second term of Remark 1 (S40.2) directly. The sample is all merged non-Codex agent pull requests with an identifiable invoker and merger in non-fork AIDev-pop repositories (197,139 pull requests, 25,196 invoker–repository pairs, 14,570 repositories). NV and NS are regressed on the log number of agent pull requests created in the repository that month, with three sets of fixed effects. The first, repository, month and agent, compares within repository. The second, invoker × repository, month and agent, compares within person. The third replaces monthly volume by the log of the invoker’s total agent pull requests in the repository, with repository, month and agent fixed effects, and compares between people within the same repository. We also report how concentrated agent work is across invoker–repository pairs. These analyses were not registered and are exploratory.

*Table S29c. Composition of the volume–verification association (exploratory). Coefficients from linear models of the share of merged agent pull requests without visible verification (NV) and without a second person (NS); 197,139 pull requests, 14,570 repositories; repository-clustered 95% intervals.*

| Comparison | NV | NS |
| --- | --- | --- |
| Within repository: log monthly agent volume | +0.011 [−0.001, +0.023] | +0.020 [+0.011, +0.029] |
| Within person (invoker × repository): log monthly agent volume | +0.003 [−0.012, +0.018] | +0.011 [+0.006, +0.016] |
| Between people in the same repository: log of the person’s agent pull requests | +0.047 [+0.036, +0.059] | +0.105 [+0.087, +0.123] |

Within repositories, months with more agent pull requests have more merges without a second person. Following the same person removes the association for visible verification and halves it for a second person. Between people in the same repository, by contrast, those who use agents more merge a much larger share of agent work without verification: each doubling of a person’s agent pull requests goes with 3.3 percentage points more merges without visible verification and 7.3 more without a second person. Agent work is also highly concentrated (Figure S5): the top tenth of invoker–repository pairs produce 70.3% of agent pull requests, and 53.7% of their pull requests are merged without visible verification (67.4% without a second person), against 34.0% (42.2%) for everyone else. In the terms of Remark 1 (S40.2), the thinning of verification with volume is mostly a composition effect. Because heavier use may itself follow from frictionless merging (S4, S16), this composition is not exogenous: it describes where agent work goes, not what would happen if one person’s volume were raised.

*Table S29d. Tenth stage (preregistered, osf.io/3vdsb): GitHub Copilot pull requests merged April–June 2026 in non-fork repositories with more than 100 stars. H25–H28: linear probability models on the log of the invoker’s agent pull requests in the repository, repository and month fixed effects (and role fixed effects where stated), repositories with at least two invokers, repository-clustered errors. H29–H30: 2,000-draw repository percentile bootstrap; because the top decile is re-ranked in each draw, the H29 interval is asymmetric around its estimate. H31: repository-level OLS with log stars, HC1 errors. One-sided p in the registered direction; all seven remain significant after Holm correction across H25–H31 (adjusted $p \leq 0.001$).*

| Hyp. | Outcome and comparison | Estimate [95% CI] | One-sided p | Units |
| --- | --- | --- | --- | --- |
| H25 | No second person; between invokers | +0.160 [+0.082, +0.238] | <0.001 | 10,364 PRs, 359 repos |
| H26 | Same, role fixed effects | +0.103 [+0.076, +0.131] | <0.001 | 10,364 PRs, 359 repos |
| H27 | No visible verification, role fixed effects | +0.033 [+0.017, +0.050] | <0.001 | 10,364 PRs, 359 repos |
| H28 | No second person; maintainers only | +0.108 [+0.074, +0.142] | <0.001 | 4,885 PRs, 53 repos |
| H29 | No-second-person share, top decile of pairs minus others | +0.180 [+0.081, +0.225] | <0.001 | 4,176 pairs |
| H30 | No-second-person share of all pull requests (null 0.5) | 0.673 [0.607, 0.727] | <0.001 | 21,473 PRs |
| H31 | No visible verification on log agent-PR rate, across repositories | +0.109 [+0.074, +0.143] | <0.001 | 334 repos |

### *Rework (H6)*

H6 is not supported. Among 2,992 changes from 63 repositories, the half merged without visible human verification were reworked or reverted within 30 days no more often than the reviewed half. Within repositories, adjusted for size and agent, the difference was −2.2 percentage points (95% CI [−5.8, +1.5]; one-sided $p = 0.88$). Unadjusted, the changes merged without visible verification were reworked less often (9.8% against 14.4%), but they were also smaller (median 42 against 66 added lines). Fourteen-day survival did not differ either (+1.1 pp, [−2.2, +4.4]). The rework rule counts fixes by human-class commits only, whereas follow-up fixes to agent pull requests often come from agents [79]. Counting a rewrite of at least half of a change’s lines by anyone, agents included, within 14 days, or a revert, gives the same null (−1.2 points, [−4.5, +2.1]; exploratory). Rework can only be observed when someone later edits the code, so this result bounds the detectable cost of missing verification rather than proving there is none.

## S1. Pilot estimates

*Table S1. Pilot estimates (exploratory). Adjusted differences are agent minus human, from linear probability models with repository fixed effects and log lines added; 95% intervals are repository-clustered. pp = percentage points.*

| Quantity | Estimate | 95% CI |
| --- | --- | --- |
| HBR, Copilot pull requests (n = 5,836; 865 repositories) | median 0.94; agent 16 min vs human 4.9 h (medians) | – |
| Log human latency on log monthly agent-PR arrivals (repository and month fixed effects; independent reviews, 96 repositories) | −0.33 | [−0.48, −0.18] |
| Survival at 14 days (AIDev-attributed, $n_A$ = 1,425) | +3.2 pp | [−0.1, +6.5] |
| Revert within 14 days | +0.05 pp | [−0.27, +0.37] |
| Fix-linked rework or revert within 30 days | −6.4 pp | [−10.2, −2.6] |
| SRRR, self- minus human-tested agent changes (n = 1,195) | −4.7 pp | [−10.0, +0.7] |
| DF and revert-adjusted EDR, 6 months after vs before adoption (median log ratio, 50 repositories) | 0.26 and 0.27 | – |

## S2. SQ1 robustness

*Table S2. SQ1 robustness (exploratory). Coefficient of HIGH in OLS models of the divergence D_r; heteroskedasticity-robust (HC3) 95% intervals.*

| Model | HIGH coefficient | 95% CI | Repositories |
| --- | --- | --- | --- |
| Unadjusted | −0.253 | [−0.480, −0.027] | 64 |
| Adjusted for log project age | −0.143 | [−0.394, 0.108] | 64 |
| Excluding Codex-dominant repositories | −0.290 | [−0.584, 0.003] | 58 |
| Excluding Codex-dominant, adjusted for age | −0.160 | [−0.514, 0.195] | 58 |

## S3. Platform events examined as natural experiments

All results on verification of agent work are associations. To obtain a causal estimate of agent volume, we looked for platform events that changed agent volume for reasons unrelated to maintainers’ attention, and checked, before computing any outcome, whether each event moved agent volume at all. We examined two: the introduction of premium-request billing for the Copilot coding agent in July 2025, and the weekly usage limits for Claude Code in late August 2025. For each, we compared monthly agent pull-request volume in repositories using the affected agent with repositories using other agents. Neither event produced a usable first stage. Copilot volume in 561 exposed repositories moved in parallel with that of 741 comparison repositories. Claude Code repositories were already declining before the limits and fell relatively less than the comparison repositories afterwards. Without a shift in volume there is nothing to instrument, so we did not estimate any outcome. We report the attempt so that the absence of a causal design for agent volume is not mistaken for an omission.

## S4. Robustness of the volume–verification association

### *Design*

After all eight stages had been run, we examined five alternative explanations for the stage-2 association. We address them with exploratory analyses on the stage-2 population and AIDev v5, using the stage-2 cells, outcome definitions and controls unless stated, and report them below. The script first reproduces H4 and H5 exactly. (a) *Bursts.* The arrival rate divides a repository’s agent pull requests by the weeks between its first and last one, so a short burst of use yields a high rate. We use two alternative denominators (months with at least one agent pull request, and weeks from the first agent pull request to the end of the data), restrict to repositories with at least eight weeks of activity, and enter the count and the span separately. (b) *Team size and repository age.* We add $\log n_{\text{people}}$ (S21) and the percentile rank of the GitHub repository identifier, which GitHub assigns in order of creation, as a proxy for repository age. (c) *The invoker’s own comments.* We replace NV by NO (S40.1). (d) *Solo projects.* We drop repositories with a single active person. (e) *Direction.* In repository-months with repository and calendar-month fixed effects, we regress the log number of agent pull requests on the previous month’s unverified share, and the unverified share on the previous month’s log number of agent pull requests, using consecutive months with at least three merged agent pull requests in the lagged or current month. We also report the unverified share by decile of the arrival rate. None of these analyses was frozen, and their p-values are two-sided and uncorrected.

### *Results*

Table S3 reports these analyses; the first row reproduces the frozen H5 and H4 estimates exactly.

*Table S3. Robustness of the stage-2 association (exploratory, added after the frozen analyses). Coefficient of the log arrival rate (or of the listed term) on the share of merged agent pull requests without visible human verification (H5 outcome) and on log median decision latency (H4 outcome), stage-2 repositories, Codex excluded from outcomes, agent and first-quarter fixed effects and log stars throughout. “+ controls”: adds log team size and repository-age rank. Repository-clustered 95% intervals; two-sided, uncorrected.*

| Specification | Unverified share | Log decision latency |
| --- | --- | --- |
| Frozen H5 / H4 (reproduced) | +0.029 [+0.014, +0.045] | −0.112 [−0.171, −0.054] |
| *(a) Bursts* | | |
| Rate per active month | +0.029 [+0.012, +0.047] | −0.132 [−0.199, −0.065] |
| Rate per week to end of data | −0.004 [−0.020, +0.012] | −0.011 [−0.072, +0.050] |
| same, + controls | +0.057 [+0.042, +0.071] | −0.214 [−0.268, −0.159] |
| Active span ≥ 8 weeks | +0.019 [+0.003, +0.035] | −0.081 [−0.143, −0.019] |
| Count and span separately, + controls: log count | +0.066 [+0.051, +0.080] | −0.236 [−0.291, −0.181] |
| log span in weeks | −0.064 [−0.090, −0.037] | +0.209 [+0.118, +0.301] |

| Specification | Unverified share | Log decision latency |
| --- | --- | --- |
| *(b) Team size and repository age* | | |
| Arrival rate, + controls | +0.065 [+0.051, +0.079] | −0.232 [−0.283, −0.181] |
| *(c) Invoker’s own comments not counted (NO outcome)* | | |
| Arrival rate | +0.024 [+0.007, +0.042] | – |
| Arrival rate, + controls | +0.080 [+0.065, +0.094] | – |
| *(d) Repositories with at least two active people* | | |
| Arrival rate, + controls | +0.076 [+0.059, +0.094] | −0.264 [−0.333, −0.195] |
| *(e) Direction, repository-months with repository and month fixed effects* | | |
| Unverified share on previous month’s log volume | +0.005 [−0.003, +0.013] | – |
| Log volume on previous month’s unverified share | +0.327 [+0.020, +0.634] | – |

**Bursts.** If the association only reflected short bursts of agent use, it would vanish when the rate is computed over active months or over the whole period since adoption, and the span would carry it. Over active months the estimates are unchanged. Over the whole period since adoption both estimates fall to zero, but only without a control for team size. Repositories with more agent pull requests also have more people acting on them (correlation of log rate and log team size 0.25, rising to 0.40 for the rate since adoption), and more people means more review. With team size and repository age controlled, every rate definition gives a larger association than the frozen estimate. Entered separately, the count and the span of agent pull requests have equal and opposite coefficients, as a rate effect implies, and in repositories with at least three people the count alone carries it (count +0.080, [+0.060, +0.101]; span −0.023, [−0.112, +0.067]). Restricting to repositories with at least eight weeks of activity leaves a positive association. The frozen H5, which has no team-size control, is therefore conservative rather than inflated by bursts or by solo projects.

**The invoker’s own comments.** When comments and reviews by the invoker are not counted as verification, the share of merged agent pull requests with no review or comment by anyone else is 64.5% (against 44.0% for the original measure). Its association with the arrival rate is similar (+0.024) and larger with controls (+0.080).

**Shape.** By decile of the arrival rate, the unverified share is 34–39% in the five lowest deciles, 38–41% in the next four and 51.9% in the highest. The relation is gradual through most of the range and steepest at the top; a quadratic term is not significant (+0.018, [−0.008, +0.045]).

**Direction.** Month to month, the previous month’s volume does not predict the current unverified share (+0.005, [−0.003, +0.013]), whereas the previous month’s unverified share predicts the current volume. A month in which every merged agent pull request went unverified is followed by about 39% more agent pull requests than one in which every merge was reviewed (+0.327, [+0.020, +0.634], $p = 0.04$). The within-repository association (H8) is contemporaneous, so this pattern does not show that thinner review causes more agent use, but it is more consistent with feedback from frictionless merging to agent use, or with shared shocks, than with volume driving review away. Together with the weak instrument (S16), it means the association should not be read as an effect of volume on verification.

**S4a. Tenth stage within repositories.** H29 and the AIDev concentration figures pool across repositories. Within each of the 359 repositories with at least two invokers, the person with the most agent pull requests accounted for a mean 62% of them. That person merged 8.8 percentage points more of them without a second person than the other invokers (95% CI [4.8, 13.2]), and 3.3 points more without visible verification ([0.2, 6.4]). In the 293 of these repositories where at least two people merged, so that merge rights are shared, the between-person coefficient is unchanged (NS: +0.158, [+0.076, +0.240]; with role fixed effects +0.105, [+0.078, +0.132]; NV with role fixed effects +0.033, [+0.015, +0.051]). The top invoker’s excess there is +5.8 points ([2.1, 9.7]). Closed and unmerged pull requests are not in the data, so these comparisons concern merged work.

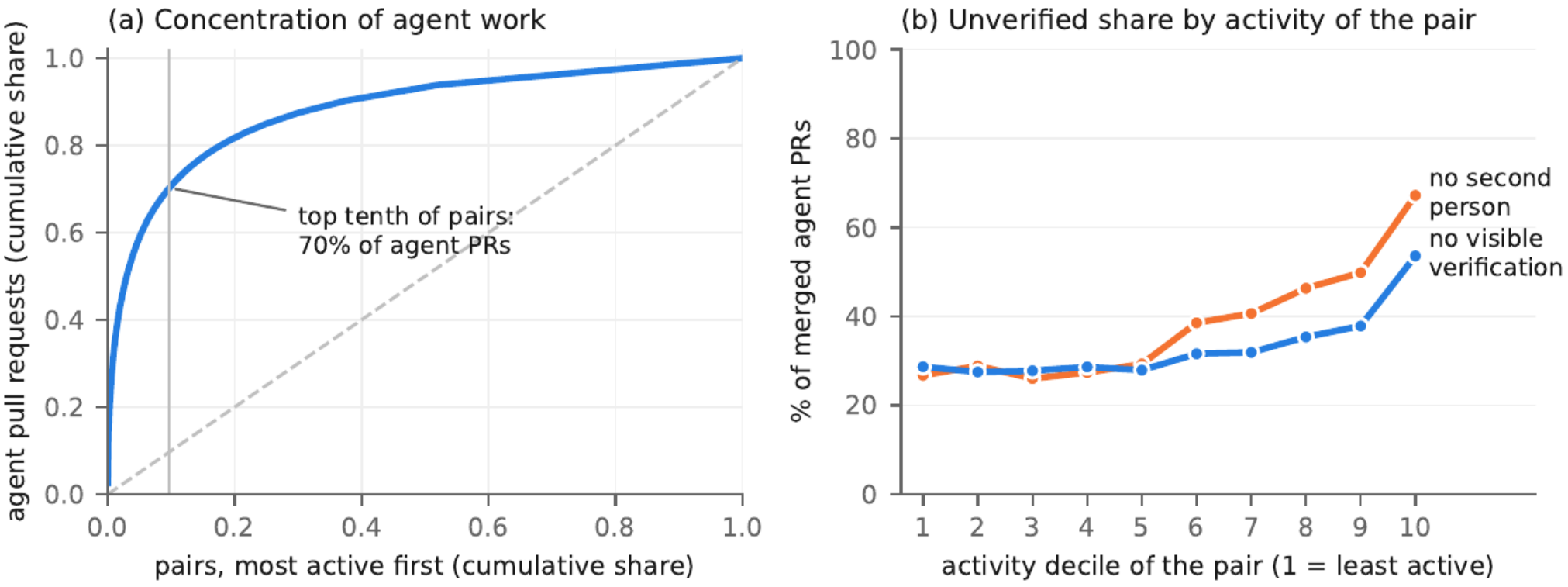

Figure S5. Where agent work goes (exploratory; 197,139 merged agent pull requests in 25,196 invoker–repository pairs). (a) Cumulative share of agent pull requests against cumulative share of pairs, most active first; the dashed line is an even spread. (b) Share of merged agent pull requests without visible verification and without a second person, by decile of pairs ordered by their number of agent pull requests.

## S5. Agent–human contrasts and attribution checks

### *Agent–human contrasts (exploratory)*

Agent changes did not survive worse than human changes in either stratum. Adjusted agent-minus-human differences in 14-day survival were +3.3 pp in LOW (95% CI [−1.1, +7.8]) and +8.7 pp in HIGH ([+3.2, +14.1]). The corresponding differences in 30-day rework were −4.2 pp ([−6.6, −1.7]) and −7.6 pp ([−11.7, −3.5]). Reverts were rare in both classes (0.2–0.5% within 14 days). These results agree in direction with the pilot (Table S1) and with a prior survival analysis of AIDev code [62]. Because survival and rework require someone to edit the code later, they are less informative in repositories where most agent changes receive no visible review.

### *Attribution consistency*

Automated consistency checks found that 29% of agent-class changes in the stage-1 sample were attributed by signature only and are excluded from primary analyses. Only 0.06% of human-class changes carried an agent branch name in their subject line, which bounds one source of misattribution but not unlabeled AI assistance.

## S6. Per-agent slopes, second stage

Per-agent slopes were consistent in sign for the share without verification: Claude Code +0.029 [+0.008, +0.051], Copilot +0.025 [+0.004, +0.046], Devin +0.127 [+0.044, +0.210]. Cursor and Jules had intervals including zero. For latency the association came from Claude Code (−0.218 [−0.294, −0.143]) and Devin (−0.434 [−0.724, −0.143]); Copilot showed none (+0.060 [−0.031, +0.152]).

## S7. Stage-1 sample

Of the 100 held-out repositories, 99 could be cloned and 64 met the frozen eligibility rules: 44 of 50 LOW and 20 of 50 HIGH. Exclusions were concentrated in HIGH. There, 22 repositories had fewer than 20 human changes in the year before their first agent pull request (median history before adoption: half a month), four had fewer than five traced AIDev-attributed agent changes, three had no traceable changes, and one could not be cloned. High-intensity agent use is thus concentrated in projects created with agents, where a before–after comparison is undefined. The 20 analyzed HIGH repositories are the subset that had a human history, so they do not represent the HIGH stratum as a whole. Median post-adoption agent share of landed changes was 49.9% in HIGH and 13.9% in LOW.

The strata also differ in agent mix. OpenAI Codex accounted for 73.5% of decided agent pull requests in the sampled HIGH repositories and 2.7% in LOW, and Codex was the dominant agent in 5 of the 20 analyzed HIGH repositories.

## S8. Exploratory signal in the stage-1 sample

Human time per pull request was shorter, not longer, at high intensity. The raw contrast was inflated by Codex. In the Codex workflow a developer inspects the diff in the Codex interface and then opens the pull request, which the same account typically merges within seconds. In the sampled HIGH repositories, 48% of merged agent pull requests were merged within a minute of creation and 94% by their author. Excluding Codex, the repository-weighted median time from ready-for-review to decision was 0.17 hours in HIGH and 3.55 hours in LOW. The gap held within agents: Claude Code took 0.52 against 7.19 hours and Copilot 0.19 against 17.24 hours. Also excluding Codex, 45.6% of merged agent pull requests in HIGH had no human review and no comment on GitHub, against 4.2% in LOW. Because the strata were defined using reviewer counts, these contrasts are partly mechanical and were not pre-specified, so we tested them afresh.

## S9. Static-analysis measurement

**Measurement.** For every added or modified Python file of a landed change, we ran `ruff` with a fixed rule set (pyflakes, bugbear, syntax errors, complexity, simplification and pylint error and warning rules) on the file before and after the change. Changes touching more than 25 Python files were skipped. The rule set is broader than the defaults many projects already enforce in continuous integration, which avoids a floor effect. The outcome is whether the change increased the number of findings.

## S10. Stage-1 population and strata

**Population and strata.** Eligible repositories are AIDev-pop repositories that are not forks, are not in the pilot sample, have at least ten merged agent pull requests, and received their first agent pull request by 31 December 2025 (2,338 repositories). We define *intensity* $I_r$ as agent pull requests per week divided by the number of distinct humans acting on them (reviewers other than the author, plus accounts that merged). Intensity is an observable proxy for utilization $\rho$: the agent output each human must handle. The HIGH stratum is the top decile of $I_r$ ($I_r \geq 4.85$); the LOW stratum is below the median ($I_r < 0.61$). We drew 50 repositories from each stratum at random (seed 20261212). Repositories that could not be cloned, or had fewer than 20 traced pre-adoption human changes or fewer than five traced AIDev-attributed agent changes, were dropped without replacement.

## S11. Exploratory pilot

The pilot tested the pipeline end to end and fixed the measurement rules. We drew a random 10% of AIDev-pop repositories (2,572 repositories, 29,186 agent pull requests; seed 20261211). HBR and a queue analysis used the full pilot sample; for survival and rework we cloned a random 60 of the 365 pilot repositories with at least ten merged agent pull requests (59 could be cloned) and traced 14,985 landed changes; Table S1 in this supplement summarizes the estimates.

Four lessons shaped the staged design. First, agent share was low (median 8.9% of landed changes after adoption) and classical and effective throughput rose together, as Proposition 1 predicts for human-paced generation; the stage-1 sample therefore contrasts repositories by how much agent output each human handles. Second, monthly arrivals and latency moved together in the opposite direction to Proposition 3, consistent with common activity shocks. Because automated invocation was essentially absent (at most 16 of 109,451 Copilot runs were started by bot-like accounts), there were no arrivals independent of reviewer attention, so the SQ3 analyses estimate associations, not effects. Third, reverts were rare (about 0.3% within 14 days), so survival is driven by rewrite share. Fourth, self-tested agent changes were much larger than others (median 163 vs 32 added lines), and the raw SRRR gap reversed once size was controlled; size enters the SQ2 model.

## S13. Survival, rework, test provenance, timing and sampling

### *Survival, rewrite and rework*

For each traced change c we run `git blame --reverse --first-parent` over the interval from c to the last first-parent commit within 30 days, restricted to the lines c introduced. A line whose last surviving commit is not the window’s end was modified or deleted; the modifying commit is the next first-parent commit touching that file. A line counts as rewritten within $\tau_1 = 14$ days if its modifying commit landed within $\tau_1$. Primary survival uses rewrites by any author, which treats agent and human changes symmetrically; a variant counts human rewrites only. Reverts are detected from “This reverts commit” references, “Revert "…"” subjects and revert references to the pull-request number [72]. Rework within $\tau_2 = 30$ days is a modification of introduced lines by a human-class commit whose message contains a fix keyword (fix, bug, hotfix, regression, broken, revert, crash), or a revert. As an automated check of this rule, we re-mined 12 repositories from the third-stage sample and classified the 265 commits it flagged. In 39% the subject is typed as a fix (for example “fix:” or “Fix …”) or is a revert. A further 34% are untyped subjects containing a fix word, most of them genuine fixes. The remaining 26% are likely false positives: documentation or maintenance commits that mention a fix, or commits whose fix word appears only in the body. An LLM-assisted labeling of the same 265 commits judged 55.8% to be genuine defect repairs and another 21.5% uncertain, which puts the rule’s precision between 56% and 77%; no human labels exist. The rule is therefore noisy. If, as seems likely, this noise does not depend on whether a change came from an agent, was reviewed or brought its own tests, it mainly reduces power and biases contrasts toward zero.

### *Test provenance*

A change *brings its own tests* (provenance self) if it adds or modifies test files (path conventions for tests, specs and `_test` files) or inline Rust tests. It *relies on existing tests* (provenance human) if it does not but the repository contained tests at its parent commit, and has provenance *none* otherwise. This is a proxy: it does not establish which tests exercised the change or who wrote the pre-existing tests. CI status at landing is not observed in the public data, so SRRR is computed over merged changes without conditioning on $V_c$.

### *Timing*

Agent synthesis time is directly observable for GitHub Copilot, whose timeline records the start and end of each agent work session (events `copilot_work_*`). We pair each start with the next finish, sum the session lengths into $s_c$, and set $h_c$ to the time from the first start to the merge or close decision minus $s_c$. For other agents commit timestamps are not in AIDev and commits are often squashed, so HBR is reported for Copilot only.

### *Sampling within repositories*

To bound compute, at most 150 changes per class (agent; human after the first agent pull request; human before it) are traced per repository, drawn at random with the repository identifier as seed. All landed commits are counted for composition and monthly volume.

## S18. Lead time of Copilot pull requests (pilot)

In the pilot, Copilot work sessions lasted a median 16 minutes, while the human part of lead time had a median of 4.9 hours. Median HBR was 0.94, and HBR exceeded 0.5 for 81% of pull requests (Figure S2). In the stage-1 sample, median Copilot HBR was 0.99 in LOW ($n = 1,165$ pull requests, 30 repositories) and 0.91 in HIGH ($n = 561$, 16 repositories).

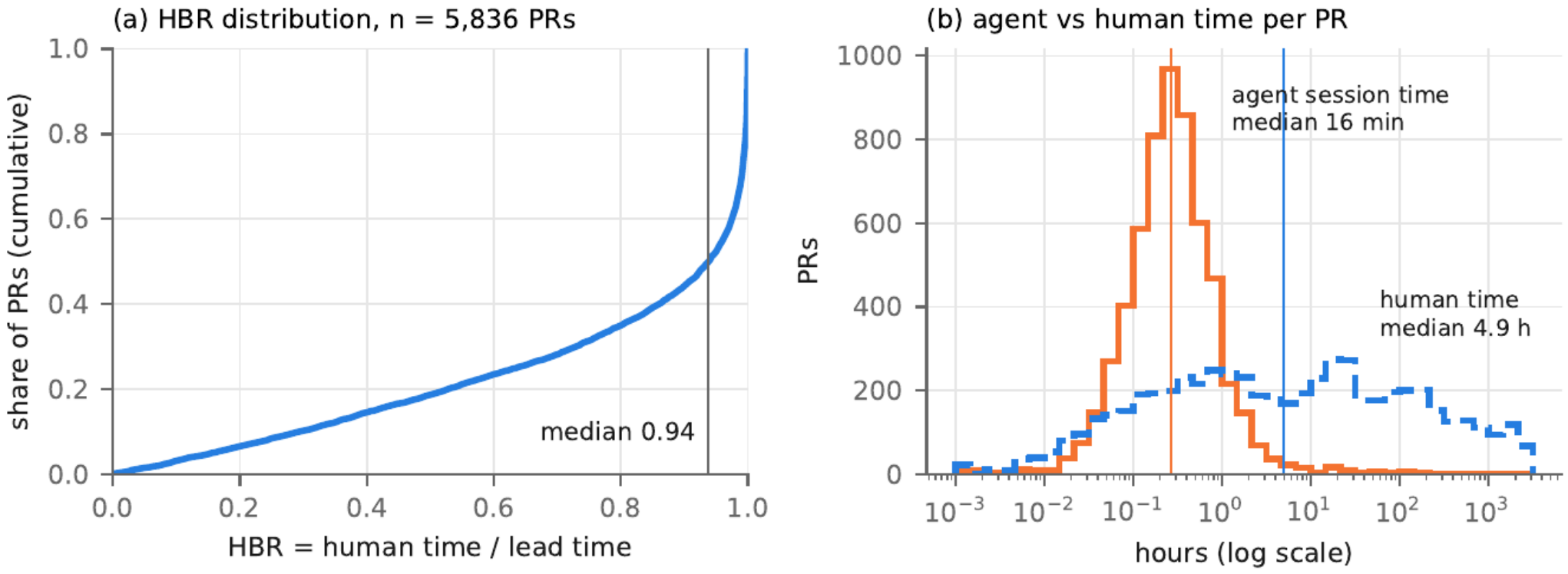

Figure S2. SQ3 (pilot sample). (a) Cumulative distribution of HBR for Copilot pull requests. (b) Agent session time and human time per pull request (log scale). Times are wall-clock, not effort.

## S19. Further threats to validity

**Construct validity.**

- *Landing as deployment.* In most open-source projects a landed change is not a production deployment, so EMR and SRRR measure change survival rather than production impact. Rollbacks are not observed; EMR combines reverts and rewrites.

- *Verification status.* CI results at landing are not observed, so SRRR is rework among merged changes rather than among changes that passed checks.

- *Test provenance* is inferred from file paths and inline Rust tests, not from executed tests or the authorship of pre-existing tests.

- *Latency.* Decision latency and HBR are wall-clock times, not effort. Review that happens outside GitHub, notably in the Codex interface before a pull request is opened, is invisible. Synthesis time is observed only for Copilot.

- *CI measurability.* Only 19% of the pull requests sampled for the CI test had check runs on both the merge commit and its parent, because many projects check pull-request branches only or report CI through commit statuses, which the registered plan did not read. The CI result is therefore descriptive and may not represent projects without post-merge checks.

- *Arrival rate.* The stage-2 predictor divides a repository’s agent pull requests by the span between its first and last one, so short bursts produce high rates; alternative definitions leave the association in place once team size is controlled (S4). The repository-age control follows creation order only approximately.

- *Intensity* counts agent pull requests per acting human per week. It proxies utilization $\rho$, not review capacity in hours, and it is correlated with agent mix: Codex makes up most pull requests in HIGH.

**Internal validity of the first stage.** The divergence $D_r$ compares the year before adoption with the period after it, within each repository, without an external control trend. It is confounded by project life cycle: younger projects churned more before adoption, and adjusting for age removes the HIGH–LOW contrast. Other changes coinciding with adoption, such as new maintainers or CI changes, could also move survival. Default-branch histories were cloned in December 2026, up to nine months after the AIDev data end, so later history rewrites could remove traced changes. Robustness analyses for age and agent mix were added afterwards and are exploratory.

**Conclusion validity.** With 20 analyzed HIGH repositories, the H1 contrast is imprecise (95% interval half-width 0.21), and a divergence smaller than this cannot be distinguished from none. The fourth stage used fresh repositories, most of which adopted agents in 2026, so its sample differs in time from the others. The fifth stage covers only Python repositories and only the findings of one linter with a fixed rule set; such findings are a proxy for code quality, not a measure of defects.